\documentclass[
reprint,
 amsmath,amssymb,
 aps,
]{revtex4-2}

\usepackage{braket}
\usepackage{graphicx}% Include figure files
\usepackage{dcolumn}% Align table columns on decimal point
\usepackage{bm}% bold math
\usepackage{adjustbox}
\usepackage{float}
\usepackage{amsthm}

\usepackage{xcolor}
\usepackage{comment}

\usepackage[ruled,lined]{algorithm2e}
\usepackage{algpseudocode}
\usepackage{subfigure}

\usepackage{dsfont}

\usepackage{svg}
\usepackage{makecell}

\usepackage[normalem]{ulem}
\usepackage{rotating}

\usepackage{tikz}
\usetikzlibrary{shapes, arrows.meta, positioning, fit, backgrounds, calc}
\definecolor{flowblue}{HTML}{2F5D8A}
\definecolor{flowgreen}{HTML}{2E6B4F}
\definecolor{flowviolet}{HTML}{6B4C9A}
\usetikzlibrary{arrows.meta, positioning, fit, backgrounds, calc,
                 shadows, decorations.pathreplacing}
\definecolor{navy}{HTML}{1F3A5F}
\definecolor{teal}{HTML}{1B7F79}
\definecolor{steel}{HTML}{3D6CB0}
\definecolor{amber}{HTML}{C9822B}
\definecolor{ink}{HTML}{2B2F36}

\definecolor{gold}{rgb}{0.83, 0.69, 0.22}
\definecolor{green4tab}{rgb}{0,.6,0}

\DeclareMathOperator*{\argmin}{argmin}

\usepackage{hyperref}% add hypertext capabilities
\usepackage{rotating}   % still needed for \rotatebox, or just use graphicx

\newenvironment{sidewaystable*fix}[1][p]
 {\begin{table*}[#1]
  \centering
  \begin{minipage}{\textheight}
  \centering
 }
 {
  \end{minipage}
  \end{table*}
 }
\usepackage{adjustbox}

\usepackage{ulem}
\usepackage[dvipsnames]{xcolor}
\newcommand{\rem}[1]{\textcolor{purple}{\sout{#1}}}     % marking to indicate a recommended change to the text
\newcommand{\add}[1]{\textcolor{teal}{\uline{#1}}}      % proposed change/formulation
\newcommand{\com}[1]{\textcolor{Fuchsia}{({#1})}}         % comment
\newcommand{\alter}[1]{\textcolor{CornflowerBlue}{{/#1}}}  % alternative formulation
\newcommand{\high}[1]{\textcolor{RedOrange}{#1}}        % marking to indicate a possible change to the text
 
\begin{document}

\title{\texorpdfstring{A Brief Full of BLUs \\[0.5ex] {\small Quantum Computing–Enhanced Parameterization of Ensemble Kohn–Sham Density Functional Approximations for Molecular Excited States}}{A Brief Full of BLUs  {\small Quantum Computing–Enhanced Parameterization of Ensemble Kohn–Sham Density Functional Approximations for Molecular Excited States}}}

\author{Martin J. Uttendorfer} \email{martin.uttendorfer@dlr.de}
\affiliation{Institute for Frontier Materials on Earth and in Space, German Aerospace Center (DLR), 51170 Cologne, Germany}
\author{Marc Landmann}
\affiliation{Institute for Frontier Materials on Earth and in Space, German Aerospace Center (DLR), 51170 Cologne, Germany}
\author{Daniel Barragan-Yani}
\affiliation{Institute for Frontier Materials on Earth and in Space, German Aerospace Center (DLR), 51170 Cologne, Germany}

\date{\today}

\begin{abstract}
%{Excited-state energies are technologically relevant, but hard to obtain accurately using classical algorithms. In principle, quantum computing holds the promise of more efficient calculation methods.} We propose a classical-quantum hybrid workflow in which ensemble density functional theory provides the formalism for computing eigenenergies, while data obtained from quantum algorithms is used to construct the ensemble exchange-correlation functional-approximation. This approach enables treatment of larger systems and higher states than the qubit count alone would typically allow. We show that the proposed approach produces more accurate eigenenergies when compared to the conventional method of TDDFT. 

We present a hybrid quantum–classical workflow for computing molecular ground- and excited-state energies within ensemble Kohn–Sham density functional theory (DFT). We use data obtained from simulations of variational quantum deflation (VQD) to parameterize local density and generalized gradient approximations to the ensemble exchange–correlation functional. This  workflow extends the applicability of these functionals to larger molecular systems and higher excited states than those represented in the training data. When parameterized using noiseless data, both approximations yield lower median absolute errors in excited-state total energies than time-dependent DFT, while achieving comparable or better overall accuracy for energy differences.
Simulations with a hardware-informed noise model demonstrate that, following additional corrections, competitive accuracy can be retained for excitation energies despite substantial systematic errors in the total energies. These findings highlight the potential of the proposed hybrid approach to mitigate the impact of hardware noise in quantum-assisted excited-state calculations. By employing quantum algorithms specifically to generate training data for parameterizing ensemble exchange–correlation functionals, the proposed workflow enables a systematic, quantum-enhanced characterization of molecular excited states at system sizes for whichthe direct application of VQD remains challenging on current noisy intermediate-scale quantum (NISQ) devices.

\end{abstract}

\maketitle

\section{\label{sec:Introduction}Introduction}

Solving the electronic eigenvalue problem is central to understanding molecular systems, particularly in photochemistry, where photon absorption induces transitions between electronic states~\cite{Klessinger1995}, or finite temperature regimes, where low-lying excited states may become thermally populated. The accurate description of excited states with classical quantum chemical methods particularly challenging because of their potentially more complex electronic structure and the additional constraints required to variationally target individual excited states~\cite{Sim2018, Chen2025}. While ground-state-entanglement is bounded by an area law for many quantum systems, excited-state entanglement is not~\cite{Schollwck2011, Lieb1968} leading to an exponential costs of classical memory with system size while QPUs can store even highly entangled states in linearly growing registers~\cite{Bauer2020, McArdle2020}.

Among classical electronic structure methods, density functional theory (DFT), founded on the the Hohenberg-Kohn theorems~\cite{Hohenberg1964} and made computationally tractable through the Kohn and Sham (KS) formalism~\cite{Kohn1965}, density functional approximations (DFAs) are widely used approaches to computing ground-state properties~\cite{Teale2022}. Within KS-DFT, The computationally demanding energy-contributions are approximated in exchange-correlation (XC) functionals. DFA calculations typically exhibit a computational scaling of $O(N^3)$, compared with the combinatorial scaling of exact full configuration interaction (FCI)~\cite{Gundlach2025}. The extension of DFT to excited states is more challenging, with time-dependent density functional theory (TDDFT) being the standard approach for computing molecular excitation energies.
However, in its common adiabatic approximation, linear-response TDDFT is genuinely unable to describe double excitations. Ensemble DFT~\cite{Gross1988, Gould2026} is a promising alternative, but developing accurate and transferable ensemble DFAs remains an active area of research.

Among quantum algorithms, quantum phase estimation (QPE) promises an efficient way of obtaining eigenenergies \cite{Kitaev1995, Aspuru-Guzik2005, Yamamoto2025}. However, current noisy intermediate-scale quantum (NISQ) hardware, with its noise levels \cite{Abdurakhimov2024}, cannot run QPE for larger systems. Our goal is to design a workflow for the NISQ-regime which can later be swapped for the more promising QPE. The presented work uses variational quantum deflation (VQD) \cite{Higgott2019}, combined with ensemble DFA. The latter serves as the formalism for calculating eigenenergies, while QPU-data is used to find the DFA of the ensemble xc-energy. This has the potential to reduce noise, as the DFA formalism can rein in errors in the QPU-data, and it allows calculating larger systems than the qubit count of the original QPU would permit. This is complementary to similar works which apply the tool-set of quantum computing to DFAs \cite{Senjean2023, Adriano2026}, where the KS-problem is solved by QPUs.

The letter is structure with an initial focus the theory, which is described in Sec.~\ref{sec:Theory}. This includes both the general formalism of ensemble DFT as well as extensions to said formalism useful within our applications. This is followed by a collection and subsequent discussion of results from applying this formalism to both noiseless and noisy quantum simulations in Sec.~\ref{sec:Results}.

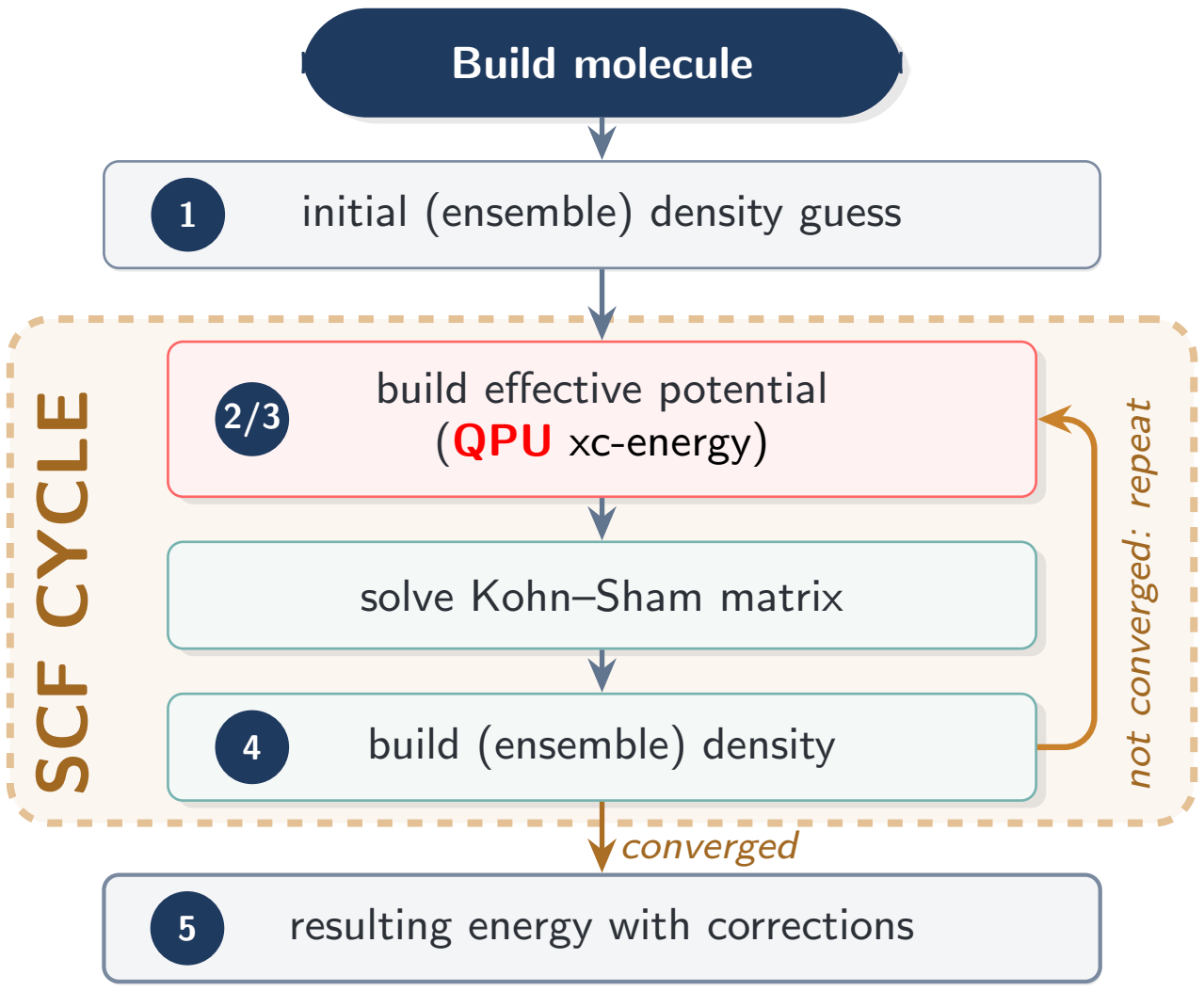
\begin{figure}[ht]
\centering
\scalebox{1}{
\begin{tikzpicture}[
    node distance=3mm,
    font=\small\sffamily,
    text=ink,
    card/.style={rounded corners=3pt, draw=steel!60, fill=steel!5, line width=0.5pt,
                 minimum width=6.1cm, minimum height=.75cm, align=center, inner sep=6pt,
                 drop shadow={opacity=0.18, shadow xshift=2pt, shadow yshift=-1.5pt}},
    card2/.style={rounded corners=3pt, draw=navy!60, fill=navy!5, line width=0.5pt,
                 minimum width=7cm, minimum height=.75cm, align=center, inner sep=6pt,
                 drop shadow={opacity=0.18, shadow xshift=0.3pt, shadow yshift=-0.7pt}},
    pot/.style={card, draw=red!60, fill=red!5},
    lin/.style={card, draw=teal!60, fill=teal!5},
    pill/.style={card, rounded corners=0.45cm, fill=navy, draw=navy, text=white,
                 minimum width=4.2cm, minimum height=0.75cm, font=\small\sffamily\bfseries},
    final/.style={card2, draw=navy!60, fill=navy!5, line width=0.8pt},
    badge/.style={circle, fill=navy, text=white, minimum size=5.2mm, inner sep=0pt,
                  font=\scriptsize\sffamily\bfseries},
    flow/.style={-{Stealth[length=2.4mm,width=2mm]}, line width=1pt, color=navy!70},
    cyc/.style={-{Stealth[length=2.4mm,width=2mm]}, line width=1.2pt, color=amber,
                rounded corners=6pt},
    tag/.style={font=\footnotesize\sffamily\itshape},
]

% ---------- nodes ----------
\node[pill] (build) {Build molecule};

\node[card2, below=of build] (guess) {initial (ensemble) density guess};

\node[pot, below=5mm of guess] (hartree)
  {build effective potential \\ (\color{red}\textbf{QPU} \color{black} xc-energy)};

\node[lin, below=3mm of hartree] (ks)
  {solve Kohn--Sham matrix};

\node[lin, below=3mm of ks] (density)
  {build (ensemble) density};

\node[final, below=5mm of density] (energy)
  {resulting energy with corrections};

% ---------- SCF panel ----------
\begin{scope}[on background layer]
  \node[fit=(hartree)(ks)(density), inner xsep=11mm, inner ysep=1.5mm,
        rounded corners=8pt, fill=amber!7, draw=amber!50, dashed, line width=1.5pt]
        (scf) {};
\end{scope}
\node[rotate=90, anchor=north west, tag, text=amber!80!black, font=\Large\sffamily\bfseries]
  at ([xshift=1mm,yshift=1mm]scf.south west) { \textbf{SCF CYCLE}};

% ---------- step badges (hypertargets) ----------
\node[badge, xshift=6mm] at (guess.west)   {\hypertarget{first}{1}};
\node[badge, xshift=6mm] at (hartree.west) {\hypertarget{second}{2}/\hypertarget{third}{3}};
\node[badge, xshift=6mm] at (density.west) {\hypertarget{fourth}{4}};
\node[badge, xshift=6mm] at (energy.west) {\hypertarget{fifth}{5}};

% ---------- effective-potential brace ----------
%\draw[decorate, decoration={brace, amplitude=5pt, mirror}, teal, line width=1pt]
%  ([xshift=-2mm]hartree.north west) -- ([xshift=-2mm]xc.south west)
%  node[rotate=90, midway, yshift=6mm, align=center, tag, text=teal!80!black]
%  {build effective\\potential $v_{\mathrm{eff}}$};

% ---------- main flow ----------
\draw[flow] (build) -- (guess);
\draw[flow] (guess) -- (hartree);
\draw[flow] (hartree) -- (ks);
\draw[flow] (ks) -- (density);
\draw[flow, color=amber!85!black] (density) -- (energy)
  node[midway, right=0pt,yshift=-.75mm, tag, text=amber!80!black] {converged};

% ---------- SCF loop-back ----------
\coordinate (lx) at ($(density.east)+(4mm,0)$);
\draw[cyc] (density.east) -- (lx) |- (hartree.east);
\node[rotate=90, tag, text=amber!80!black]
  at ($(lx |- ks.east)+(3.2mm,0)$) {not converged: repeat};

\end{tikzpicture}
}
    \caption{Schematic illustration of the quantum enhanced KS-loop. The numbers are referenced throughout the manuscript for tractability of changes, corrections and extensions for ensemble DFA.}
    \label{fig:KSLoopSchematic}
\end{figure}

\section{Theory}\label{sec:Theory}
\noindent \textbf{\hypertarget{GeneralDefinitions}{General Definitions} - }
The typical quantum chemical many-body Hamiltonian in 2nd quantization is given by
\begin{equation}
    H = \sum_{ij} h_{ij} a_i^\dagger a_j + \sum_{ijkl} W_{ijkl} a_i^\dagger a_j^\dagger a_k a_l  + E_{\text{nuclei}}
\end{equation}
where $a_i$ and $a_i^{\dagger}$ are the fermionic creation and annihilation operators for the electrons, respectively. The first term in this equation is the single-body Hamiltonian describing the electron motion and nuclei-electron interaction ($h_{ij}$). The nuclei are, in accordance to Born-Oppenheimer \cite{Born1927}, held fixed with their energy summarized in $E_{\text{nuclei}}$ and the electron-electron interaction is governed by the interaction tensor $W_{ijkl}$. Due to the electron-electron-interactions, solving this problem is difficult. The Rayleigh-Ritz-variational-principle (RR-principle) allows the calculation of the ground state by minimizing the expectation value of the Hamiltonian across all states \cite{Ritz1909}. DFT using DFAs attempt to circumvent this procedure \cite{Hohenberg1964, Kohn1965}. They take the RR-principle and collect the computationally demanding parts into a functional. The (exact) case of DFT uses the functional $\mathcal{F}[\rho]$ representing kinetic and interaction parts of the energy, depending on the density $\rho$. For KS-DFA, this is replaced by an approximation, where a non-interacting KS-system is solved. The interaction is split into a Hartree-part $v_H$ and the xc-part $v_{xc}$, with the approximation representing the quantum effects impacting the energy \cite{Engel2011}. This KS-DFA is widely used \cite{Teale2022}. The extension of the KS-DFA-formalism to excited states is nontrivial. Compared to the common TDDFT, ensemble DFA allows for finding excited states like double excitations \cite{Gould2021_2}. Ensemble DFT/DFA essentially uses the same formalism as ground-state DFA with \textit{ensemblified} quantities. Instead of the ground-state energy, the weighted sum of eigenenergies (ensemble energy) is the calculated quantity using the variational principle
\begin{align}\label{equ:FindingEnsembleEnergy}
    &E_w = \sum_i w_i E_i = \min_{\{\Psi_k\}} \bigg\{ \sum_k w_k \bra{\Psi_k} H \ket{\Psi_k} \bigg\} \\
    &= \sum_i w_i \bra{\Psi_i} H \ket{\Psi_i} = \min_{\Gamma_w = \sum_k w_k \ket{\Psi_k}\bra{\Psi_k}} \big\{ \text{Tr} (\Gamma_w H) \big\},  \nonumber \\
    \label{equ:FindingEnsembleEnergy_2}
    &= \min_{\rho_w} \bigg\{ \mathcal{F}_w[\rho_w] + \int dr v_{\text{ext}}(r) \rho_w(r) \bigg\}, \\
    &= \min_{\rho_w} \bigg\{ \int dr \rho_w (v_H[\rho_w] + v^w_{xc}[\rho_w] + v_{\text{ext}}(r)) + T[\rho_w] \bigg\}, \nonumber
\end{align}
with $w_{i/k}$ being positive, real-valued weights and $\{\Psi_k\}$ a set of orthonormal test states \cite{Gross1988}. In the following, the indices $w$ thereby represent the weight distribution among different states, e.g., with $w=(1/2,1/2)$ implying a weighted sum of half the ground-state and half the first excited state observable. The other key quantities are swapped for their ensemble counterparts as
\begin{align}\label{equ:EnsemblifiedQuantities}
    &\rho_0 \rightarrow \rho_w = \sum_i w_i \rho_i,
    &&\mathcal{F}[\rho_0] \rightarrow \mathcal{F}_w[\rho_w] \neq \sum_i \mathcal{F}_i [\rho_i] \\
    &f_0 \rightarrow f_w = \sum_i w_i f_i, 
    &&\epsilon_{xc}[\rho_0] \rightarrow \epsilon_{xc}^w[\rho_w] \neq \sum_i \epsilon_{xc}^{(i)} [\rho_i], \nonumber
\end{align}
where $\rho_w$ is the ensemble density, $f_w$ the occupation number vector, $\mathcal{F}_w$ the functional and $\epsilon^w_{xc}$ the xc-energy. The functional quantities are not well-defined in terms of $\mathcal{F}_i$ due to the lack of a variational principle and thus of concavity of the eigenenergy $E_i$. The ensemble energy can then be obtained from the ensemble functional (Eq.~\ref{equ:FindingEnsembleEnergy_2}) \cite{Gould2026, Liebert2021}. After obtaining multiple ensemble energies, or derivating one ensemble energy \cite{Deur2019}, the different energies and densities can be deduced. In the following, the weights are fixed at $1/n$, with $n$ being the number of states investigated. Fixed weights were chosen for compatibility with PySCF \cite{Sun2018}, while the equal-value distribution is most useful in the context of the \textit{Correction: Ordering Changes} (SI \ref{subsubsec:Correction:OrderingChanges}).

\noindent \textbf{\hypertarget{KeyChangesToTheKS-Loop}{Key Changes to the KS-Loop}
\hyperlink{first}{\color{blue}(Steps 1, }\hyperlink{second}{\color{blue}2, }\hyperlink{third}{\color{blue}3, }\hyperlink{fourth}{\color{blue}4, }\hyperlink{fifth}{\color{blue}5 in Fig.~1)}  \color{black} - } The key to DFA is the KS-loop. This section serves to give a brief rundown of its workings and the changes required to \textit{ensemblify} it \cite{Gould2026}. This is summarised schematically in Fig.~\ref{fig:KSLoopSchematic}, where the particular changes are highlighted with numbers that are referenced throughout the manuscript, this to make our proposed changes easily traceable. Initially, the molecule is set up and a density guess is submitted so that the effective potential can be calculated. This effective potential consists of the single-body contributions of the Hamiltonian, as well as the electron-pair-interactions, which are represented as potentials $v_{xc}$ and $v_H$ mediated by the electron density. The thus calculated effective potential gives a non-interacting problem, i.e., the KS-problem. This problem is solved self-consistently \cite{Woods2019}. The main changes in our implementation of ensemble DFA are a modified density \hyperlink{first}{\color{blue}(1, \color{black}}\hyperlink{fourth}{\color{blue}4)\color{black}}, which is the \textit{ensemblified} quantity derived from an \textit{ensemblified} occupation number vector, \textbf{an xc-potential \hyperlink{third}{\color{blue}(3)\color{black}} that is parameterized using QPU-data, thus quantum-enhanced, for the task of finding ensemble energies}, and additional corrections at the end of the KS-loop \hyperlink{fifth}{\color{blue}(5)\color{black}}. Additionally, this work proposes a way of taking the ensemble xc-potential found by small QPUs and combining them into new potentials (here referred to as \hyperlink{Extension:Recombined-Functional}{\textit{'Recombined-DFAs'}}) to calculate higher excited states than our initial training data would allow. Special attention needs to be devoted to the Hartree-potential $v_H$ as well \hyperlink{second}{\color{blue}(2)\color{black}} due to ghost-interactions. The different corrections are specified in the SI, particularly \textit{ghost-interaction correction} (SI \ref{subsubsec:Correction:Ghost-InteractionError}), an explicit calculation of the \textit{singlet-triplet exchange} (SI \ref{subsubsec:Correction:Singlet-TripletSplitting}) and an \textit{energy-ordering-correction} (SI \ref{subsubsec:Correction:OrderingChanges}). Our implementation leaves the core workflow untouched with all the benefits of the non-interacting KS-system, making it straight-forward to integrate into well-established packages like PySCF \cite{Sun2018}.

\noindent \textbf{\hypertarget{ModifyingOccupationNumberVectors}{Modifying Occupation Number Vectors}
\hyperlink{first}{\color{blue}(Steps 1, }\hyperlink{fourth}{\color{blue}4 in Fig.~1)} \color{black} - } Within the ensemble DFA-formalism, the density needs to be \textit{ensemblified}. For the ground state case, the low-energy orbitals are filled up with electrons until all electrons are distributed. For the ensemble case, the occupation number vector in the KS-loop is simply replaced by the weighted sum of the occupation number vectors, resulting in an \textit{ensemblified} density as well. However, a fixed occupation number vector can exclude the energetically preferred ensemble (e.g. ground state with two triplet excitations versus ground state with a triplet and a singlet excitation). We therefore test all
chemically sensible occupations, at the cost of significant overhead. As long as only a set number of low-lying excitations is calculated, the scaling exponent itself is not impacted, only the prefactor. Whenever two molecular orbitals have the same energies associated with them, there is no reason to fill one over the other. Then, the occupation is ``smeared out" across the orbitals in question.

\noindent \textbf{\hypertarget{Extension:Recombined-Functional}{Extension: Recombined-Functional}
\hyperlink{second}{\color{blue}(Step 3 in Fig.~1)} \color{black} - } 
The size of the training molecules is limited by the number of orbitals which can reasonably be calculated by the QPU. In order to be able to calculate excited states not present within the training dataset, such as a second triplet-excitation, new DFAs are built from weighted sums of the four eigenenergies from the training set of two-orbital-two-electron-systems. According to Hund's rule, the lowest excited state is a triplet state, the next a singlet while the highest has two excited electrons, a double excitation in this specific context. We assume that the different contribution can be split up as
\begin{align}
    &\epsilon_{xc}^{\text{gs}} = \epsilon_{xc}^{(1)} , \hspace{1cm}
    \epsilon_{xc}^{\text{triplet}} \approx 2 \epsilon_{xc}^{(1/2,1/2)} - \epsilon_{xc}^{(1)} , \nonumber \\
    &\epsilon_{xc}^{\text{singlet}} \approx 3 \epsilon_{xc}^{(1/3,1/3,1/3)} - 2 \epsilon_{xc}^{(1/2,1/2)} , \\
    &\epsilon_{xc}^{\text{double}} \approx 4 \epsilon_{xc}^{(1/4,1/4,1/4,1/4)} - 3 \epsilon_{xc}^{(1/3,1/3,1/3)} . \nonumber
\end{align}
These different single-state-$\epsilon_{xc}$ objects by themselves cannot be used directly as xc-energy. They lack a variational principle, thus, they are unable to be meaningfully Legendre transformed, the key principle underpinning functional theories \cite{Schilling2018}. We recombine these parts into an ensemble xc-energy-density and potential by 
\begin{align}
    \epsilon_{xc}^{w} = \Big(& \epsilon_{xc}^{\text{gs}} + n_{\text{triplet}} \epsilon_{xc}^{\text{triplet}} + n_{\text{singlet}} \epsilon_{xc}^{\text{singlet}} \\
    + &n_{\text{double}} \epsilon_{xc}^{\text{double}} \Big) \Big/ \left( 1 + n_{\text{exc}} \right),  \nonumber
\end{align}
where the different $n$-factors are the expected numbers of the excitation types and the DFA is divided by the total number of states. Those numbers, corresponding to the customized occupation number vector, is tested with brute force alongside applications of the Hund's rule. After putting the DFA back together, we are capable to solve for more, higher-energy excitations than our initial training data, enlarging the applicability of the limited quantum hardware. Special attention in building the 'Recombined-DFA' was given to the case of triplet ground-state (see SI \ref{subsubsec:Extension:TripletGround-State}).

\noindent \textbf{\hypertarget{Extension:MoreElectrons}{Extension: More Electrons}
\hyperlink{third}{\color{blue}(Step 3 in Fig.~1)} \color{black} - } 
When naively running the 'Recombined-DFA' on systems with a higher electron count, the energy of excited states gets undervalued. This phenomenon is caused by the molecules used in the fitting of the functional. For exited states of the simple two-orbital-two-electron-systems, all electron-electron interactions differ from the ground state. This changes for four electrons like LiH where $\ket{\Psi_1} \propto \ket{\uparrow \downarrow, \uparrow, \downarrow} + \ket{\uparrow \downarrow, \downarrow, \uparrow}$.
Here, three electrons remain in the ground-state orbitals. We have found that the best correction can be achieved by creating a 'Recombined-DFA' in which the different contributions are valued relative to the number of electron-pairs involved in the excitation. The total number of electron pairs is defined $n_{\text{pairs}}$. For LiH, used here as example, only one pair is described by the excited state of two-orbital-two-electron-systems. For the other 5 electron-pairs, the ground state functional is used. In this way, we end up with a functional
\begin{equation}
    \epsilon_{xc}^{(1/2,1/2)} = \frac{ \epsilon_{xc}^{\text{gs}} } { 2 } +  \frac{ (n_{\text{pairs}} - 1) \epsilon_{xc}^{\text{gs}} + \epsilon_{xc}^{\text{triplet-exc}} } { 2n_{\text{pairs}} } 
\end{equation}
and similar for ensembles including higher excited states.

\section{Results}\label{sec:Results}

\begin{figure}[ht]
    \centering
    \includegraphics[width=.9\linewidth]{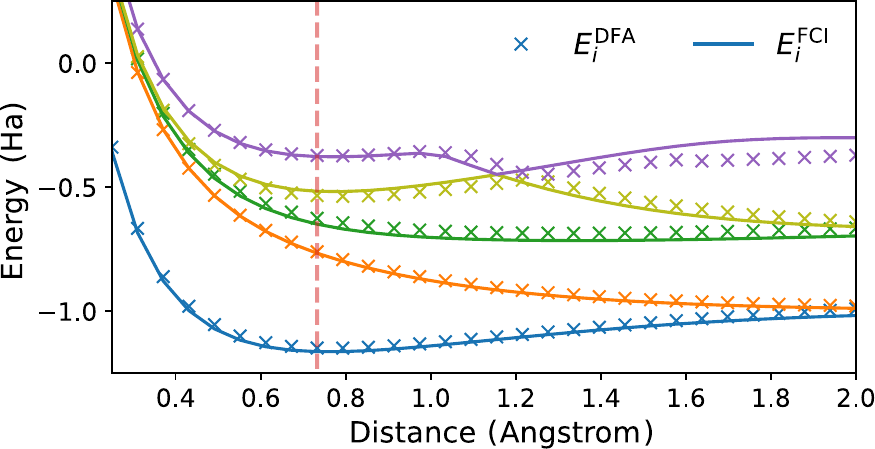}
    \includegraphics[width=.9\linewidth]{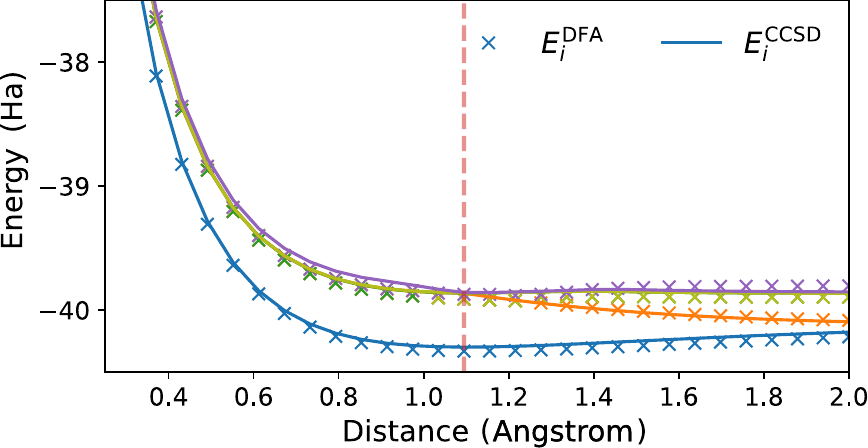}

    \caption{The GGA-DFA was applied to the H$_2$-dissociation curve in the cc-pVDZ basis-set (upper) and Methane in 6-31G (lower). See the SI for the transition energies in Figs.~\ref{fig:Appendix:HydrogenDimerSto3gGGA} and \ref{fig:Appendix:Methane631gGGA}.}
    \label{fig:BiggerMoleculesGGA}
\end{figure}

\begin{figure}[ht]
    \includegraphics[width=.9\linewidth]{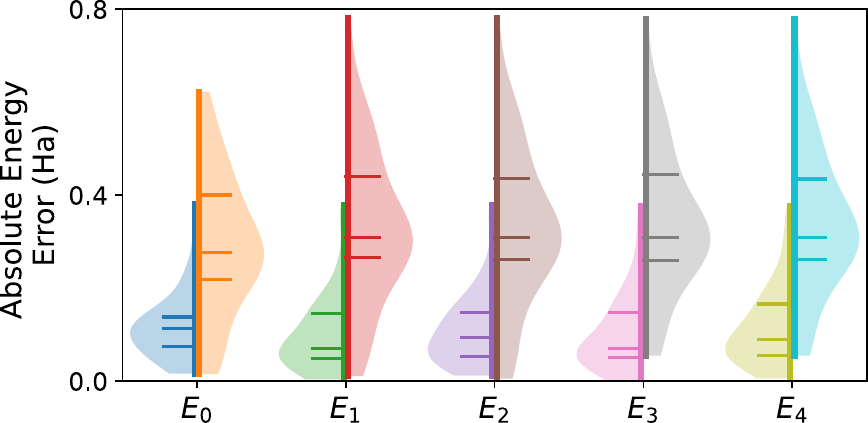}
    \includegraphics[width=.9\linewidth]{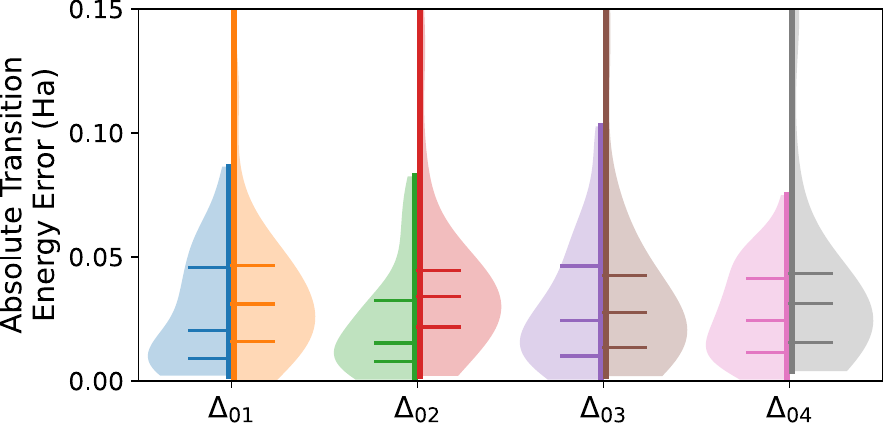}
    
    \caption{The plots compare the energies from our GGA-DFA calculations (left side of the violins) to TDDFT using PBE (right side of the violins) with FCI as reference. The top panel shows the absolute energy error, the bottom the absolute energy difference error to the ground state. The notches highlight the 25th, 50th and 75th percentile.}
    \label{fig:ViolinsGGA}
\end{figure}

This section shows the results of the proposed quantum enhanced ensemble-DFA-strategy. We assess different DFAs fitted to both noiseless and noisy QPU-data. Here, variational quantum deflation (VQD) was used, a method where the RR-variational-principle is executed, augmented with a penalty term of lower-lying eigenstates  \cite{Higgott2019, Vdurivska2025}. Explicitly, a classical optimization algorithm minimizes the expectation value determined by (simulated) quantum hardware. From those results, the DFA-relevant quantities are measured, explicitly the exchange-correlation energy and electron density (see SI \ref{subsubsec:VQDFindingTheXC-Energy}). Afterwards, these quantities are then used to fit DFAs, in this work PW92 as a parametrization of a local density approximation (LDA) \cite{Perdew1992} and PBE as parametrization of a generalized gradient approximation (GGA) \cite{Perdew1996} (see SI \ref{subsubsec:DetailsOnTheDFA-Energy}). The initial part here focuses on a \hyperlink{subsec:ResultsGGA}{\textit{GGA}} fitted to noiseless QPU-data. Afterwards, a \hyperlink{subsec:ResultsLDAFullNoise}{\textit{LDA}} was trained with data from a noise model.

\noindent \textbf{\hypertarget{subsec:ResultsGGA}{GGA fitted using noiseless quantum data}} \newline
A GGA was fitted to noiseless QPU datapoints obtained from H$_2$, HHe$^+$ and He$_2^{2+}$ dissociation curves between 0.5 and 1 Angstrom. The fitted values and $\epsilon_{xc}$ are shown in the SI (Tab.~\ref{tab:NoislessGGAFitParameters} and Fig.~\ref{fig:Appendix:XCEnergyDensity_GGA}). Checking the GGA against H$_2$-dissociation curve gives good agreement with the exact FCI result for the cc-pVDZ basis set (Fig.~\ref{fig:BiggerMoleculesGGA} top). This highlights the capabilities of this formalism in describing double excitations, as the energy that becomes the fourth excited energy at around 1 Angstrom and then crosses into becoming the third upon further dissociation is such a double excitation. Beyond this molecule, more complex cases were investigated. As example, the energy of Methane in Fig.~\ref{fig:BiggerMoleculesGGA} (lower) was chosen. We can see that, using the \hyperlink{Extension:Recombined-Functional}{\textit{Recombined approach}} combined with the \hyperlink{Extension:MoreElectrons}{\textit{more-electron-extension}}, the energies are well described showing good agreement with the CC-eom-reference-result. Numerous more tests are collected in the SI \ref{subsec:AppendixGGA}. Additionally, we compare our ensemble-DFA-implementation across a set of 39 different molecules in STO-3G (including H$_2$ and CO$_2$) to TDDFT with FCI calculations as an exact reference in Fig.~\ref{fig:ViolinsGGA} (see SI \ref{tab:GGAVsTDDFTExtensiveTable631G} for details). There, the left sides of the violins always show our GGA results, and their right sides the corresponding TDDFT result using PBE. In general, our DFA achieves better overall energies across this particular test set compared to TDDFT. For the transition energies, our results still overall show moderate improvements. In Tab.~\ref{tab:GGAVsTDDFTTableSto3g_Median}, the result of the comparison to TDDFT is shown in terms of the median energy and transition energy error with our result referred to as 'BLUs'. This allows a quick comparison with the later discussed noisily trained LDA. Overall, our calculations show a definite improvement over TDDFT on this testing set. It deserves mention that we trained our DFAs on STO-3G data. An additional test with the larger basis set 6-31G across 44 molecules with CCSD eom calculations as a reference is detailed in the SI. There, again the energies themselves improve more substantially compared to the gaps, which, in some cases, are worse than TDDFT. Overall, the differences are rather minor in those cases.

\begin{table}[ht]
    \centering
    \scalebox{.9}{
    \begin{tabular}{c|c|c|c|c|c}
         & \makecell{Error $E_0$ \\ in Ha} & \makecell{Error $E_1$ \\ in Ha} & \makecell{Error $E_2$ \\ in Ha} & \makecell{Error $E_3$ \\ in Ha} & \makecell{Error $E_4$ \\ in Ha}  \\ \hline
        \hline

        \makecell{Median \\ GGA BLUs} &  
        \color{green4tab}\textbf{0.1139}\color{black} &         \color{green4tab}\textbf{0.0702}\color{black} &         \color{green4tab}\textbf{0.0944}\color{black} &         \color{green4tab}\textbf{0.0707}\color{black} &         \color{green4tab}\textbf{0.0898}\color{black} \\ \hline
        \makecell{Median \\ LDA BLUs \\ with Noise} &   
        \color{violet}\textbf{3.6323}\color{black} &         \color{violet}\textbf{3.6141}\color{black} &         \color{violet}\textbf{3.6141}\color{black} &         \color{violet}\textbf{3.6583}\color{black} &         \color{violet}\textbf{3.6932}\color{black} \\ \hline
        \makecell{Median \\ TDDFT} &    
        0.2774 &         0.3087 &         0.3087 &         0.3089 &         0.3089 \\
         \hline \hline
        & \makecell{Error $\Delta_{10}$ \\ in Ha} & \makecell{Error $\Delta_{20}$ \\ in Ha} & \makecell{Error $\Delta_{30}$ \\ in Ha} & \makecell{Error $\Delta_{40}$ \\ in Ha} \\ \hline \hline
        
        \makecell{Median \\ GGA BLUs} & 
        \color{green4tab}\textbf{0.0204}\color{black} &         \color{green4tab}\textbf{0.0152}\color{black} &         \color{green4tab}\textbf{0.0243}\color{black} &         \color{green4tab}\textbf{0.0243}\color{black} \\ \hline
        \makecell{Median \\ LDA BLUs \\ with Noise} & 
        \color{green4tab}\textbf{0.0275}\color{black} &         \color{green4tab}\textbf{0.0183}\color{black} &         \color{green4tab}\textbf{0.0260}\color{black} &         \color{green4tab}\textbf{0.0215}\color{black} \\ \hline
        \makecell{Median \\ TDDFT} &   0.0309 &         0.0341 &         0.0274 &         0.0312 
        
    \end{tabular}}
    \caption{This table collects the median absolute error of the lowest 5 energies and transition energies to the ground state for our DFA compared to TDDFT using PBE with FCI as reference across 39 molecules in Sto3g. Improvements over TDDFT are highlighted in \color{green4tab}\textbf{green} \color{black} and decreases in \color{violet}\textbf{violet}\color{black}.}
    \label{tab:GGAVsTDDFTTableSto3g_Median}
\end{table}

\noindent \textbf{\hypertarget{subsec:ResultsLDAFullNoise}{LDA fitted Using Quantum data Including a Full Noise Model}} \newline
The ensemble-DFA-approach was subsequently tested for noisy QPUs using a noise model. It is based on available IQM hardware data \cite{Abdurakhimov2024} and the specific noise values are collected in Tab.~\ref{tab:Appendix:NoiseValues} in the SI, with shot noise simulated as a Gaussian uncertainty of $10^{-3}$ around the expectation values and ZNE as mitigation technique \cite{Cadi2024}. This noise impacts not only the quality of the energy estimation, but also the quality of the one-electron reduced density matrix (1RDM) that is needed for calculating the electron density and its gradient. In order to avoid 1RDMs with erroneous total electron numbers, mean-field 1RDMs were used instead. The validity of mean-field 1RDMs is expected to be strongly dependent on the correlation of the molecules in question. Ideally, this would be swapped for 1RDMs from more accurate QPU-measurements. As it stands currently, this does however increase the robustness of our approach under noise. 
\begin{figure}[!ht]
    \centering
    \begin{subfigure}
        \centering
        \includegraphics[width=1\linewidth]{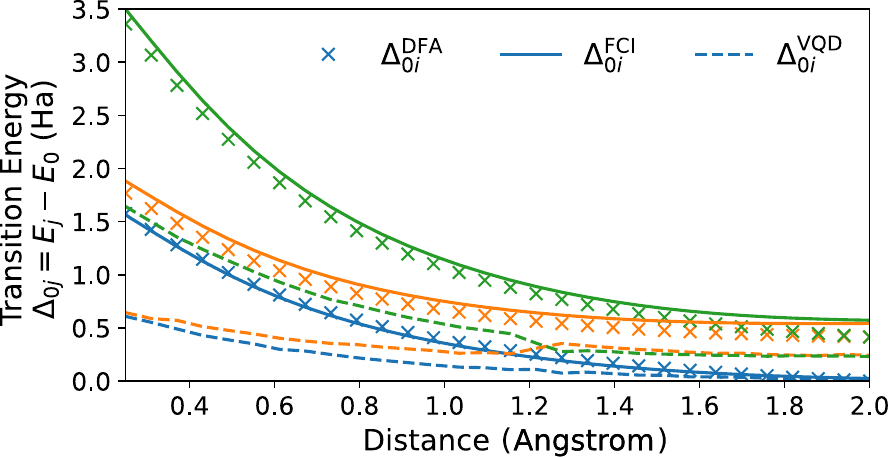}
    \end{subfigure}
    
    \caption{The energy of the H$_2$-dissociating is shown here using the DFA trained on the noisy QPU-simulation. The panel shows the STO-3G-basis-set-result where the ensemble DFA result (crosses) is a clear improvement over VQD with the same noise model (dashed).}
    \label{fig:HydrogenDimerLDA_fullNoise}
\end{figure}
Due to the drastic errors caused by a more realistic noise model, the energy ordering was inaccurate for H$_2$ in the minimal basis set if we naively trained the LDA on this data. To rectify this issue, a correction was applied. In this correction, the ground-state DFA was shifted downward alongside the singlet and double excited state DFA upwards such that, at a distance of 2 Angstrom, the energies for H$_2$ and HHe$^+$ are consistent with the dissocation limit expectation, i.e., that the appropriate energies achieve equality there. This procedure increases the usefulness of the DFA drastically without requiring new or more accurate quantum generated data. The energies still exhibit relatively large errors while the gaps improve dramatically. The obtained DFA is shown in the SI in Fig.~\ref{fig:Appendix:XCEnergyDensity_LDA_fullNoise} with its values specified in Tab.~\ref{tab:FullNoiseLDAFitParameters}. When we assess this DFA using the test set of molecules as well as H$_2$, the potential of our method becomes apparent. As can be seen in Fig.~\ref{fig:HydrogenDimerLDA_fullNoise}, the energies and transition energies are a definite improvement over simple VQD calculations, and show relative agreement with the exact values. Beyond this simple example, more results are collected in the SI \ref{subsec:AppendixLDAFullNoise}. When looking across the test set of molecules (Tab.~\ref{tab:GGAVsTDDFTTableSto3g_Median}), it becomes apparent that energies are estimated systematically too high but the energy differences (transitions) are accurately captured, especially when comparing to what would be possible with such a noise model and a naive VQD calculation. More calculations are collected in the SI \ref{sec:Appendix} including additional tests with an LDA trained on noiseless data and on a 10\%-noisy QPU.

\section{Conclusion and Outlook}

Overall, our results show that the proposed classical-quantum hybrid method with ensemble DFA at its core, is capable of accurately calculating both ground and excited state energies of molecules. It provides a path for modest sized NISQ hardware to effectively contribute to practical quantum chemistry via finding quantum-enhanced DFAs. Specifically, the size of molecules that can be calculated using our approach is considerably larger than what is currently achievable with more direct quantum algorithms, while being competitive with the frequently used TDDFT at a fundamentally similar computational cost. We demonstrated this workflow using simulated QPU data for small training systems that can still be verified classically and a quantum benefit is expected once the training systems exceed the reach of accurate classical methods.

Looking forward, we think that better and larger training dataset (quantum data) is the path to fully realize this formalism's potential when it comes to larger molecular systems. We again remark that our workflow, being modular as it is, is able to accommodate other quantum algorithms including other NISQ approaches like Subspace-Search VQE \cite{Nakanishi2019}, QSE \cite{OLeary2025} or, most especially, fault-tolerant QPE \cite{Kitaev1995, Aspuru-Guzik2005, Yamamoto2025}. The latter can then easily be used as new training data with the aim of achieving quantum utility. 

Regarding the forms of the used DFAs, investigating more complex DFAs like Meta-GGAs or hybrid functionals, offers clear possible ways to further improve our workflow. Specifically, here we used PW92 and PBE but they are not designed having the ensemble case in mind. In the same research direction, training data including more molecules would allow a symbolic regression to find a custom made DFA suitable for the ensemble case \cite{Ma2022,Luise2025}. The latter approach could provide better accuracy, while also allowing for a better understanding of the underlying mechanisms of ensemble DFA. Other weight distributions are also an extension that could be more beneficial in terms of errors \cite{Ding2024}.

\section*{Data Availability}
The here described ensemble DFA workflow is available upon request from the corresponding author. Additional calculations supporting the results specified in this paper are collected in the supplementary information.

\begin{acknowledgments}
We wish to acknowledge the support by the Quantum Computing Initiative of the DLR funded by the Bundesministerium fuer Forschung, Technologie, und Raumfahrt (BMFTR) (https://qci.dlr.de/quanticom, https://qci.dlr.de/qcmineral). M.J.U.~is funded by the DLR Quantum Computing Initiative through the Quantum Fellowship Program. No specific grant number is available. The authors gratefully acknowledge the computational and data resources provided through the joint high-performance data analytics (HPDA) project “terrabyte” of the German Aerospace Center (DLR) and the Leibniz Supercomputing Center (LRZ).
\end{acknowledgments}

\bibliographystyle{abbrv}
\bibliography{mybib}

@PREAMBLE{
 "\providecommand{\noopsort}[1]{}" 
 # "\providecommand{\singleletter}[1]{#1}%" 
}

@article{Ritz1909,
  title = {\"{U}ber eine neue {M}ethode zur {L}\"{o}sung gewisser {V}ariationsprobleme der mathematischen {P}hysik.},
  volume = {1909},
  ISSN = {1435-5345},
  url = {http://dx.doi.org/10.1515/crll.1909.135.1},
  number = {135},
  journal = {crll},
  publisher = {Walter de Gruyter GmbH},
  author = {Ritz,  Walter},
  year = {1909},
  pages = {1–61}
}

@article{Born1927,
  title = {{Z}ur {Q}uantentheorie der {M}olekeln},
  volume = {389},
  ISSN = {1521-3889},
  url = {http://dx.doi.org/10.1002/andp.19273892002},
  number = {20},
  journal = {Ann. Phys.},
  publisher = {Wiley},
  author = {Born,  M. and Oppenheimer,  R.},
  year = {1927},
  month = jan,
  pages = {457–484}
}

@article{Jordan1928,
  title = {{U}eber das {P}aulische {A}equivalenzverbot},
  volume = {47},
  ISSN = {1434-601X},
  url = {http://dx.doi.org/10.1007/BF01331938},
  number = {9–10},
  journal = {Z. Phys.},
  publisher = {Springer Science and Business Media LLC},
  author = {Jordan,  P. and Wigner,  E.},
  year = {1928},
  month = sep,
  pages = {631–651}
}

@article{Hohenberg1964,
  title = {{I}nhomogeneous {E}lectron {G}as},
  volume = {136},
  ISSN = {0031-899X},
  url = {http://dx.doi.org/10.1103/PhysRev.136.B864},
  number = {3B},
  journal = {Phys. Rev.},
  publisher = {American Physical Society (APS)},
  author = {Hohenberg,  P. and Kohn,  W.},
  year = {1964},
  month = nov,
  pages = {B864–B871}
}

@article{Kohn1965,
  title = {{S}elf-{C}onsistent {E}quations {I}ncluding {E}xchange and {C}orrelation {E}ffects},
  volume = {140},
  ISSN = {0031-899X},
  url = {http://dx.doi.org/10.1103/PhysRev.140.A1133},
  number = {4A},
  journal = {Phys. Rev.},
  publisher = {American Physical Society (APS)},
  author = {Kohn,  W. and Sham,  L. J.},
  year = {1965},
  month = nov,
  pages = {A1133–A1138}
}

@article{Gross1988,
  title = {{R}ayleigh-{R}itz variational principle for ensembles of fractionally occupied states},
  volume = {37},
  ISSN = {0556-2791},
  url = {http://dx.doi.org/10.1103/PhysRevA.37.2805},
  number = {8},
  journal = {Phys. Rev. A},
  publisher = {American Physical Society (APS)},
  author = {Gross,  E. K. U. and Oliveira,  L. N. and Kohn,  W.},
  year = {1988},
  month = apr,
  pages = {2805–2808}
}

@article{Schilling2018,
  title = {{C}ommunication: {R}elating the pure and ensemble density matrix functional},
  volume = {149},
  ISSN = {1089-7690},
  url = {http://dx.doi.org/10.1063/1.5080088},
  DOI = {10.1063/1.5080088},
  number = {23},
  journal = {J. Chem. Phys.},
  publisher = {AIP Publishing},
  author = {Schilling,  Christian},
  year = {2018},
  month = dec 
}

@article{Liebert2021,
  title = {{F}oundation of {O}ne-{P}article {R}educed {D}ensity {M}atrix {F}unctional {T}heory for {E}xcited {S}tates},
  volume = {18},
  ISSN = {1549-9626},
  url = {http://dx.doi.org/10.1021/acs.jctc.1c00561},
  number = {1},
  journal = {	J. Chem. Theory Comput.},
  publisher = {American Chemical Society (ACS)},
  author = {Liebert,  Julia and Castillo,  Federico and Labbé,  Jean-Philippe and Schilling,  Christian},
  year = {2021},
  month = dec,
  pages = {124–140}
}

@article{Tilly2022,
  title = {The Variational Quantum Eigensolver: A review of methods and best practices},
  volume = {986},
  ISSN = {0370-1573},
  url = {http://dx.doi.org/10.1016/j.physrep.2022.08.003},
  journal = {Physics Reports},
  publisher = {Elsevier BV},
  author = {Tilly,  Jules and Chen,  Hongxiang and Cao,  Shuxiang and Picozzi,  Dario and Setia,  Kanav and Li,  Ying and Grant,  Edward and Wossnig,  Leonard and Rungger,  Ivan and Booth,  George H. and Tennyson,  Jonathan},
  year = {2022},
  month = nov,
  pages = {1–128}
}

@article{Senjean2023,
  title = {Toward density functional theory on quantum computers?},
  volume = {14},
  ISSN = {2542-4653},
  url = {http://dx.doi.org/10.21468/SciPostPhys.14.3.055},
  number = {3},
  journal = {SciPost Physics},
  publisher = {Stichting SciPost},
  author = {Senjean,  Bruno and Yalouz,  Saad and Saubanère,  Matthieu},
  year = {2023},
  month = mar
}

@article{Teale2022,
  title = {{D}{F}{T} exchange: sharing perspectives on the workhorse of quantum chemistry and materials science},
  volume = {24},
  ISSN = {1463-9084},
  url = {http://dx.doi.org/10.1039/D2CP02827A},
  number = {47},
  journal = {Phys. Chem. Chem. Phys.},
  publisher = {Royal Society of Chemistry (RSC)},
  author = {Teale,  Andrew M. and Helgaker,  Trygve and Savin,  Andreas and Adamo,  Carlo and Aradi,  Bálint and Arbuznikov,  Alexei V. and Ayers,  Paul W. and Baerends,  Evert Jan and Barone,  Vincenzo and Calaminici,  Patrizia and Cancès,  Eric and Carter,  Emily A. and Chattaraj,  Pratim Kumar and Chermette,  Henry and Ciofini,  Ilaria and Crawford,  T. Daniel and De Proft,  Frank and Dobson,  John F. and Draxl,  Claudia and Frauenheim,  Thomas and Fromager,  Emmanuel and Fuentealba,  Patricio and Gagliardi,  Laura and Galli,  Giulia and Gao,  Jiali and Geerlings,  Paul and Gidopoulos,  Nikitas and Gill,  Peter M. W. and Gori-Giorgi,  Paola and G\"{o}rling,  Andreas and Gould,  Tim and Grimme,  Stefan and Gritsenko,  Oleg and Jensen,  Hans Jørgen Aagaard and Johnson,  Erin R. and Jones,  Robert O. and Kaupp,  Martin and K\"{o}ster,  Andreas M. and Kronik,  Leeor and Krylov,  Anna I. and Kvaal,  Simen and Laestadius,  Andre and Levy,  Mel and Lewin,  Mathieu and Liu,  Shubin and Loos,  Pierre-Fran\c{c}ois and Maitra,  Neepa T. and Neese,  Frank and Perdew,  John P. and Pernal,  Katarzyna and Pernot,  Pascal and Piecuch,  Piotr and Rebolini,  Elisa and Reining,  Lucia and Romaniello,  Pina and Ruzsinszky,  Adrienn and Salahub,  Dennis R. and Scheffler,  Matthias and Schwerdtfeger,  Peter and Staroverov,  Viktor N. and Sun,  Jianwei and Tellgren,  Erik and Tozer,  David J. and Trickey,  Samuel B. and Ullrich,  Carsten A. and Vela,  Alberto and Vignale,  Giovanni and Wesolowski,  Tomasz A. and Xu,  Xin and Yang,  Weitao},
  year = {2022},
  pages = {28700–28781}
}

@article{Schollwck2011,
  title = {The density-matrix renormalization group in the age of matrix product states},
  volume = {326},
  ISSN = {0003-4916},
  url = {http://dx.doi.org/10.1016/j.aop.2010.09.012},
  number = {1},
  journal = {Ann Phys},
  publisher = {Elsevier BV},
  author = {Schollw\"{o}ck,  Ulrich},
  year = {2011},
  month = jan,
  pages = {96–192}
}

@article{Lieb1968,
  title = {{A}bsence of {M}ott {T}ransition in an {E}xact {S}olution of the {S}hort-{R}ange,  {O}ne-{B}and {M}odel in {O}ne {D}imension},
  volume = {20},
  ISSN = {0031-9007},
  url = {http://dx.doi.org/10.1103/PhysRevLett.20.1445},
  number = {25},
  journal = {Phys. Rev. Lett.},
  publisher = {American Physical Society (APS)},
  author = {Lieb,  Elliott H. and Wu,  F. Y.},
  year = {1968},
  month = jun,
  pages = {1445–1448}
}

@article{Higgott2019,
  title={Variational quantum computation of excited states},
  author={Higgott, Oscar and Wang, Daochen and Brierley, Stephen},
  journal={Quantum},
  volume={3},
  pages={156},
  year={2019},
  publisher={Verein zur F{\"o}rderung des Open Access Publizierens in den Quantenwissenschaften}
}

@article{Cadi2024,
  title={Folded spectrum vqe: {A} quantum computing method for the calculation of molecular excited states},
  author={Cadi Tazi, Lila and Thom, Alex JW},
  journal={J. Chem. Theory Comput.},
  volume={20},
  number={6},
  pages={2491--2504},
  year={2024},
  publisher={ACS Publications}
}

@article{Vdurivska2025,
  title={Quantum computing of the electronic structure of crystals by the variational quantum deflation algorithm},
  author={{\v{D}}uri{\v{s}}ka, Michal and Mih{\'a}likov{\'a}, Ivana and Fri{\'a}k, Martin},
  journal={Physica Scripta},
  volume={100},
  number={4},
  pages={045105},
  year={2025},
  publisher={IOP Publishing}
}

@article{Yamamoto2025,
  title={Quantum Error-Corrected Computation of Molecular Energies},
  author={Yamamoto, Kentaro and Kikuchi, Yuta and Amaro, David and Criger, Ben and Dilkes, Silas and Ryan-Anderson, Ciar{\'a}n and Tranter, Andrew and Dreiling, Joan M and Gresh, Dan and Foltz, Cameron and others},
  journal={arXiv preprint arXiv:2505.09133},
  year={2025}
}

@article{OLeary2025,
  title={Partitioned quantum subspace expansion},
  author={O'Leary, Tom and Anderson, Lewis W and Jaksch, Dieter and Kiffner, Martin},
  journal={Quantum},
  volume={9},
  pages={1726},
  year={2025},
  publisher={Verein zur F{\"o}rderung des Open Access Publizierens in den Quantenwissenschaften}
}

@article{Nakanishi2019,
  title={Subspace-search variational quantum eigensolver for excited states},
  author={Nakanishi, Ken M and Mitarai, Kosuke and Fujii, Keisuke},
  journal={Phys. Rev. Research},
  volume={1},
  number={3},
  pages={033062},
  year={2019},
  publisher={APS}
}

@article{Abdurakhimov2024,
  title={Technology and performance benchmarks of iqm's 20-qubit quantum computer},
  author={Abdurakhimov, Leonid and Adam, Janos and Ahmad, Hasnain and Ahonen, Olli and Algaba, Manuel and Alonso, Guillermo and Bergholm, Ville and Beriwal, Rohit and Beuerle, Matthias and Bockstiegel, Clinton and others},
  journal={arXiv preprint arXiv:2408.12433},
  year={2024}
}

@article{Sun2018,
  title={PySCF: the Python-based simulations of chemistry framework},
  author={Sun, Qiming and Berkelbach, Timothy C and Blunt, Nick S and Booth, George H and Guo, Sheng and Li, Zhendong and Liu, Junzi and McClain, James D and Sayfutyarova, Elvira R and Sharma, Sandeep and others},
  journal={Wiley Interdisciplinary Reviews: Computational Molecular Science},
  volume={8},
  number={1},
  pages={e1340},
  year={2018},
  publisher={Wiley Online Library}
}

@article{Deur2019,
  title={Ground and excited energy levels can be extracted exactly from a single ensemble density-functional theory calculation},
  author={Deur, Killian and Fromager, Emmanuel},
  journal={J. Chem. Phys.},
  volume={150},
  number={9},
  year={2019},
  publisher={AIP Publishing}
}

@article{Gould2026,
  title={“Ensemblization” of density functional theory},
  author={Gould, Tim and Kronik, Leeor and Pittalis, Stefano},
  journal={J. Chem. Phys.},
  volume={164},
  number={4},
  year={2026},
  publisher={AIP Publishing}
}

@article{Kitaev1995,
  title={Quantum measurements and the Abelian stabilizer problem},
  author={Kitaev, A Yu},
  journal={arXiv preprint quant-ph/9511026},
  year={1995}
}

@article{Aspuru-Guzik2005,
  title={Simulated quantum computation of molecular energies},
  author={Aspuru-Guzik, Al{\'a}n and Dutoi, Anthony D and Love, Peter J and Head-Gordon, Martin},
  journal={Science},
  volume={309},
  number={5741},
  pages={1704--1707},
  year={2005},
  publisher={American Association for the Advancement of Science}
}

@article{McArdle2020,
  title={Quantum computational chemistry},
  author={McArdle, Sam and Endo, Suguru and Aspuru-Guzik, Al{\'a}n and Benjamin, Simon C and Yuan, Xiao},
  journal={Rev. Mod. Phys.},
  volume={92},
  number={1},
  pages={015003},
  year={2020},
  publisher={APS}
}

@inproceedings{Gundlach2025,
  title={Quantum Advantage in Computational Chemistry?},
  author={Gundlach, Hans and Sharkey, Keeper and Lynch, Jayson and Hazoglou, Victoria and Hsu, Kung-Chuan and Dukatz, Carl and Crane, Eleanor and Walczyk, Karin and Bodziak, Marcin and Galatsanos-Dueck, Johannes and others},
  booktitle={2025 IEEE International Conference on Quantum Computing and Engineering (QCE)},
  volume={1},
  pages={2289--2299},
  year={2025},
  organization={IEEE}
}

@article{Bauer2020,
  title={Quantum algorithms for quantum chemistry and quantum materials science},
  author={Bauer, Bela and Bravyi, Sergey and Motta, Mario and Chan, Garnet Kin-Lic},
  journal={Chem. Rev.},
  volume={120},
  number={22},
  pages={12685--12717},
  year={2020},
  publisher={ACS Publications}
}

@book{Engel2011,
  title={Density functional theory},
  author={Engel, Eberhard},
  year={2011},
  publisher={Springer}
}

@article{Ding2024,
  title={Ground and excited states from ensemble variational principles},
  author={Ding, Lexin and Hong, Cheng-Lin and Schilling, Christian},
  journal={Quantum},
  volume={8},
  pages={1525},
  year={2024},
  publisher={Verein zur F{\"o}rderung des Open Access Publizierens in den Quantenwissenschaften}
}

@book{Klessinger1995,
  title={Excited states and photochemistry of organic molecules},
  author={Klessinger, Martin and Michl, Josef},
  year={1995},
  publisher={VCH, New York}
}

@article{Sim2018,
  title={Quantum computer simulates excited states of molecule},
  author={Sim, Sukin and Romero, Jonathan and Johnson, Peter D and Aspuru-Guzik, Al{\'a}n},
  journal={Physics},
  volume={11},
  pages={14},
  year={2018},
  publisher={APS}
}

@article{Chen2025,
  title={Landscape Analysis of Excited States Calculation over Quantum Computers},
  author={Chen, Hengzhun and Li, Yingzhou and Lu, Bichen and Lu, Jianfeng},
  journal={arXiv preprint arXiv:2512.16539},
  year={2025}
}

@article{Perdew1992,
  title={Accurate and simple analytic representation of the electron-gas correlation energy},
  author={Perdew, John P and Wang, Yue},
  journal={Phys. Rev. B},
  volume={45},
  number={23},
  pages={13244},
  year={1992},
  publisher={APS}
}

@article{Perdew1996,
  title={Generalized gradient approximation made simple},
  author={Perdew, John P and Burke, Kieron and Ernzerhof, Matthias},
  journal={Phys. Rev. Lett.},
  volume={77},
  number={18},
  pages={3865},
  year={1996},
  publisher={APS}
}

@article{Marques2012,
  title={Libxc: A library of exchange and correlation functionals for density functional theory},
  author={Marques, Miguel AL and Oliveira, Micael JT and Burnus, Tobias},
  journal={Comput. Phys. Commun.},
  volume={183},
  number={10},
  pages={2272--2281},
  year={2012},
  publisher={Elsevier}
}

@article{Ma2022,
  title={Evolving symbolic density functionals},
  author={Ma, He and Narayanaswamy, Arunachalam and Riley, Patrick and Li, Li},
  journal={Sci. Adv.},
  volume={8},
  number={36},
  pages={eabq0279},
  year={2022},
  publisher={American Association for the Advancement of Science}
}

@article{Luise2025,
  title={Accurate and scalable exchange-correlation with deep learning},
  author={Luise, Giulia and Huang, Chin-Wei and Vogels, Thijs and Kooi, Derk P and Ehlert, Sebastian and Lanius, Stephanie and Giesbertz, Klaas JH and Karton, Amir and Gunceler, Deniz and Battaglia, Stefano and others},
  journal={arXiv preprint arXiv:2506.14665},
  year={2025}
}

@article{Adriano2026,
  title={Quantum Simulation of Electronic Structure using Quantum Density Functional Theory on a Programmable Integrated Photonic Circuit},
  author={Adriano, Giovanni and Rajamani, Akilan and Hoch, Francesco and Labib, Farrokh and Zaouri, Nadja Z and Caruccio, Eugenio and Carvacho, Gonzalo and Spagnolo, Nicol{\`o} and Albiero, Riccardo and Corrielli, Giacomo and others},
  journal={arXiv preprint arXiv:2611.04694},
  year={2026}
}

@article{Perdew1999,
  title={Accurate density functional with correct formal properties: A step beyond the generalized gradient approximation},
  author={Perdew, John P and Kurth, Stefan and Zupan, Ale{\v{s}} and Blaha, Peter},
  journal={Phys. Rev. Lett.},
  volume={82},
  number={12},
  pages={2544},
  year={1999},
  publisher={APS}
}

@article{Becke1993,
  title={Density-functional thermochemistry. III. The role of exact exchange},
  author={Becke, Axel D},
  journal={J. Chem. Phys.},
  volume={98},
  number={7},
  pages={5648--5652},
  year={1993},
  publisher={American Institute of Physics}
}

@article{Woods2019,
  title={Computing the self-consistent field in Kohn--Sham density functional theory},
  author={Woods, Nick D and Payne, MC and Hasnip, PJ},
  journal={Journal of Physics: Condensed Matter},
  volume={31},
  number={45},
  pages={453001},
  year={2019},
  publisher={IOP Publishing}
}

@article{Gould2021_2,
  title={Double excitations in molecules from ensemble density functionals: Theory and approximations},
  author={Gould, Tim and Kronik, Leeor and Pittalis, Stefano},
  journal={Phys. Rev. A},
  volume={104},
  number={2},
  pages={022803},
  year={2021},
  publisher={APS}
}

\clearpage

\section{Supplementary Information}\label{sec:Appendix}

\subsection{SI: Further Details on Theory}\label{subsec:AppendixFurtherDetailsOnTheory}

\subsubsection{\texorpdfstring{Details on the Ensemble KS-Loop \color{blue}(1,2,3,4,5 in Fig.~1/4) \color{black}}{Details on the Ensemble KS-Loop (1,2,3,4,5)}}\label{subsubsec:AppendixDetailsOnEnsembleKS-Loop}

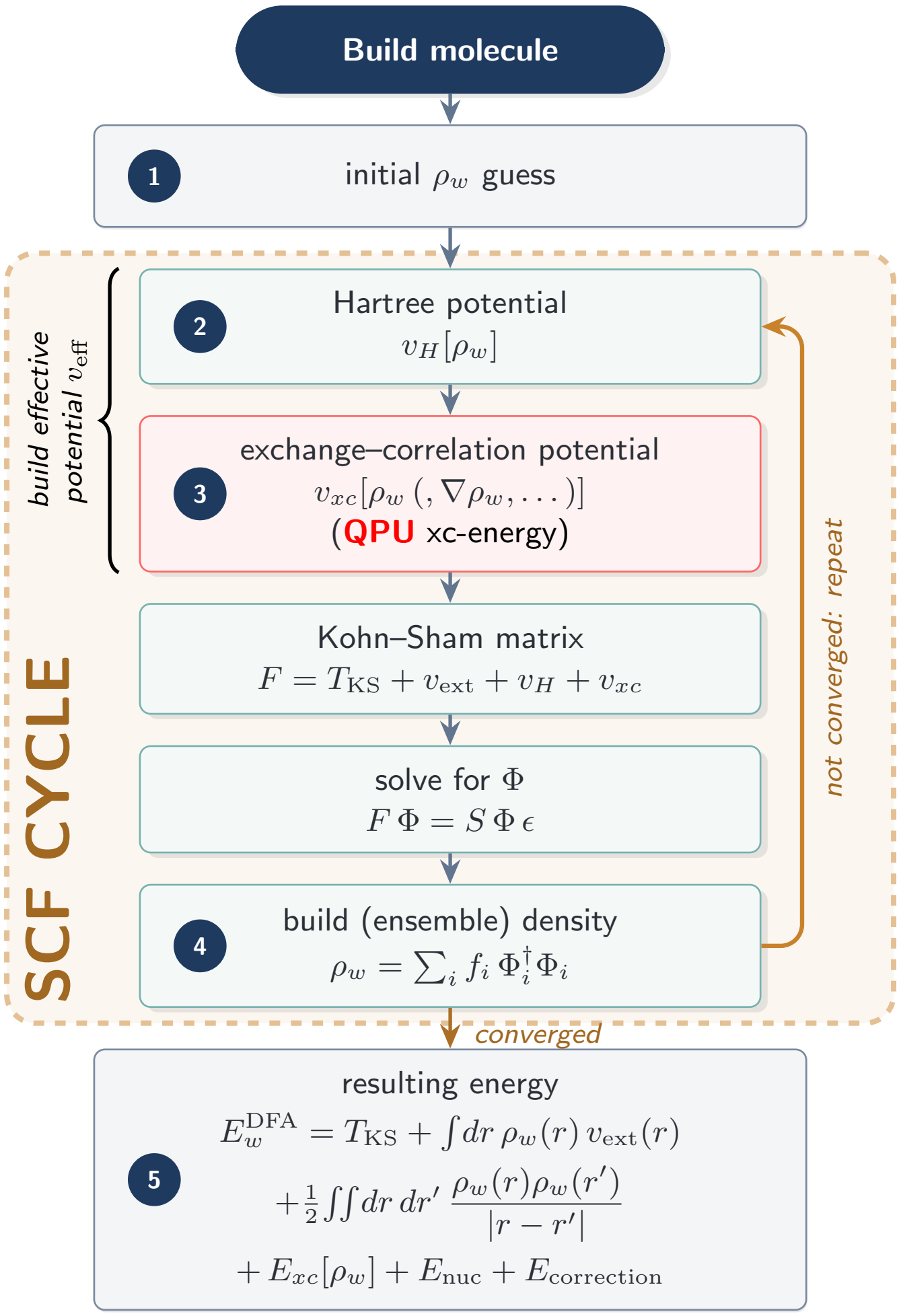
\begin{figure}[ht]
\centering
\scalebox{1}{
\begin{tikzpicture}[
    node distance=3mm,
    font=\small\sffamily,
    text=ink,
    card/.style={rounded corners=3pt, draw=black!15, fill=white, line width=0.5pt,
                 minimum width=6.1cm, minimum height=1cm, align=center, inner sep=6pt,
                 drop shadow={opacity=0.18, shadow xshift=2pt, shadow yshift=-1.5pt}},
    card2/.style={rounded corners=3pt, draw=navy!60, fill=navy!5, line width=0.5pt,
                 minimum width=7cm, minimum height=1cm, align=center, inner sep=6pt,
                 drop shadow={opacity=0.18, shadow xshift=0.3pt, shadow yshift=-0.7pt}},
    pot/.style={card, draw=teal!60, fill=teal!5},
    lin/.style={card, draw=red!60, fill=red!5},
    pill/.style={card, rounded corners=0.45cm, fill=navy, draw=navy, text=white,
                 minimum width=4.2cm, minimum height=0.85cm, font=\small\sffamily\bfseries},
    final/.style={card2, draw=amber!80, fill=amber!8, line width=0.8pt},
    badge/.style={circle, fill=navy, text=white, minimum size=5.2mm, inner sep=0pt,
                  font=\scriptsize\sffamily\bfseries},
    flow/.style={-{Stealth[length=2.4mm,width=2mm]}, line width=1pt, color=navy!70},
    cyc/.style={-{Stealth[length=2.4mm,width=2mm]}, line width=1.2pt, color=amber,
                rounded corners=6pt},
    tag/.style={font=\footnotesize\sffamily\itshape},
]

% ---------- nodes ----------
\node[pill] (build) {Build molecule};

\node[card2, below=of build] (guess) {initial $\rho_w$ guess};

\node[pot, below=4mm of guess] (hartree)
  {Hartree potential\\[1pt] $v_H[\rho_w]$};

\node[lin, below=of hartree] (xc)
  {exchange--correlation potential\\[1pt]
   $v_{xc}[\rho_w\,(,\nabla\rho_w,\dots)]$\\[1pt]
   (\color{red}\textbf{QPU} \color{black} xc-energy)};

\node[pot, below=of xc] (ks)
  {Kohn--Sham matrix\\[1pt]
   $F = T_{\mathrm{KS}} + v_{\mathrm{ext}} + v_H + v_{xc}$};

\node[pot, below=of ks] (solve)
  {solve for $\Phi$\\[1pt] $F\,\Phi = S\,\Phi\,\epsilon$};

\node[pot, below=of solve] (density)
  {build (ensemble) density\\[1pt]
   $\rho_w = \sum_i f_i\,\Phi_i^\dagger \Phi_i$};

\node[card2, below=4mm of density] (energy)
  {resulting energy\\[3pt]
   $E_w^{\mathrm{DFA}} = T_{\mathrm{KS}} + \int\! dr\,\rho_w(r)\,v_{\mathrm{ext}}(r)$\\[3pt]
   $+ \tfrac12\!\iint\! dr\,dr'\,\dfrac{\rho_w(r)\rho_w(r')}{|r-r'|}$\\[3pt]
   $+\,E_{xc}[\rho_w] + E_{\mathrm{nuc}} + E_{\mathrm{correction}}$};

% ---------- SCF panel ----------
\begin{scope}[on background layer]
  \node[fit=(hartree)(xc)(ks)(solve)(density), inner xsep=13mm, inner ysep=1.5mm,
        rounded corners=8pt, fill=amber!7, draw=amber!50, dashed, line width=1.5pt]
        (scf) {};
\end{scope}
\node[rotate=90, anchor=north west, tag, text=amber!80!black, font=\LARGE\sffamily\bfseries]
  at ([xshift=1mm,yshift=1mm]scf.south west) { \textbf{SCF CYCLE}};

% ---------- step badges (hypertargets) ----------
\node[badge, xshift=6mm] at (guess.west)   {1};
\node[badge, xshift=6mm] at (hartree.west) {2};
\node[badge, xshift=6mm] at (xc.west)      {3};
\node[badge, xshift=6mm] at (density.west) {4};
\node[badge, xshift=6mm] at (energy.west) {5};

% ---------- effective-potential brace ----------
\draw[decorate, decoration={brace, amplitude=5pt, mirror}, black, line width=1pt]
  ([xshift=-2mm]hartree.north west) -- ([xshift=-2mm]xc.south west)
  node[rotate=90, midway, yshift=6mm, align=center, tag, text=black!80!black]
  {build effective\\potential $v_{\mathrm{eff}}$};

% ---------- main flow ----------
\draw[flow] (build) -- (guess);
\draw[flow] (guess) -- (hartree);
\draw[flow] (hartree) -- (xc);
\draw[flow] (xc) -- (ks);
\draw[flow] (ks) -- (solve);
\draw[flow] (solve) -- (density);
\draw[flow, color=amber!85!black] (density) -- (energy)
  node[midway, right=3pt,yshift=-.75mm, tag, text=amber!80!black] {converged};

% ---------- SCF loop-back ----------
\coordinate (lx) at ($(density.east)+(4mm,0)$);
\draw[cyc] (density.east) -- (lx) |- (hartree.east);
\node[rotate=90, tag, text=amber!80!black]
  at ($(lx |- ks.east)+(3.2mm,0)$) {not converged: repeat};

\end{tikzpicture}
}
    
    \caption{More detailed depiction of the KS-loop for the ensemble DFA case, where key changes compared to regular DFA are marked. The numbers are referenced throughout the text to make all the changes, corrections and extensions tractable.}
    \label{fig:KSLoopSchematicDetailed}
\end{figure}

The KS-loop and its changes were specified in broad strokes in the main text of the manuscript. Further details are added in this addendum. Fig.~\ref{fig:KSLoopSchematicDetailed} serves hereby as a guide and a more elaborate version of Fig.~\ref{fig:KSLoopSchematic}. Initially, the molecule is built according to the input geometry and nuclei. Thus the Hamiltonian itself is determined, i.e., the interaction $W$, the single-body part $h$ and the nuclear repulsion $E_{\text{nuc}}$. Additionally, a first density guess is formulated \hyperlink{first}{\color{blue}(1)\color{black}}. This density needs to reflect the ensemble character, that this workflow is built around. Essentially, what previously was a ground-state density guess is changed for a guess which consists of both ground and excited state contributions. This is achieved by utilizing an ensemblizised occupation number vector (\hyperlink{ModifyingOccupationNumberVectors}{\textit{Modifying Occupation Number Vectors}}). The initial density guess is subsequently used to calculated the effective potential. This potential is used as a non-interacting stand-in of the electron-pair-interaction which is represented by two different contributions. On the one hand, the Hartree-potential $v_H$ \hyperlink{second}{\color{blue}(2)\color{black}} gauges the classical Coulomb-interaction and is straight forward to calculate as
\begin{equation}
    v_H(r) = \int dr' {\rho_w(r)}\Big/{|r-r’|}.
\end{equation}In principle, this is already modified to its ensemble version by the appropriate input density. However, simply using this leads to ghost-interactions - unphysical interactions between different eigenstates. To avoid their input, a ghost-interaction correction needs to be considered after the convergence of the SCF-cycle (\ref{subsubsec:Correction:Ghost-InteractionError}). The quantum effects are described by the exchange-correlation potential $v_{xc}(\rho_w)$ \hyperlink{third}{\color{blue}(3)\color{black}}. As the true $v_{xc}$ is difficult to determine, this is approximated by the DFA and thus is the point in which for our scheme QPUs enter the picture, as we use QPU-results to custom build functionals for the ensemble DFA formalism. Obtaing the xc-energies from QPU-calculations is specified in \ref{subsubsec:VQDFindingTheXC-Energy}, to which subsequently a DFA - here PW92 and PBE - is fitted \ref{subsubsec:DetailsOnTheDFA-Energy}. Additional corrections to this potential are specified in Secs.~\ref{subsubsec:Correction:Ghost-InteractionError}, \ref{subsubsec:Correction:Singlet-TripletSplitting} and \ref{subsubsec:Correction:OrderingChanges}. Additionally, certain extensions - as mentioned in the main text under \hyperlink{Extension:Recombined-Functional}{\textit{Extension: Recombined-Functional}} and \hyperlink{Extension:MoreElectrons}{\textit{Extension: More Electrons}} - are used to maximize the usefulness of the xc-potential. These different contributions are subsequently summed up to give the KS-matrix, that is, due to its non-interacting character, easily solved. Based on the eigenvectors of this KS-matrix, the new ensemble density is built where again the ensemble occupation number vector needs to be considered to ensure the ensemble characteristics being reflected within the density \hyperlink{fourth}{\color{blue}(4)\color{black}}. This self-consistency-cycle is repeated until the density converges, where then the final energy is calculated with the addition of the aforementioned corrections \hyperlink{fourth}{\color{blue}(5)\color{black}}. Specifically, this includes the ghost-interaction-, singlet-triplet- and ordering-corrections (\ref{subsubsec:Correction:Ghost-InteractionError}, \ref{subsubsec:Correction:Singlet-TripletSplitting} and \ref{subsubsec:Correction:OrderingChanges}).

\subsubsection{\texorpdfstring{VQD and Finding the XC-Energy \color{blue}(3 in Fig.~1/4) \color{black}}{VQD and Finding the XC-Energy (3)}}\label{subsubsec:VQDFindingTheXC-Energy}
The process of finding the xc-energy is where quantum computing is of use. We focus in this work on variational quantum deflation (VQD) as this is an algorithm that can give results within the current NISQ-regime \cite{Higgott2019, Vdurivska2025}. This part can easily be swapped for QSE \cite{OLeary2025} or QPE \cite{Kitaev1995,Aspuru-Guzik2005,Yamamoto2025} while reusing the rest of the workflow. VQD at its core is reliant on a variational principle, the simpler Rayleigh-Ritz variational principle, where the expectation value of the Hamiltonian is minimized with respect to a given circuit-ansatz - here UCCSD. The Hamiltonian is thereby mapped from antisymmetric fermions onto the symmetric qubits, where here Jordan-Wigner-mapping was used \cite{Jordan1928, Tilly2022}. To achieve excited states, overlaps with the ground-state and lower excitations are additionally penalized with the penalization strengths $\lambda_i$, resulting in the expression
\begin{equation}
    \bra{0} U^\dagger(\theta_i) H U(\theta_i) \ket{0}
    + \sum_{j<i} \lambda_j \bra{0} U^\dagger(\theta_j) U(\theta_i) \ket{0}
\end{equation}
which needs to be minimized. For the noisy tests, Zero-Noise-Extrapolation was used to mitigate some of the errors. From the VQD-angles that minimize the expectation, it is straight-forward to find the 1RDM corresponding to the specific eigenstates. The corresponding Pauli-Strings are typically measured in calculating the expectation value of the Hamiltonian. Based on those two ingredients, the eigenenergies and the 1RDMs, the xc-energy can be calculated as 
\begin{align}
    &E_{xc}^w = E_w - E_{\text{nuc}} - E_H^w - E_{1-\text{part}}^w \\
    = E_w - &E_{\text{nuc}} - \frac{1}{2} \sum_{iklmn} w_i \gamma_{kl}^{(i)} W_{klmn} \gamma_{mn}^{(i)} - \sum_i w_i \text{Tr} (h \gamma_i) \nonumber 
\end{align}
i.e.~the total weighted energy from which the Hartree energy $E_H^w$ as well as the single-body energy $E_{1-\text{part}}^w$ are subtracted. The Hartree energy is calculated as ghost-interaction-free (SI \ref{subsubsec:Correction:Ghost-InteractionError}). For singlet and double excitations, the exchange energy between, in this case, the HOMO and LUMO are additionally subtracted in accordance with the later discussed singlet-triplet-correction (see \ref{subsubsec:Correction:Singlet-TripletSplitting}). Alongside $E_{xc}^w$, the ensemble density and density gradient (in the case of GGAs) need to be saved as well, a straight froward task given that the 1RDM is already measured for the previous task. The $E_{xc}^w$, $\rho_w$ and $\nabla \rho_w$ are then used to fit DFAs, in this work PW92 as LDA \cite{Perdew1992} and PBE as GGA \cite{Perdew1996}. See \ref{subsubsec:DetailsOnTheDFA-Energy} for details on these DFAs. Using machine learning for finding an approximation, general neural networks and symbolic regression, is a straight forward extension \cite{Ma2022,Luise2025}, however, given the amount of data available and the quality of data coming from noisy QPUs, going with a simple DFA-fit is the less flexible but more controlled option.

\subsubsection{\texorpdfstring{Details on the DFA \color{blue}(3 in Fig.~1/4) \color{black}}{Details on the DFA (3)}}\label{subsubsec:DetailsOnTheDFA-Energy}
The via QPUs obtained xc-energy is subsequently used to build an ensemble functional approximation. As the quantity that is easily obtained by QPU-calculations is the total exchange-correlation energy and not the density of that energy, we opted for using well-established approximations and fit them to our ensemble cases. This has the advantage of giving a more restrictive fit making it more robust to noisy QPU-results. To that end, two different approximations were tried and applied throughout this work, both a local density approximation (LDA) as well as a generalized gradient approximation (GGA). For the LDA side, the PW92 approximation was employed \cite{Perdew1992}. Only unpolarized settings were investigated. The exchange correlation energy density is split up into its two constituent parts, the exchange and the correlation part
\begin{equation}
    \epsilon_{xc}^{\text{LDA}}[\rho] = \epsilon_{x}^{\text{LDA}}[\rho] + \epsilon_{c}^{\text{LDA}}[\rho] .
\end{equation}
The exchange part, coming from the antisymmetric exchange symmetry of fermions, is then of the form for the uniform electron gas (UEG)
\begin{equation}
    \epsilon_{x}^{\text{LDA}}[\rho] = - C_x \rho ^{1/3}
\end{equation}
where $C_x$ is a coefficient which is calculated to be $C_x = 3/4 (3/\pi)^{1/3}$. We are only taking this value as a starting point as we are not fitting to the uniform electron gas but small molecules calculatable on current generation NISQ devices. More importantly, this is only true for the ground state approximation in the UEG. For any ensemble considering not purely the ground state, it is sensible to fit this value. All the other parts of the energy density (i.e.~the difference to the exact energy value) get shifted into the correlation energy density. The correlation accounts for all other contributions to the energy and it is not calculable unless the energy as a whole is exactly solved. The approximation used here is of the form
\begin{align}
    &r_s = (3/ 4 \pi \rho)^{1/3} \nonumber \\
    \epsilon_c^{\text{LDA}}&[\rho] = - 2 a_0 (1+\alpha_1 r_s) \\
    &\log(1 + 1/(2 \alpha_1 (\beta_1 \sqrt{r_s} + \beta_2 r_s + \beta_3 \sqrt{r_s}^3 + \beta_4 r_s^2)) \nonumber 
\end{align}
where $r_s$ is the Wigner-Seitz-radius. The typical values used for this approximations \cite{Perdew1992} are
\begin{align}
        &a_0 = 0.031091
        &&\alpha_1 = 0.21370
        &&&\beta_1 = 7.5957 \\
        &\beta_2 = 3.5876 
        &&\beta_3 = 1.6382
        &&&\beta_4 = 0.49294 . \nonumber
\end{align}
Those values are fitted to give the total ensemble xc-energy obtained from QPUs for the given densities. 

GGA promises a higher precision at the cost of a more complicated and thus more computationally complex functional approximation which also includes corrections with respect to the gradient of the electron density. The here proposed strategy is identically to the previously laid out LDA case with a more complicated approximation, where we chose PBE as the specific form \cite{Perdew1996}. The explicit formula for the exchange part is then the LDA-exchange moderated by a gradient-dependent factor $F_x$
\begin{align}
    &\epsilon_{x}^{\text{GGA}}[\rho, \nabla\rho] = \epsilon_x^{\text{LDA}}[\rho] F_x[\rho, \nabla\rho] \nonumber \\
    &s = \frac{|\nabla \rho|}{2 k_F \rho} \hspace{1cm} k_F = (3 \pi^2 \rho)^{1/3} \\
    &F_x = 1 + k - k \bigg/ \bigg(1 + \frac{\mu s^2}{k}\bigg) \nonumber
\end{align}
while the correlation has the addition of $H$ as gradient correction
\begin{align}
    &\epsilon_{c}^{\text{GGA}}[\rho, \nabla\rho] = \epsilon_c^{\text{LDA}}[\rho] + H[\rho, \nabla\rho] \nonumber \\
    &A  = \frac{ \beta_c / \gamma }{\text{exp}(-\epsilon_c^{\text{LDA}}/\gamma) - 1} \hspace{1cm}
    k_s = \sqrt{ \frac{4 k_F}{\pi} } \\
    &t  = \frac{| \nabla \rho |}{2 k_s \rho } \hspace{1cm}
    H = \gamma \log \left( 1 + \frac{\beta_c}{\gamma} t^2 \frac{1 + A t^2}{1 + A t^2 + A^2 t^4} \right) . \nonumber
\end{align}
Thus, additional variables need to be considered and thus fitted to the QPU-data. Those are
\begin{align}
    &\kappa = 0.804
    &&\mu = 0.066725 \pi^{2/3} \\
    &\gamma = 0.031091 
    &&\beta_c = 0.06672455 . \nonumber
\end{align}
The specific functional approximations considered in this work were chosen for their widespread use. Other approximations \cite{Marques2012}, higher derivatives of the density like in Meta-GGAs \cite{Perdew1999} or hybrid functionals \cite{Becke1993} would be, while beyond the scope of this work, an interesting extension of this work.

\subsubsection{\texorpdfstring{Extension: Triplet Ground-State \color{blue}(3 in Fig.~1/4) \color{black}}{Extension: Triplet Ground-State (3)}}\label{subsubsec:Extension:TripletGround-State}
An advantage of ensemble DFA and our implementation thereof takes effect with regards to molecules exhibiting a triplet state as ground-state. Examples of such molecules would be NH or O$_2$. This is related to the existance of two molecular orbitals which are energetically at the Fermi-level, meaning that - according to Hund's rule - the triplet superposition of these two orbitals is energetically favorable. While a straight forward application of the to this point described methodology would give energies, the ordering turns out to be false and the reordering described in Sec.~\ref{subsubsec:Correction:OrderingChanges} would falsely claim degenerate states. This comes down to the fact, that the ground state functional has only been trained with systems whose ground state is of the form $\ket{\uparrow \downarrow, -}$. Our ground state DFA is therefor incapable of accurately describing a triplet ground state. We do have additional information about triplet states and their corresponding functionals from our derivation. As such, one can simply build a 'triplet-ground-state-functional' using the methodology laid out previously in describing the \hyperlink{Extension:Recombined-Functional}{\textit{Recombined-functional}} by choosing $n_{\text{ground-state}} = n_{\text{singlet-exc}} = n_{\text{double-exc}} = 0$ while setting $n_{\text{triplet-exc}} = 1$. As a result of this reshuffling of states and the nature of these states, further adaptation is needed for the excitations. Due to the molecular orbitals - or more precisely the KS-orbitals - having equal energies associated with them, it does not make sense to chose one of them as a doubly occupied and the other as a unoccupied orbital. As such, the state that is expected to exist as first (and second) excitation is of the type
\begin{equation}
    \ket{1} \propto \ket{..., \uparrow \downarrow, \uparrow \downarrow, -, -} + \ket{..., \uparrow \downarrow, -, \uparrow \downarrow, -} .
\end{equation}
To represent this type of state accurately with our functional approximation toolbox, again a modification was made. Instead of heaving a $w=(1/2,1/2)$-ensemble-xc-functional with $n_{\text{ground-state}}=1$, we set $n_{\text{ground-state}}=1/2$ alongside $n_{\text{double-exc}}=1/2$ with the occupation number vector $f=[...,2,2,1,1,0,0,...]$ to properly account for the state that is written above. Additionally, as half of the double excitation is represented in the exchange-correlation value, the $K_{hl}$ enters with half of the usual value. The same is the case for the second excitation.

\subsubsection{\texorpdfstring{Correction: Ghost-Interaction Error \color{blue}(2, 3, 5 in Fig.~1/4) \color{black}}{Correction: Ghost-Interaction Error (2, 3, 5)}}\label{subsubsec:Correction:Ghost-InteractionError}
One error that naturally arises when ensemblising the KS-loop is known as the ghost-interaction error \cite{Gould2026}. Unphysical pseudo-interactions between ground and excited states arise when shifting from the ground state 1RDM and density to their ensemble counterparts. The here described error influences both the Hartree energy as well as the xc-part. For the latter, the ghost interaction was removed on the level of the \textit{training data generation} (Sec.~\ref{subsubsec:VQDFindingTheXC-Energy}) resulting in a ghost-interaction-free xc-potential. 
For of the Hartree-energy $\sum_{ijkl} \gamma^w_{ij} W_{ijkl} \gamma^w_{kl}$ ghost-interaction terms like $w_0 w_1 \gamma^{(0)} W \gamma^{(1)}$ naturally arise when \textit{ensemblifying} the occupation number vector. To avoid an erroneous ensemble energy, a Ghost-Interaction-Correction
\begin{align}
    E_{\text{c}} = &- \sum_{ijkl} \gamma_{ij}^w W_{ijkl} \gamma_{kl}^w + \sum_m w_m \sum_{ijkl} \gamma_{ij}^{(m)} W_{ijkl} \gamma_{kl}^{(m)} 
\end{align}
is subtracted after the Kohn-Sham loop converged.

\subsubsection{\texorpdfstring{Correction: Singlet-Triplet Splitting \color{blue}(3, 5 in Fig.~1/4) \color{black}}{Correction: Singlet-Triplet Splitting (3, 5)}}\label{subsubsec:Correction:Singlet-TripletSplitting}
Obtaining the correct singlet-triplet gap is for our implementation a nontrivial task. This is akin to density-driven correlations identified by Gould et al.~\cite{Gould2026}. Our formalism can, in principle, deal with the differences in singlet and triplet excitations directly as we are not purely reusing ground state functional approximations. However, either due to the rigid structure given by the fitted function or due to more inherent properties, we found that this limits the generalizability of the ensemble functional. Thus, the size of the singlet-triplet energy split is explicitly gauged from the exchange energy of the orbital between which the excitations take place. This value is then subtracted from the singlet- and double-excitation-contributions from the training data, here shown explicitly for the H$_2$ case
\begin{align}
    E_{xc}^w &= E_{xc, \text{uncorrected}}^w \\ 
    &- 2 (w_2+w_3) \ \frac{1}{2} \int dr dr' \rho_h(r,r') \rho_l(r',r) \big/ {|r-r'|} . \nonumber
\end{align}
Later, after the Kohn-Sham-optimization, the equivalent term is re-added to the final result as part of $E_{\text{correction}}$.

\subsubsection{\texorpdfstring{Correction: Ordering Changes \color{blue}(5 in Fig.~1/4) \color{black}}{Correction: Ordering Changes (5)}}\label{subsubsec:Correction:OrderingChanges}
Compared to a method like TDDFT, ensemble DFA as it is implemented here does not explicitly enforce energy ordering. Given an inaccurate functional approximation, it is possible to end up with a situation where some energy is claimed to be the higher energy while actually having a lower value associated with it. Our code allows for the correction of this problem. In such an event, the ensemble energy is redistributed between the different eigenenergies which overlap such that the correct ordering is restored. Within the bounds of the ensemble DFT formalism, it takes the current ensemble energy at face value, only changing the way the energy is distributed e.g.~changing $E_w=w_0 E_0 + w_1 E_1 = \tilde{w}_0 \tilde{E}_0 + \tilde{w}_0 \tilde{E}_1$. This is more principled than a simple reordering as there one would have to use an ensemble energy in which lower energies are missing - a striking violation of the GOK-variational-principle. It is however important to emphasize that in tests the difference between those methods is minor as it mostly occurs when energies are degenerate or near-degenerate.

\subsection{SI: Local Density Approximation (LDA)}\label{subsec:ResultsLDA}

\begin{figure}[!ht]
    \centering
    \begin{subfigure}
        \centering
        \includegraphics[width=.7\linewidth]{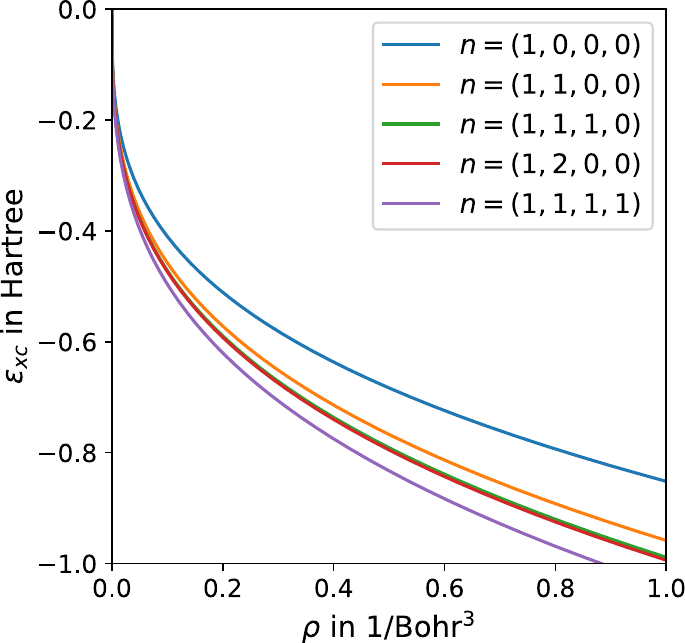}
    \end{subfigure}
    \caption{The fitted XC-energy-density of the noiseless LDA with the numbers in brackets specifying the contributions of the ground-state, triplet-excitation, singlet-excitation and double excitation in this order.}
    \label{fig:Appendix:XCEnergyDensity_LDA}
\end{figure}

Initially, a local density approximation, PW-92 \cite{Perdew1992}, was fitted to noiseless QPU datapoints obtained from H$_2$, HHe$^+$ and He$_2^{2+}$ dissociation curves with the fit values collected in Tab.~\ref{tab:NoislessLDAFitParameters}. Subsequently, energies for points on the aforementioned dissociation curves were calculated in the KS-manner improving the DFA-fit-values without the need for additional quantum computations. The thus obtained exchange-correlation energy density $\epsilon_{xc}$ is plotted in Fig.~\ref{fig:Appendix:XCEnergyDensity_LDA}. Recombined-functionals including more high-energy state information tend to have more negative xc-energy densities. This can partially be explained by some part of the positive energy getting shifted into the singlet-triplet-correction, however that does not explain that phenomenon already being present in the $w=(1/2,1/2)$-functional. In that case, we have to assume that the electron density for the excited state is being forced into a more distributed form.

\begin{figure}[!ht]
    \centering
    \begin{subfigure}
        \centering
        \includegraphics[width=1\linewidth]{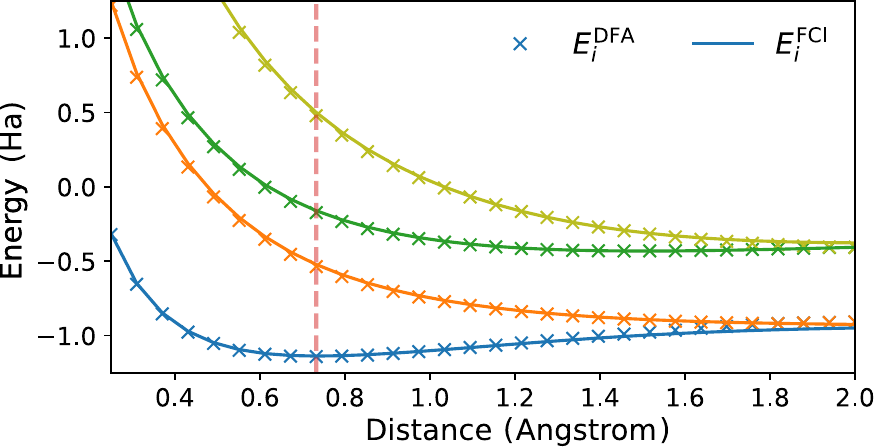}
    \end{subfigure}
    
    \begin{subfigure}
        \centering
        \includegraphics[width=1\linewidth]{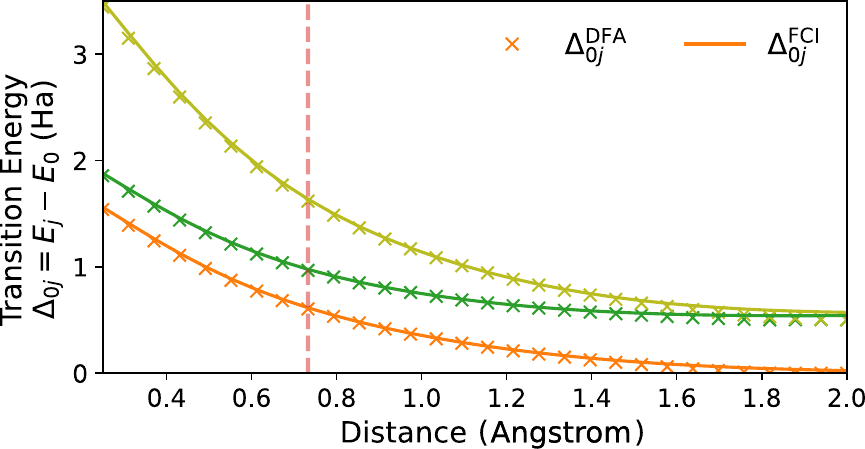}
    \end{subfigure}
    \caption{H$_2$-dissociation curve in Sto3g using the LDA-DFA with the energies in the top and transition energies in the bottom panel.}
    \label{fig:Appendix:HydrogenDimerSto3gLDA}
\end{figure}

The functional approximation was tested on the molecules it was originally trained for, i.e., the H$_2$ in STO-3G basis. Fig.~\ref{fig:Appendix:HydrogenDimerSto3gLDA} shows that good agreement was achieved throughout distances between 0.25 and 2 Angstrom despite the functional being only trained on data from between 0.5 and 1 Angstrom. An additional highlight is the highest of the 4 energy curves as this one is a double excitation, two electrons being excited as opposed to just one, an excitation-type that TDDFT is known to struggle with. 

\begin{figure}[!ht]
    \centering
    \begin{subfigure}
        \centering
        \includegraphics[width=1\linewidth]{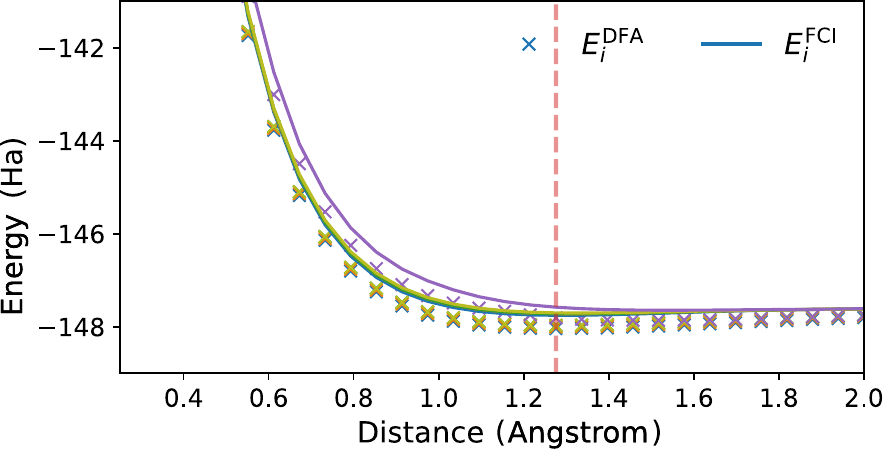}
    \end{subfigure}
    
    \begin{subfigure}
        \centering
        \includegraphics[width=1\linewidth]{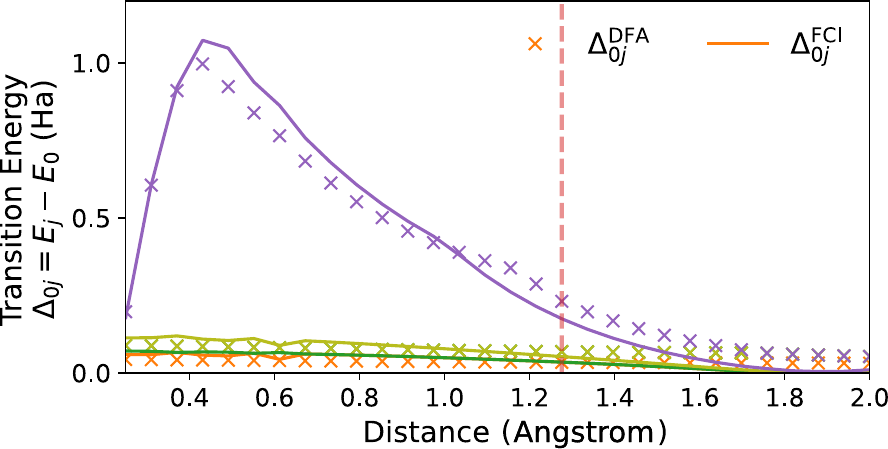}
    \end{subfigure}
    \caption{O$_2$-dissociation curve in Sto3g using the LDA-DFA with the energies in the top and transition energies in the bottom panel.}
    \label{fig:Appendix:OxygenDimerSto3gLDA}
\end{figure}

Fig.~\ref{fig:Appendix:HydrogenDimerCcpvdzLDA} shows the same molecule, but in a considerably larger basis set, cc-pVDZ. This serves as a test of the \hyperlink{Extension:Recombined-Functional}{\textit{"Recombined"-hypothesis}} of this work as "newly built" ensemble functional approximations are needed in order to go beyond the so far seen excited states. As can be seen in said figure, this works well for the here tested lowest 5 energies. In particular, below 1.1 Angstrom, the lowest states are all single excitations and thus the "non-recombined" version of the functional would be incapable of finding these two if no other training data is included. Beyond this point of 1.1 Angstrom, again the double excitation becomes sufficiently energetically viable to show up in the plot - a feature of the ensemble formalism to be able to describe this excitation well. Beyond these two tests, numerous other, larger small molecules were tested overall showing good results, this includes two tests on different molecules in Tabs.~\ref{tab:LDAVsTDDFTExtensiveTableSto3g} and \ref{tab:LDAVsTDDFTExtensiveTable631G} for STO-3G and 6-31G against TDDFT. This is collected into the Tabs.~Tabs.~\ref{tab:GGAVsTDDFTTableSto3g_Median_appendix} and \ref{tab:GGAVsTDDFTTable631G} for comparison with the other results. Beyond this, additional dissociation curves are collected between Figs.~\ref{fig:Appendix:OxygenDimerSto3gLDA} and \ref{fig:Appendix:HydrogenDimerCcpvdzLDA}, showing overall the potential of our scheme across different molecules and sizes with O$_2$ serving as an example of the triplet-ground-state-modification \ref{subsubsec:Extension:TripletGround-State}. 
Curiously, the fourth excited energy of water falsely exhibits a jump at the elongated geometry of 1.5 Angstrom (Fig.~\ref{fig:Appendix:Methane631gLDA}). This is caused by our implementation misjudging the energy of the single electron excitation of a lower electron compared to exciting a higher electron even higher. In principle, by calculating both versions completely and then taking the lower energy, our formalism is capable of rectifying this, but to preserve computational resources, we refrain from this option as our usual method of just comparing the energy differences associated with the different Kohn-Sham-orbitals is sufficient for most cases without causing large computational overhead. Despite this minor complaint, the capabilities of our implementation is nicely showcased for these slightly larger molecules.

\begin{table}[ht]
    \centering
    \scalebox{.7}{
    \begin{tabular}{c|c|c|c|c|c|c|c|c}
          & & $C_x$     & $a_0$     & $\alpha_1$        & $\beta_1$     & $\beta_2$     & $\beta_3$       & $\beta_4$     \\ \hline
          \makecell{literature \\ values} &  & 0.7386 & 0.0311 & 0.2137 & 7.5957 & 3.5876 & 1.6382 & 0.4929  \\ \hline
          
         \makecell{no \\ correc- \\ tion} & \makecell{$w=$\\$\left(1,0,0,0\right)$}  
    &    0.80473    &    0.03184    &    0.02425    &    6.68102    &    3.14376    &    1.49548    &    0.47509 \\
        & \makecell{$w=$\\$\left(\frac{1}{2},\frac{1}{2},0,0\right)$}    
    &    0.90355    &    0.03162    &    0.02347    &    7.58791    &    3.66294    &    1.67969    &    0.50072 \\
        & \makecell{$w=$\\$\left(\frac{1}{3},\frac{1}{3},\frac{1}{3},0\right)$}
    &    0.93452    &    0.03159    &    0.02335    &    7.73623    &    3.74144    &    1.70536    &    0.50393 \\
        & \makecell{$w=$\\$\left(\frac{1}{4},\frac{1}{4},\frac{1}{4},\frac{1}{4}\right)$} 
    &    0.98431    &    0.03149    &    0.02352    &    7.64747    &    3.66955    &    1.67413    &    0.49868 \\ \hline
        
        \makecell{with \\ correc- \\ tion} & \makecell{$w=$\\$\left(1,0,0,0\right)$}    
    &    0.78235    &    0.03184    &    0.02425    &    6.68102    &    3.14376    &    1.49548    &    0.47509 \\
        & \makecell{$w=$\\$\left(\frac{1}{2},\frac{1}{2},0,0\right)$}    
    &    0.89463    &    0.03162    &    0.02347    &    7.58791    &    3.66294    &    1.67969    &    0.50072 \\
        & \makecell{$w=$\\$\left(\frac{1}{3},\frac{1}{3},\frac{1}{3},0\right)$}
    &    0.92575    &    0.03159    &    0.02335    &    7.73623    &    3.74144    &    1.70536    &    0.50393 \\
        & \makecell{$w=$\\$\left(\frac{1}{4},\frac{1}{4},\frac{1}{4},\frac{1}{4}\right)$} 
    &    0.97764    &    0.03149    &    0.02352    &    7.64747    &    3.66955    &    1.67413    &    0.49868
    \end{tabular}}
    \caption{Fitted values for the BLUs-LDA-Functional are collected here. Only $C_x$, $a_0$ and $\alpha_1$ were fitted with both $C_x$ and $\alpha_1$ being corrected further within the lower 4 rows. 'Literature values' are the regular PW92 values \cite {Perdew1992}, 'no correction' the ones without an after-the-fit correction and 'with correction' with such an additional correction to make the KS-results fit the energies.}
    \label{tab:NoislessLDAFitParameters}
\end{table}

\begin{sidewaystable}
    \centering
    \scalebox{.5}{
    \begin{tabular}{c|c|c|c|c|c|c|c|c|c|c|c|c|c|c|c|c|c|c|c|c|c|c|c|c|c|c}
    Molecule&        $E_{{HF}}$&   $E_0$BLUeS&   $E_1$BLUeS&   $E_2$BLUeS&   $E_3$BLUeS&   $E_4$BLUeS&     $E_0$FCI&     $E_1$FCI&     $E_2$FCI&     $E_3$FCI&     $E_4$FCI&     $E_0$tddft&     $E_1$tddft&     $E_2$tddft&     $E_3$tddft&     $E_4$tddft&BLUeS$E_0$err&BLUeS$E_1$err&BLUeS$E_2$err&BLUeS$E_3$err&BLUeS$E_4$err&tddft$E_0$err&tddft$E_1$err& tddft$E_2$err& tddft$E_3$err& tddft$E_4$err \\ \hline
H2 - Sto3g    &          -1.12&          -1.14&          -0.55&          -0.18&           0.46&           0.00&          -1.14&          -0.53&          -0.17&           0.48&           0.00&          -1.15&          -0.54&          -0.21&           0.00&           0.00&        -2.11&        -8.96&        -8.32&       -13.91&         0.00&        -9.28&        -6.80&       -28.80&      -303.18&         0.00 \\
HeH+ - Sto3g  &          -2.85&          -2.87&          -2.14&          -1.97&          -0.64&           0.00&          -2.86&          -2.17&          -2.00&          -0.67&           0.00&          -2.89&          -2.26&          -2.00&           0.00&           0.00&        -6.33&        21.82&        15.47&        20.37&         0.00&       -16.09&       -51.06&        -3.17&       419.74&         0.00 \\
LiH - Sto3g   &          -7.86&          -7.88&          -7.72&          -7.72&          -7.72&          -7.72&          -7.88&          -7.77&          -7.75&          -7.72&          -7.72&          -7.92&          -7.82&          -7.79&          -7.77&          -7.77&         1.97&        30.13&        19.30&        -0.37&        -0.37&       -24.02&       -31.43&       -25.23&       -34.35&       -34.35 \\
F2 - Sto3g    &        -195.97&        -196.42&        -196.28&        -196.28&        -196.22&        -196.22&        -196.05&        -195.89&        -195.89&        -195.85&        -195.85&        -196.49&        -196.38&        -196.38&        -196.31&        -196.31&      -230.33&      -247.38&      -247.38&      -230.76&      -230.76&      -274.24&      -306.84&      -306.84&      -288.02&      -288.02 \\
OH - Sto3g    &         -74.06&         -74.28&         -73.91&         -73.91&         -73.85&         -73.85&         -74.08&         -73.74&         -73.74&         -73.68&         -73.68&         -74.30&         -74.01&         -74.01&         -73.93&         -73.93&      -122.07&      -101.46&      -101.46&      -106.74&      -106.74&      -139.49&      -166.14&      -166.14&      -160.52&      -160.52 \\
BeH2 - Sto3g  &         -15.56&         -15.59&         -15.35&         -15.35&         -15.35&         -15.35&         -15.59&         -15.33&         -15.33&         -15.33&         -15.33&         -15.65&         -15.42&         -15.42&         -15.41&         -15.41&         3.35&       -13.06&       -13.06&       -13.60&       -13.60&       -35.58&       -54.98&       -54.98&       -52.75&       -52.75 \\
HF - Sto3g    &         -98.57&         -98.79&         -98.29&         -98.29&         -98.26&         -98.26&         -98.60&         -98.16&         -98.16&         -98.12&         -98.12&         -98.82&         -98.44&         -98.44&         -98.38&         -98.38&      -122.10&       -82.74&       -82.74&       -89.29&       -89.29&      -139.89&      -173.63&      -173.63&      -162.09&      -162.09 \\
HCl - Sto3g   &        -455.13&        -455.70&        -455.28&        -455.28&        -455.26&        -455.26&        -455.15&        -454.76&        -454.76&        -454.73&        -454.73&        -455.55&        -455.21&        -455.21&        -455.17&        -455.17&      -345.59&      -320.35&      -320.35&      -327.11&      -327.11&      -250.46&      -277.92&      -277.92&      -270.02&      -270.02 \\
CH2 singlet - Sto3g&         -38.37&         -38.47&         -38.46&         -38.36&         -38.21&         -38.20&         -38.46&         -38.43&         -38.35&         -38.22&         -38.19&         -38.55&         -38.50&         -38.34&         -38.30&         -38.12&        -6.35&       -14.82&        -2.64&         1.86&        -9.08&       -52.54&       -43.20&         7.56&       -50.02&        42.55 \\
H2O - Sto3g   &         -74.96&         -75.19&         -74.74&         -74.69&         -74.66&         -74.66&         -75.01&         -74.61&         -74.55&         -74.51&         -74.51&         -75.23&         -74.88&         -74.81&         -74.79&         -74.77&      -108.21&       -78.78&       -84.21&       -91.16&       -92.37&      -133.65&      -167.12&      -159.18&      -178.18&      -164.16 \\
BH3 - Sto3g   &         -26.07&         -26.16&         -25.92&         -25.92&         -25.90&         -25.90&         -26.12&         -25.87&         -25.87&         -25.85&         -25.85&         -26.22&         -26.00&         -26.00&         -25.97&         -25.97&       -22.06&       -33.70&       -33.71&       -29.77&       -29.77&       -63.17&       -85.58&       -85.59&       -73.58&       -73.58 \\
H2S - Sto3g   &        -394.31&        -394.89&        -394.57&        -394.54&        -394.51&        -394.46&        -394.35&        -394.04&        -394.01&        -393.98&        -393.93&        -394.76&        -394.48&        -394.44&        -394.42&        -394.37&      -333.31&      -328.99&      -331.89&      -332.33&      -329.82&      -251.86&      -274.19&      -268.83&      -278.47&      -272.70 \\
CN- - Sto3g   &         -90.94&         -91.26&         -91.00&         -91.00&         -90.93&         -90.93&         -91.08&         -90.81&         -90.81&         -90.79&         -90.75&         -91.36&         -91.12&         -91.12&         -91.08&         -91.05&      -114.71&      -121.81&      -121.81&       -88.16&      -110.47&      -176.76&      -196.42&      -196.42&      -183.13&      -185.75 \\
CH3+ - Sto3g  &         -38.77&         -38.86&         -38.67&         -38.67&         -38.63&         -38.63&         -38.83&         -38.62&         -38.62&         -38.58&         -38.58&         -38.94&         -38.76&         -38.76&         -38.70&         -38.70&       -20.38&       -27.73&       -27.74&       -25.68&       -25.69&       -67.17&       -84.13&       -84.13&       -74.51&       -74.51 \\
CH4 - Sto3g   &         -39.73&         -39.92&         -39.23&         -39.23&         -39.23&         -39.23&         -39.81&         -39.20&         -39.14&         -39.14&         -39.14&         -39.97&         -39.36&         -39.32&         -39.32&         -39.32&       -69.77&       -19.40&       -55.17&       -55.17&       -55.17&      -101.08&      -100.92&      -110.78&      -110.78&      -110.78 \\
N2 - Sto3g    &        -107.50&        -107.80&        -107.52&        -107.52&        -107.45&        -107.45&        -107.65&        -107.35&        -107.35&        -107.34&        -107.30&        -107.93&        -107.67&        -107.67&        -107.62&        -107.59&       -94.63&      -106.76&      -106.76&       -66.99&       -89.57&      -171.96&      -195.58&      -195.58&      -177.47&      -180.05 \\
BF - Sto3g    &        -122.36&        -122.64&        -122.49&        -122.49&        -122.34&        -122.34&        -122.44&        -122.32&        -122.32&        -122.17&        -122.17&        -122.73&        -122.62&        -122.62&        -122.48&        -122.48&      -124.82&      -107.07&      -107.07&      -100.68&      -100.68&      -182.16&      -193.71&      -193.71&      -193.83&      -193.83 \\
CO - Sto3g    &        -111.22&        -111.54&        -111.29&        -111.29&        -111.18&        -111.18&        -111.36&        -111.13&        -111.13&        -111.03&        -111.03&        -111.65&        -111.43&        -111.43&        -111.33&        -111.33&      -108.39&       -99.59&       -99.59&       -93.35&       -93.35&      -177.77&      -192.02&      -192.02&      -185.96&      -185.96 \\
NH3 - Sto3g   &         -55.45&         -55.66&         -55.16&         -55.14&         -55.13&         -55.11&         -55.52&         -55.04&         -55.00&         -55.00&         -54.99&         -55.71&         -55.31&         -55.26&         -55.25&         -55.25&       -88.65&       -71.94&       -84.10&       -76.69&       -72.27&      -118.48&      -170.98&      -163.09&      -156.89&      -165.09 \\
NaH - Sto3g   &        -160.30&        -160.60&        -160.31&        -160.26&        -160.11&        -160.11&        -160.36&        -160.14&        -160.08&        -159.87&        -159.87&        -160.61&        -160.46&        -160.36&        -160.21&        -160.21&      -150.63&      -103.04&      -111.86&      -148.15&      -148.15&      -159.36&      -201.14&      -173.96&      -209.00&      -209.00 \\
LiF - Sto3g   &        -105.36&        -105.64&        -105.42&        -105.42&        -105.42&        -105.42&        -105.43&        -105.32&        -105.32&        -105.32&        -105.32&        -105.71&        -105.61&        -105.61&        -105.61&        -105.60&      -131.35&       -61.76&       -61.76&       -63.16&       -63.16&      -174.04&      -182.56&      -178.53&      -179.92&      -177.96 \\
HOCl - Sto3g  &        -528.93&        -529.71&        -529.57&        -529.52&        -529.45&        -529.40&        -529.00&        -528.85&        -528.80&        -528.77&        -528.72&        -529.60&        -529.49&        -529.43&        -529.41&        -529.36&      -448.19&      -452.21&      -451.08&      -430.44&      -425.64&      -377.63&      -406.15&      -399.09&      -404.23&      -398.09 \\
(HF)2 - Sto3g &        -197.15&        -197.60&        -197.17&        -197.17&        -197.17&        -197.17&        -197.20&        -196.76&        -196.76&        -196.74&        -196.74&        -197.66&        -197.34&        -197.34&        -197.33&        -197.33&      -252.75&      -258.50&      -259.86&      -272.00&      -272.04&      -286.02&      -363.13&      -364.43&      -372.88&      -372.86 \\
PH3 - Sto3g   &        -338.63&        -339.17&        -338.82&        -338.82&        -338.72&        -338.72&        -338.70&        -338.34&        -338.34&        -338.27&        -338.25&        -339.08&        -338.75&        -338.75&        -338.67&        -338.67&      -298.23&      -303.99&      -303.99&      -283.23&      -295.63&      -240.35&      -261.77&      -261.77&      -248.98&      -261.38 \\
HNC - Sto3g   &         -91.64&         -91.94&         -91.66&         -91.66&         -91.55&         -91.55&         -91.79&         -91.55&         -91.55&         -91.48&         -91.43&         -92.05&         -91.83&         -91.83&         -91.76&         -91.73&       -95.21&       -74.51&       -74.51&       -39.80&       -69.47&      -164.27&      -179.35&      -179.35&      -175.36&      -185.68 \\
H2O2 - Sto3g  &        -148.76&        -149.20&        -148.98&        -148.94&        -148.93&        -148.86&        -148.87&        -148.64&        -148.60&        -148.59&        -148.55&        -149.29&        -149.11&        -149.06&        -149.05&        -148.99&      -210.10&      -215.10&      -214.55&      -208.87&      -195.80&      -263.08&      -292.75&      -289.68&      -283.39&      -278.41 \\
MgH2 - Sto3g  &        -198.20&        -198.55&        -198.28&        -198.20&        -198.20&        -198.20&        -198.26&        -197.98&        -197.90&        -197.86&        -197.86&        -198.55&        -198.29&        -198.23&        -198.20&        -198.20&      -186.15&      -192.33&      -188.01&      -211.41&      -211.41&      -183.96&      -197.21&      -208.08&      -212.77&      -212.77 \\
HCN - Sto3g   &         -91.68&         -91.98&         -91.67&         -91.67&         -91.67&         -91.67&         -91.84&         -91.57&         -91.51&         -91.51&         -91.50&         -92.10&         -91.84&         -91.80&         -91.80&         -91.80&       -88.28&       -61.58&      -101.00&      -101.00&      -104.71&      -159.15&      -166.41&      -185.14&      -185.14&      -185.74 \\
LiOH - Sto3g  &         -81.76&         -82.02&         -81.82&         -81.82&         -81.82&         -81.82&         -81.85&         -81.74&         -81.74&         -81.74&         -81.74&         -82.10&         -82.01&         -82.01&         -82.00&         -82.00&      -110.55&       -52.17&       -52.17&       -53.82&       -53.82&      -157.45&      -167.58&      -167.58&      -162.86&      -162.86 \\
AlH3 - Sto3g  &        -240.71&        -241.12&        -240.85&        -240.85&        -240.84&        -240.84&        -240.77&        -240.47&        -240.47&        -240.47&        -240.47&        -241.09&        -240.84&        -240.84&        -240.82&        -240.82&      -218.02&      -237.65&      -237.65&      -234.39&      -234.39&      -201.18&      -229.60&      -229.60&      -219.07&      -219.07 \\
H2CO - Sto3g  &        -112.35&        -112.73&        -112.56&        -112.55&        -112.44&        -112.38&        -112.50&        -112.36&        -112.35&        -112.27&        -112.18&        -112.83&        -112.72&        -112.68&        -112.60&        -112.55&      -147.12&      -125.05&      -125.91&      -108.01&      -130.60&      -207.40&      -226.00&      -210.54&      -208.56&      -234.62 \\
SiO - Sto3g   &        -359.40&        -360.08&        -359.89&        -359.89&        -359.83&        -359.83&        -359.55&        -359.36&        -359.36&        -359.36&        -359.33&        -360.06&        -359.88&        -359.88&        -359.88&        -359.85&      -336.72&      -332.10&      -335.16&      -294.66&      -309.65&      -318.80&      -324.81&      -327.13&      -327.13&      -326.30 \\
SiH4 - Sto3g  &        -287.91&        -288.40&        -287.92&        -287.92&        -287.92&        -287.89&        -287.98&        -287.52&        -287.51&        -287.51&        -287.51&        -288.34&        -287.88&        -287.88&        -287.88&        -287.88&      -260.79&      -250.34&      -255.09&      -255.09&      -235.54&      -224.08&      -226.46&      -229.50&      -229.50&      -229.50 \\
C2H2 - Sto3g  &         -75.85&         -76.15&         -75.86&         -75.86&         -75.86&         -75.86&         -76.02&         -75.78&         -75.71&         -75.71&         -75.67&         -76.25&         -76.02&         -75.98&         -75.98&         -75.93&       -76.97&       -47.01&       -93.27&       -93.27&      -118.17&      -142.16&      -152.88&      -174.13&      -174.13&      -163.81 \\
(H2O)2 - Sto3g&        -149.94&        -150.40&        -150.00&        -150.00&        -149.97&        -149.97&        -150.04&        -149.65&        -149.62&        -149.60&        -149.57&        -150.48&        -150.20&        -150.20&        -150.15&        -150.11&      -224.64&      -216.24&      -234.35&      -232.18&      -251.18&      -273.32&      -343.53&      -359.61&      -344.46&      -341.30 \\
BeF2 - Sto3g  &        -210.64&        -211.17&        -210.84&        -210.84&        -210.83&        -210.83&        -210.74&        -210.43&        -210.43&        -210.43&        -210.43&        -211.27&        -210.99&        -210.99&        -210.99&        -210.98&      -268.35&      -251.75&      -251.75&      -256.68&      -256.68&      -331.68&      -347.26&      -347.26&      -351.35&      -344.70 \\
CO2 - Sto3g   &        -185.06&        -185.67&        -185.37&        -185.37&        -185.37&        -185.37&        -185.28&        -185.01&        -184.99&        -184.99&        -184.98&        -185.80&        -185.54&        -185.52&        -185.52&        -185.49&      -244.52&      -225.51&      -237.51&      -237.51&      -244.50&      -327.69&      -337.42&      -337.37&      -337.37&      -325.24 \\
C2H4 - Sto3g  &         -77.07&         -77.41&         -77.18&         -77.04&         -77.01&         -76.95&         -77.23&         -77.05&         -76.82&         -76.81&         -76.80&         -77.51&         -77.33&         -77.17&         -77.15&         -77.13&      -111.01&       -83.87&      -137.50&      -121.88&       -93.59&      -171.35&      -177.92&      -221.83&      -210.09&      -205.56 \\
NaCl - Sto3g  &        -614.52&        -615.35&        -614.97&        -614.97&        -614.97&        -614.97&        -614.57&        -614.22&        -614.22&        -614.22&        -614.22&        -615.19&        -615.00&        -615.00&        -615.00&        -615.00&      -489.97&      -469.65&      -469.65&      -469.59&      -469.59&      -390.34&      -490.39&      -490.39&      -488.58&      -488.58 
    \end{tabular}
    }
    \caption{Collection of tests for the LDA against TDDFT for STO-3G with FCI as reference results across different molecules.}
    \label{tab:LDAVsTDDFTExtensiveTableSto3g}
\end{sidewaystable}

\begin{sidewaystable}
    \centering
    \scalebox{.5}{
    \begin{tabular}{c|c|c|c|c|c|c|c|c|c|c|c|c|c|c|c|c|c|c|c|c|c|c|c|c|c|c}
    Molecule&        $E_{{HF}}$&   $E_0$BLUeS&   $E_1$BLUeS&   $E_2$BLUeS&   $E_3$BLUeS&   $E_4$BLUeS&     $E_0$FCI&     $E_1$FCI&     $E_2$FCI&     $E_3$FCI&     $E_4$FCI&     $E_0$tddft&     $E_1$tddft&     $E_2$tddft&     $E_3$tddft&     $E_4$tddft&BLUeS$E_0$err&BLUeS$E_1$err&BLUeS$E_2$err&BLUeS$E_3$err&BLUeS$E_4$err&tddft$E_0$err&tddft$E_1$err& tddft$E_2$err& tddft$E_3$err& tddft$E_4$err \\ \hline
H2 - 631g     &          -1.13&          -1.15&          -0.78&          -0.58&          -0.33&          -0.12&          -1.15&          -0.76&          -0.59&          -0.29&          -0.10&          -1.16&          -0.77&          -0.62&          -0.30&          -0.12&         0.77&       -12.19&         6.30&       -21.60&       -11.91&        -6.42&        -9.15&       -20.93&        -3.76&        -9.01 \\
HeH+ - 631g   &          -2.90&          -2.93&          -2.22&          -2.05&          -1.44&          -1.40&          -2.93&          -2.26&          -2.11&          -1.43&          -1.40&          -2.95&          -2.34&          -2.12&          -1.54&          -1.47&        -0.98&        24.78&        37.55&        -9.83&        -0.04&       -13.34&       -47.36&        -6.66&       -68.05&       -43.81 \\
LiH - 631g    &          -7.98&          -8.00&          -7.85&          -7.85&          -7.85&          -7.85&          -8.00&          -7.89&          -7.88&          -7.85&          -7.85&          -8.04&          -7.95&          -7.92&          -7.91&          -7.91&         1.93&        27.08&        16.27&        -0.13&        -0.13&       -25.71&       -33.76&       -26.49&       -33.93&       -33.93 \\
BeH2 - 631g   &         -15.76&         -15.79&         -15.59&         -15.59&         -15.58&         -15.58&         -15.80&         -15.57&         -15.57&         -15.57&         -15.57&         -15.85&         -15.65&         -15.65&         -15.64&         -15.64&         7.70&        -8.58&        -8.58&        -6.41&        -6.41&       -33.47&       -49.43&       -49.43&       -43.65&       -43.65 \\
H2O - 631g    &         -75.98&         -76.26&         -75.92&         -75.92&         -75.87&         -75.87&         -76.12&         -75.84&         -75.81&         -75.76&         -75.75&         -76.30&         -76.05&         -76.02&         -75.99&         -75.96&       -91.08&       -52.69&       -68.91&       -74.05&       -80.77&      -112.17&      -132.10&      -131.83&      -145.43&      -135.67 \\
NH3 - 631g    &         -56.16&         -56.41&         -56.10&         -56.09&         -56.07&         -56.07&         -56.29&         -56.03&         -56.00&         -55.94&         -55.94&         -56.45&         -56.23&         -56.21&         -56.15&         -56.14&       -72.92&       -44.86&       -55.31&       -75.56&       -75.60&      -100.86&      -125.37&      -126.03&      -125.53&      -125.53 \\
OH - 631g     &         -75.31&         -75.58&         -75.37&         -75.37&         -75.36&         -75.36&         -75.44&         -75.26&         -75.26&         -75.24&         -75.24&         -75.62&         -75.47&         -75.47&         -75.44&         -75.44&       -89.33&       -66.61&       -66.61&       -79.19&       -79.19&      -110.05&      -129.46&      -129.46&      -128.09&      -128.09 \\
HF - 631g     &         -99.98&        -100.28&         -99.85&         -99.85&         -99.85&         -99.85&        -100.11&         -99.74&         -99.74&         -99.72&         -99.72&        -100.30&         -99.98&         -99.98&         -99.95&         -99.95&      -106.71&       -70.80&       -70.80&       -85.75&       -85.75&      -117.69&      -148.62&      -148.62&      -146.61&      -146.61 \\
CO - 631g     &        -112.67&        -113.03&        -112.79&        -112.79&        -112.69&        -112.69&        -112.88&        -112.65&        -112.65&        -112.56&        -112.56&        -113.13&        -112.93&        -112.93&        -112.83&        -112.83&       -97.28&       -90.44&       -90.44&       -78.86&       -82.46&      -161.82&      -175.09&      -175.09&      -167.49&      -169.65 \\
(H2O)2 - 631g &        -151.98&        -152.55&        -152.26&        -152.26&        -152.26&        -152.26&        -152.25&        -151.96&        -151.95&        -151.94&        -151.93&        -152.61&        -152.42&        -152.42&        -152.37&        -152.36&      -188.48&      -185.42&      -191.91&      -202.55&      -204.93&      -227.35&      -288.35&      -293.73&      -272.82&      -271.52 \\
HCN - 631g    &         -92.83&         -93.17&         -92.89&         -92.89&         -92.89&         -92.89&         -93.04&         -92.80&         -92.74&         -92.74&         -92.74&         -93.28&         -93.05&         -93.01&         -93.01&         -93.01&       -79.78&       -55.44&       -92.27&       -92.57&       -92.57&      -148.15&      -153.22&      -169.71&      -170.01&      -167.32 \\
HNC - 631g    &         -92.81&         -93.15&         -92.90&         -92.90&         -92.79&         -92.79&         -93.01&         -92.79&         -92.79&         -92.74&         -92.70&         -93.25&         -93.05&         -93.05&         -92.99&         -92.96&       -82.65&       -67.03&       -67.03&       -29.34&       -55.51&      -149.98&      -162.96&      -162.96&      -155.29&      -164.92 \\
C2H4 - 631g   &         -78.00&         -78.35&         -78.15&         -78.05&         -77.98&         -77.98&         -78.21&         -78.05&         -77.88&         -77.87&         -77.86&         -78.45&         -78.29&         -78.17&         -78.15&         -78.14&       -87.87&       -68.78&      -105.38&       -65.42&       -74.74&      -150.32&      -154.54&      -182.27&      -174.26&      -176.38 \\
H2CO - 631g   &        -113.81&        -114.24&        -114.09&        -114.08&        -113.97&        -113.91&        -114.04&        -113.91&        -113.89&        -113.82&        -113.73&        -114.33&        -114.22&        -114.19&        -114.12&        -114.06&      -127.34&      -112.00&      -115.01&       -93.77&      -111.90&      -183.31&      -194.21&      -185.34&      -186.06&      -204.67 \\
N2 - 631g     &        -108.87&        -109.24&        -108.97&        -108.97&        -108.91&        -108.91&        -109.10&        -108.81&        -108.80&        -108.80&        -108.76&        -109.35&        -109.09&        -109.09&        -109.07&        -109.04&       -92.51&      -102.61&      -104.91&       -64.33&       -93.52&      -162.06&      -179.01&      -181.31&      -168.51&      -176.92 \\
CH4 - 631g    &         -40.18&         -40.39&         -39.96&         -39.96&         -39.96&         -39.92&         -40.30&         -39.86&         -39.86&         -39.86&         -39.86&         -40.44&         -40.02&         -40.02&         -40.02&         -40.01&       -55.30&       -58.29&       -58.29&       -58.29&       -37.27&       -87.26&       -99.77&       -99.77&       -99.77&       -92.47 \\
BF - 631g     &        -124.06&        -124.40&        -124.25&        -124.25&        -124.11&        -124.11&        -124.24&        -124.11&        -124.11&        -123.98&        -123.98&        -124.48&        -124.37&        -124.37&        -124.25&        -124.25&       -99.44&       -89.98&       -89.98&       -80.73&       -80.73&      -152.29&      -164.77&      -164.77&      -165.45&      -165.45 \\
F2 - 631g     &        -198.65&        -199.25&        -199.13&        -199.13&        -199.08&        -199.08&        -198.92&        -198.79&        -198.79&        -198.75&        -198.75&        -199.30&        -199.21&        -199.21&        -199.15&        -199.15&      -206.99&      -213.66&      -213.66&      -207.99&      -207.99&      -239.40&      -259.96&      -259.96&      -251.27&      -251.27 \\
HCl - 631g    &        -460.04&        -460.75&        -460.45&        -460.45&        -460.44&        -460.44&        -460.10&        -459.81&        -459.81&        -459.79&        -459.79&        -460.57&        -460.30&        -460.30&        -460.28&        -460.28&      -410.17&      -400.06&      -400.06&      -406.69&      -406.69&      -294.69&      -309.30&      -309.30&      -306.35&      -306.35 \\
NaH - 631g    &        -162.37&        -162.72&        -162.57&        -162.56&        -162.56&        -162.56&        -162.39&        -162.31&        -162.29&        -162.26&        -162.26&        -162.71&        -162.64&        -162.60&        -162.58&        -162.58&      -202.63&      -163.23&      -172.04&      -187.46&      -187.46&      -200.31&      -209.76&      -196.39&      -202.24&      -202.24 \\
LiF - 631g    &        -106.92&        -107.23&        -106.93&        -106.93&        -106.93&        -106.93&        -107.06&        -106.85&        -106.85&        -106.85&        -106.85&        -107.28&        -107.15&        -107.15&        -107.14&        -107.14&      -106.31&       -51.67&       -51.67&       -53.26&       -53.26&      -137.92&      -184.46&      -184.46&      -184.81&      -184.81 \\
LiOH - 631g   &         -82.89&         -83.18&         -82.97&         -82.97&         -82.97&         -82.97&         -83.04&         -82.89&         -82.89&         -82.88&         -82.88&         -83.24&         -83.14&         -83.14&         -83.14&         -83.14&       -90.65&       -50.12&       -50.12&       -52.18&       -52.18&      -131.20&      -162.07&      -162.07&      -162.69&      -162.69 \\
BeF2 - 631g   &        -213.63&        -214.25&        -213.90&        -213.90&        -213.90&        -213.90&        -213.91&        -213.55&        -213.55&        -213.54&        -213.54&        -214.32&        -214.03&        -214.03&        -214.02&        -214.02&      -213.20&      -219.82&      -219.82&      -225.56&      -225.56&      -261.02&      -299.68&      -299.68&      -299.10&      -299.10 \\
CO2 - 631g    &        -187.51&        -188.20&        -187.89&        -187.89&        -187.89&        -187.89&        -187.85&        -187.57&        -187.55&        -187.55&        -187.54&        -188.31&        -188.05&        -188.03&        -188.03&        -188.00&      -217.27&      -201.92&      -216.76&      -216.76&      -224.69&      -290.13&      -297.97&      -302.30&      -302.30&      -294.20 \\
CH3+ - 631g   &         -39.22&         -39.32&         -39.15&         -39.15&         -39.11&         -39.11&         -39.30&         -39.10&         -39.10&         -39.07&         -39.07&         -39.40&         -39.23&         -39.23&         -39.18&         -39.18&       -15.91&       -25.84&       -25.84&       -22.40&       -22.40&       -63.13&       -76.84&       -76.85&       -68.24&       -68.24 \\
HOCl - 631g   &        -534.79&        -535.77&        -535.65&        -535.61&        -535.58&        -535.54&        -534.97&        -534.85&        -534.81&        -534.80&        -534.76&        -535.61&        -535.51&        -535.47&        -535.47&        -535.43&      -498.83&      -504.39&      -504.01&      -490.91&      -485.97&      -402.41&      -418.73&      -417.19&      -418.97&      -416.01 \\
H2O2 - 631g   &        -150.70&        -151.26&        -151.08&        -151.03&        -151.03&        -150.96&        -150.97&        -150.79&        -150.74&        -150.74&        -150.69&        -151.33&        -151.18&        -151.13&        -151.13&        -151.09&      -181.51&      -180.32&      -181.48&      -179.82&      -166.76&      -225.72&      -242.45&      -242.81&      -240.15&      -250.98 \\
SiO - 631g    &        -363.70&        -364.46&        -364.30&        -364.30&        -364.24&        -364.24&        -363.90&        -363.74&        -363.74&        -363.73&        -363.70&        -364.42&        -364.27&        -364.27&        -364.26&        -364.24&      -355.68&      -354.82&      -354.82&      -321.53&      -337.04&      -329.83&      -335.86&      -335.86&      -334.74&      -337.82 \\
H3+ - 631g    &          -1.27&          -1.30&          -0.81&          -0.81&          -0.57&          -0.57&          -1.30&          -0.77&          -0.77&          -0.59&          -0.59&          -1.32&          -0.80&          -0.80&          -0.62&          -0.62&        -0.64&       -26.33&       -26.52&        11.85&        12.23&        -9.58&       -19.11&       -19.10&       -16.05&       -16.08 \\
BH3 - 631g    &         -26.38&         -26.47&         -26.28&         -26.28&         -26.26&         -26.26&         -26.45&         -26.25&         -26.25&         -26.23&         -26.23&         -26.54&         -26.35&         -26.35&         -26.32&         -26.32&       -11.27&       -22.90&       -22.92&       -18.49&       -18.50&       -54.55&       -68.63&       -68.63&       -60.59&       -60.59 \\
CH2 singlet - 631g&         -38.85&         -38.97&         -38.96&         -38.88&         -38.77&         -38.75&         -38.94&         -38.88&         -38.75&         -38.74&         -38.72&         -39.04&         -39.00&         -38.87&         -38.83&         -38.79&       -15.33&       -50.68&       -83.90&       -16.05&       -20.10&       -63.69&       -78.45&       -80.29&       -57.13&       -44.04 \\
CN- - 631g    &         -92.24&         -92.57&         -92.34&         -92.34&         -92.27&         -92.27&         -92.44&         -92.20&         -92.20&         -92.19&         -92.15&         -92.68&         -92.46&         -92.46&         -92.44&         -92.41&       -81.96&       -89.82&       -89.82&       -51.44&       -77.87&      -149.01&      -165.24&      -165.24&      -153.93&      -163.74 \\
H2S - 631g    &        -398.63&        -399.30&        -399.06&        -399.05&        -399.05&        -399.02&        -398.70&        -398.46&        -398.45&        -398.44&        -398.41&        -399.16&        -398.94&        -398.92&        -398.91&        -398.88&      -375.07&      -373.16&      -377.20&      -379.24&      -378.72&      -284.17&      -295.94&      -293.70&      -294.94&      -295.12 \\
MgH2 - 631g   &        -200.71&        -201.10&        -200.93&        -200.93&        -200.93&        -200.92&        -200.75&        -200.56&        -200.56&        -200.56&        -200.56&        -201.08&        -200.91&        -200.91&        -200.90&        -200.90&      -218.41&      -229.02&      -229.98&      -229.98&      -225.14&      -206.59&      -218.79&      -219.76&      -214.34&      -212.75 \\
AlH3 - 631g   &        -243.59&        -244.05&        -243.89&        -243.89&        -243.88&        -243.88&        -243.65&        -243.46&        -243.46&        -243.46&        -243.46&        -244.01&        -243.84&        -243.84&        -243.83&        -243.83&      -249.78&      -265.75&      -265.75&      -261.70&      -261.70&      -223.96&      -238.70&      -238.70&      -232.12&      -232.12 \\
PH3 - 631g    &        -342.40&        -343.02&        -342.78&        -342.78&        -342.71&        -342.71&        -342.48&        -342.24&        -342.24&        -342.19&        -342.19&        -342.91&        -342.69&        -342.69&        -342.63&        -342.63&      -336.64&      -336.90&      -336.90&      -330.53&      -328.59&      -269.08&      -277.90&      -277.90&      -277.75&      -277.75 \\
SiH4 - 631g   &        -291.17&        -291.74&        -291.41&        -291.41&        -291.41&        -291.41&        -291.26&        -290.93&        -290.92&        -290.92&        -290.92&        -291.66&        -291.35&        -291.34&        -291.34&        -291.34&      -298.49&      -300.64&      -310.33&      -310.33&      -310.33&      -251.09&      -262.67&      -262.87&      -262.87&      -262.87 \\
C6H6 - 631g   &        -230.62&        -231.64&        -231.45&        -231.45&        -231.45&        -231.45&        -231.19&        -231.05&        -231.00&        -231.00&        -230.99&        -231.89&        -231.74&        -231.71&        -231.71&        -231.70&      -280.26&      -254.94&      -284.17&      -284.17&      -286.66&      -439.63&      -435.67&      -448.90&      -448.90&      -442.51 \\
C4H6 - 631g   &        -154.86&        -155.55&        -155.42&        -155.32&        -155.30&        -155.29&        -155.27&        -155.14&        -155.07&        -154.99&        -154.99&        -155.74&        -155.63&        -155.55&        -155.52&        -155.50&      -181.43&      -171.20&      -156.37&      -192.73&      -186.03&      -297.16&      -304.04&      -301.16&      -332.16&      -319.40 \\
C3H5+ - 631g  &        -116.15&        -116.62&        -116.47&        -116.43&        -116.43&        -116.37&        -116.43&        -116.32&        -116.23&        -116.23&        -116.23&        -116.78&        -116.68&        -116.62&        -116.61&        -116.60&      -120.24&       -95.08&      -124.89&      -126.10&       -88.03&      -218.60&      -226.40&      -243.72&      -239.31&      -237.64 \\
NH3BH3 - 631g &         -82.58&         -82.97&         -82.68&         -82.68&         -82.68&         -82.68&         -82.80&         -82.48&         -82.48&         -82.48&         -82.48&         -83.06&         -82.83&         -82.83&         -82.83&         -82.83&      -108.84&      -125.34&      -125.34&      -129.71&      -129.71&      -164.45&      -219.89&      -219.89&      -221.75&      -221.75 \\
(HF)2 - 631g  &        -199.98&        -200.59&        -200.21&        -200.21&        -200.21&        -200.21&        -200.24&        -199.85&        -199.85&        -199.83&        -199.82&        -200.62&        -200.36&        -200.36&        -200.36&        -200.36&      -218.65&      -223.89&      -225.98&      -238.86&      -241.12&      -237.81&      -318.55&      -320.48&      -332.07&      -334.13 \\
NaCl - 631g   &        -621.39&        -622.41&        -622.23&        -622.23&        -622.23&        -622.23&        -621.45&        -621.30&        -621.30&        -621.29&        -621.29&        -622.21&        -622.12&        -622.12&        -622.11&        -622.11&      -607.97&      -584.18&      -584.18&      -585.77&      -585.77&      -481.85&      -516.39&      -516.39&      -515.82&      -515.82 \\
C3H6O - 631g  &        -191.87&        -192.69&        -192.50&        -192.50&        -192.42&        -192.31&        -192.31&        -192.16&        -192.14&        -192.08&        -191.99&        -192.86&        -192.72&        -192.70&        -192.64&        -192.60&      -243.20&      -217.42&      -223.36&      -216.07&      -200.96&      -344.09&      -354.80&      -347.72&      -350.50&      -381.32 \\

    \end{tabular}
    }
    \caption{Collection of tests for LDA compared to TDDFT for 6-31G with CCSD-eom as reference with CCSD(T) for the ground state across different small to medium sized molecules}
    \label{tab:LDAVsTDDFTExtensiveTable631G}
\end{sidewaystable}

\begin{figure}[!ht]
    \centering
    \begin{subfigure}
        \centering
        \includegraphics[width=1\linewidth]{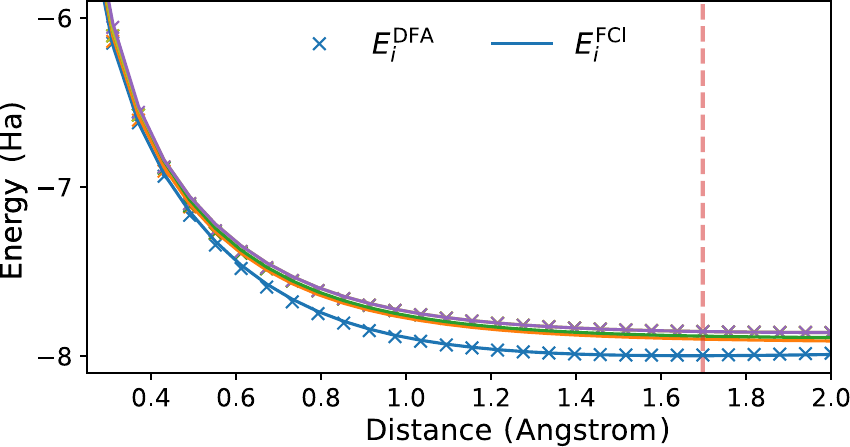}
    \end{subfigure}
    
    \begin{subfigure}
        \centering
        \includegraphics[width=1\linewidth]{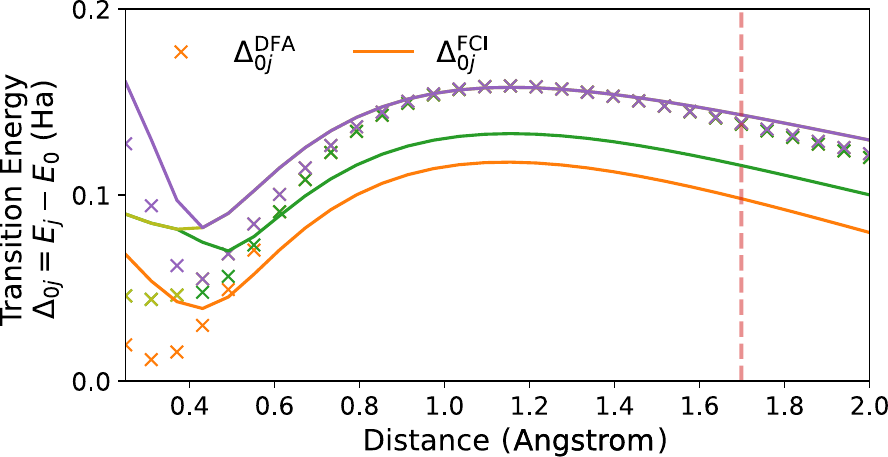}
    \end{subfigure}
    \caption{LiH-dissociation curve in 6-31G using the LDA-DFA with the energies in the top and transition energies in the bottom panel.}
    \label{fig:Appendix:LithiumHydrate631gLDA}
\end{figure}

\begin{figure}[!ht]
    \centering
    \begin{subfigure}
        \centering
        \includegraphics[width=1\linewidth]{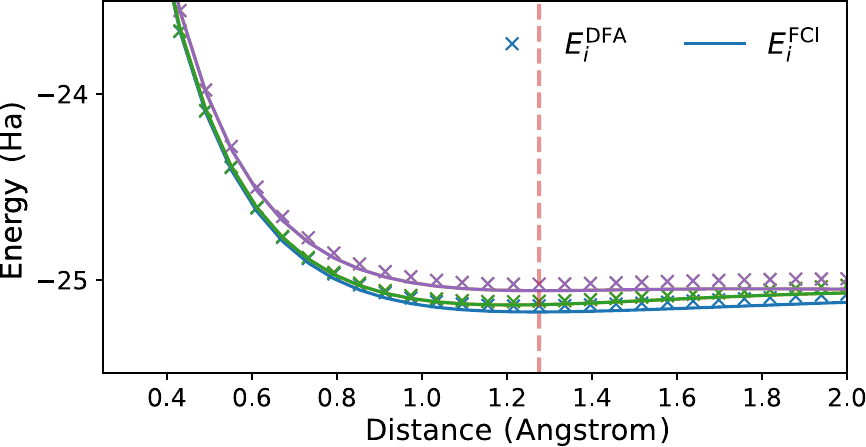}
    \end{subfigure}
    
    \begin{subfigure}
        \centering
        \includegraphics[width=1\linewidth]{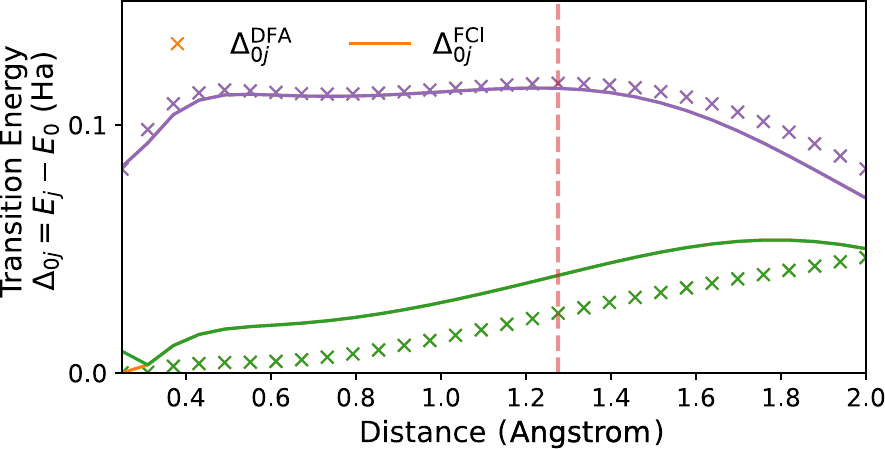}
    \end{subfigure}
    \caption{BH-dissociation curve in 6-31G using the LDA-DFA with the energies in the top and transition energies in the bottom panel.}
    \label{fig:Appendix:BoriumHydrate631gLDA}
\end{figure}

\begin{figure}[!ht]
    \centering
    \begin{subfigure}
        \centering
        \includegraphics[width=1\linewidth]{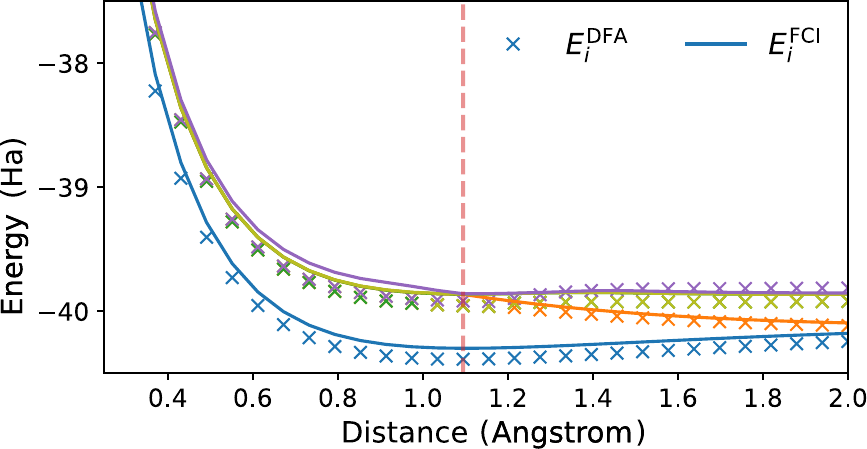}
    \end{subfigure}
    
    \begin{subfigure}
        \centering
        \includegraphics[width=1\linewidth]{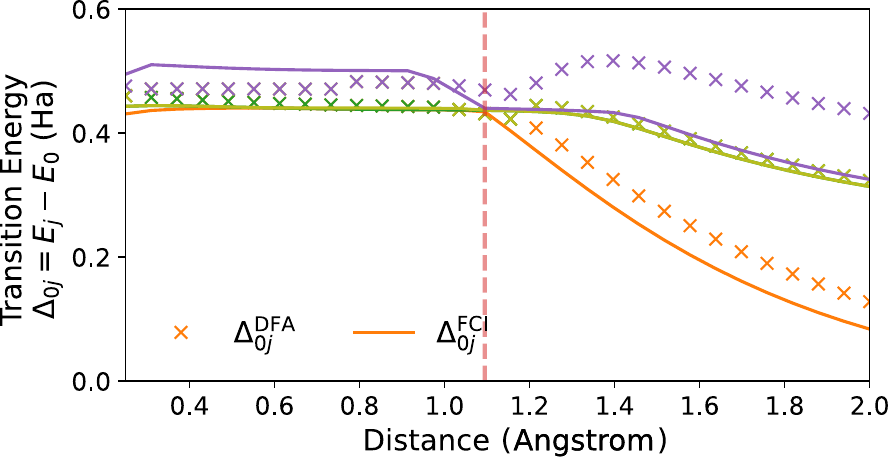}
    \end{subfigure}
    \caption{Methane-dissociation curve in 6-31G using the LDA-DFA with the energies in the top and transition energies in the bottom panel.}
    \label{fig:Appendix:Methane631gLDA}
\end{figure}

\begin{figure}[!ht]
    \centering
    \begin{subfigure}
        \centering
        \includegraphics[width=1\linewidth]{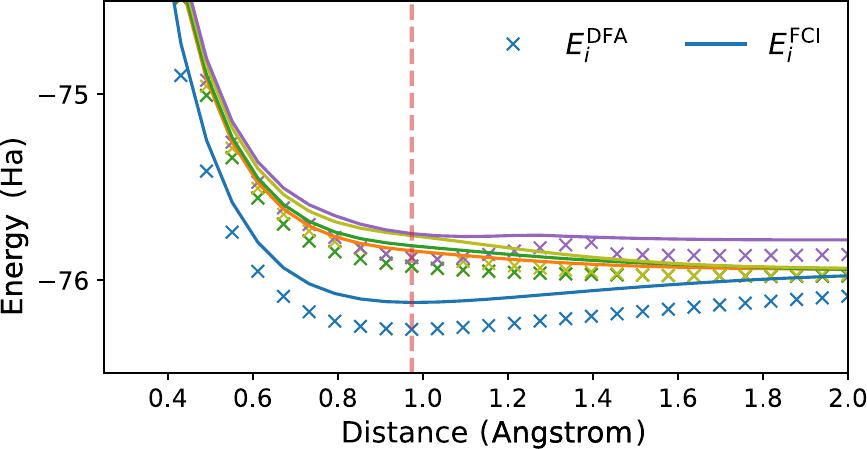}
    \end{subfigure}
    
    \begin{subfigure}
        \centering
        \includegraphics[width=1\linewidth]{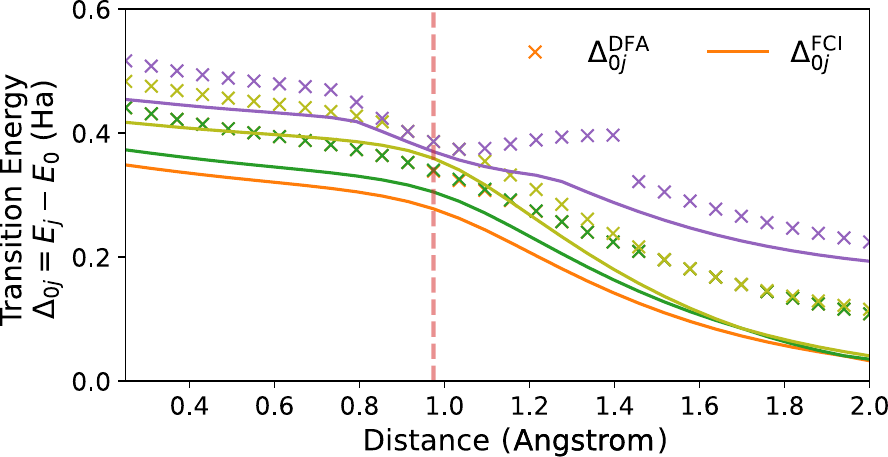}
    \end{subfigure}
    \caption{Water-dissociation curve in 6-31G using the LDA-DFA with the energies in the top and transition energies in the bottom panel.}
    \label{fig:Appendix:Water631gLDA}
\end{figure}

\begin{figure}[!ht]
    \centering
    \begin{subfigure}
        \centering
        \includegraphics[width=1\linewidth]{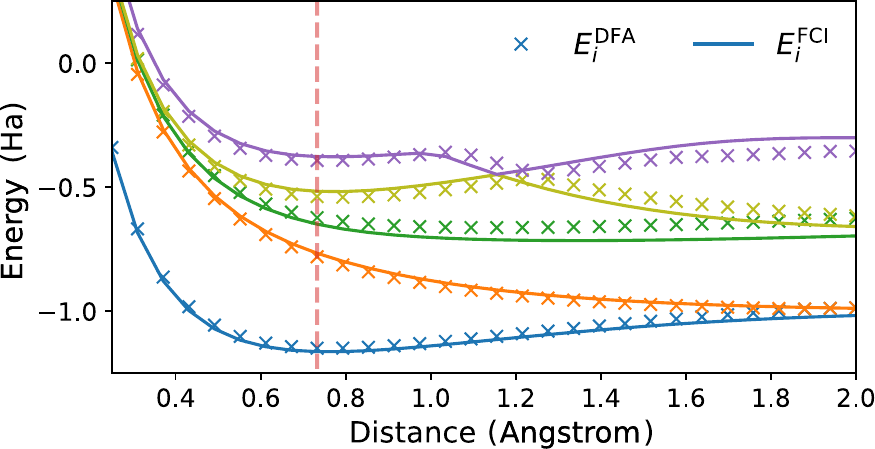}
    \end{subfigure}
    
    \begin{subfigure}
        \centering
        \includegraphics[width=1\linewidth]{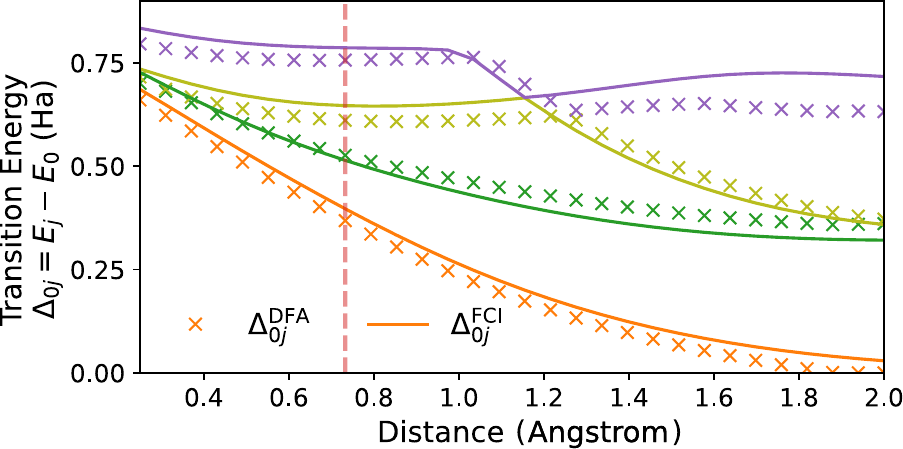}
    \end{subfigure}
    \caption{H$_2$-dissociation curve in cc-pVDZ using the LDA-DFA with the energies in the top and transition energies in the bottom panel.}
    \label{fig:Appendix:HydrogenDimerCcpvdzLDA}
\end{figure}

\clearpage

\subsection{SI: Generalized Gradient Approximation (GGA)}\label{subsec:AppendixGGA}

\begin{figure}[!ht]
    \centering
    \begin{subfigure}
        \centering
        \includegraphics[width=.49\linewidth]{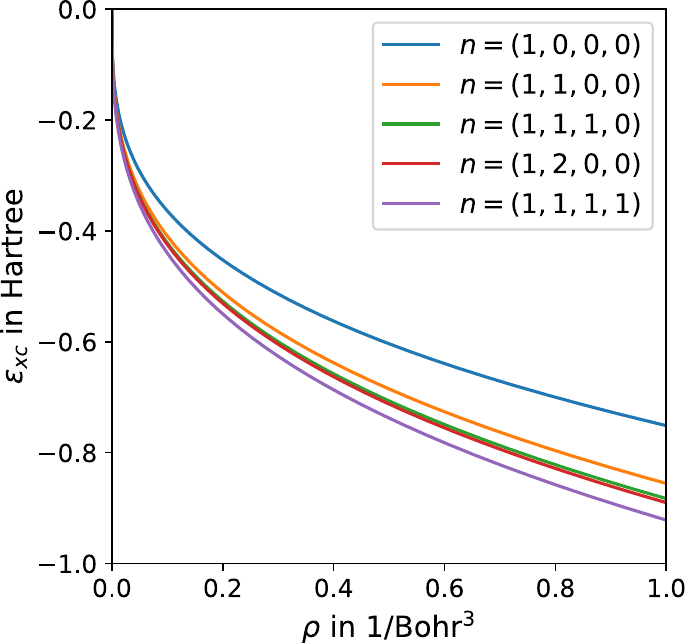}
        \includegraphics[width=.49\linewidth]{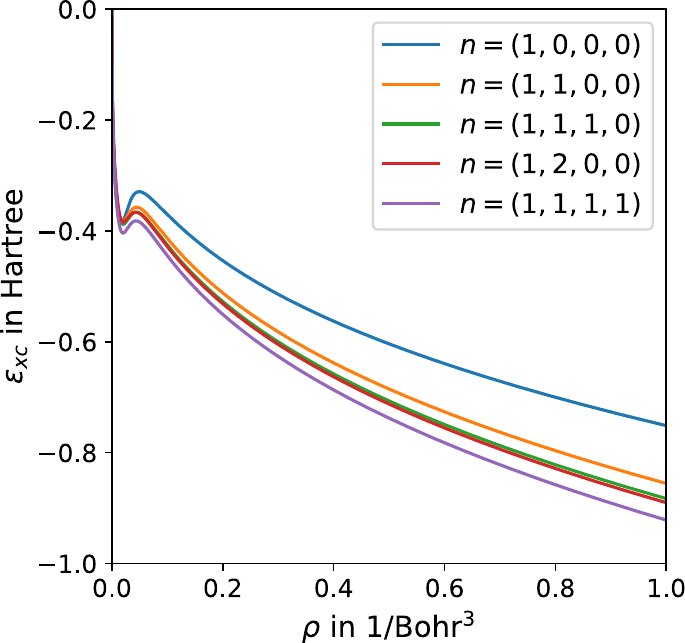}
    \end{subfigure}
    \caption{The fitted XC-energy-density of the noiseless GGA with the numbers in brackets specifying the contributions of the ground-state, triplet-excitation, singlet-excitation and double excitation in this order. The left panel shows a gradient $\sigma$ of zero, the right panel a $\sigma$ of 0.1.}
    \label{fig:Appendix:XCEnergyDensity_GGA}
\end{figure}

\begin{figure}[!ht]
    \centering
    \begin{subfigure}
        \centering
        \includegraphics[width=1\linewidth]{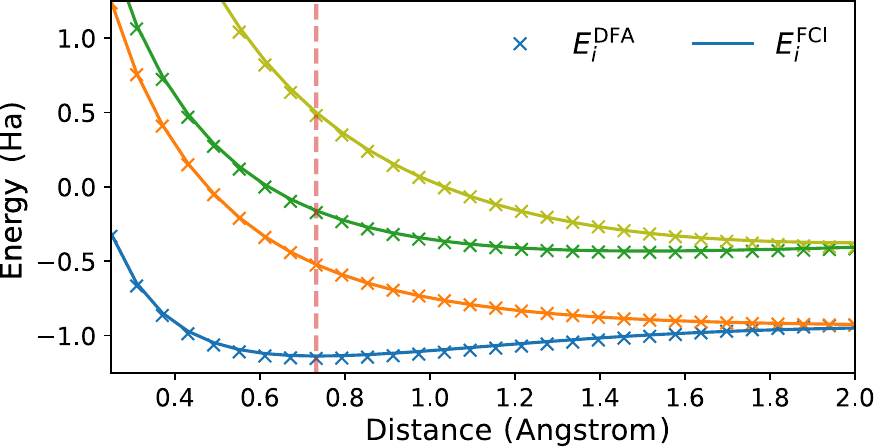}
    \end{subfigure}
    
    \begin{subfigure}
        \centering
        \includegraphics[width=1\linewidth]{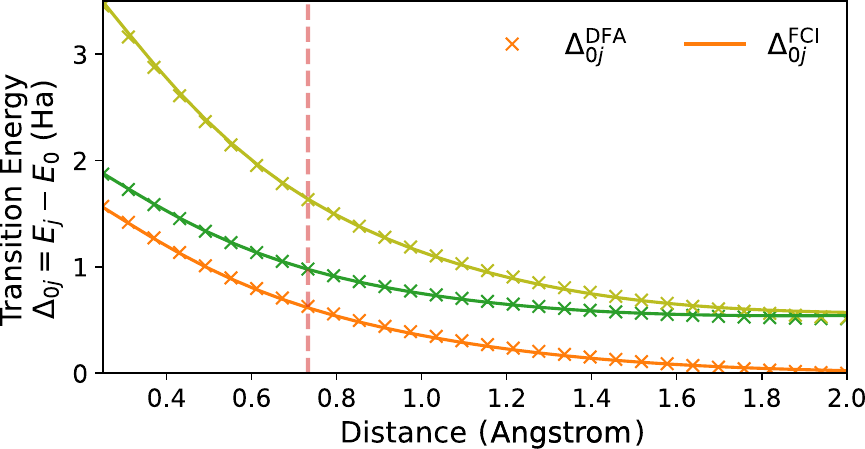}
    \end{subfigure}
    \caption{H$_2$-dissociation curve in Sto3g using the GGA-DFA with the energies in the top and transition energies in the bottom panel.}
    \label{fig:Appendix:HydrogenDimerSto3gGGA}
\end{figure}

\begin{figure}[!ht]
    \centering
    \begin{subfigure}
        \centering
        \includegraphics[width=1\linewidth]{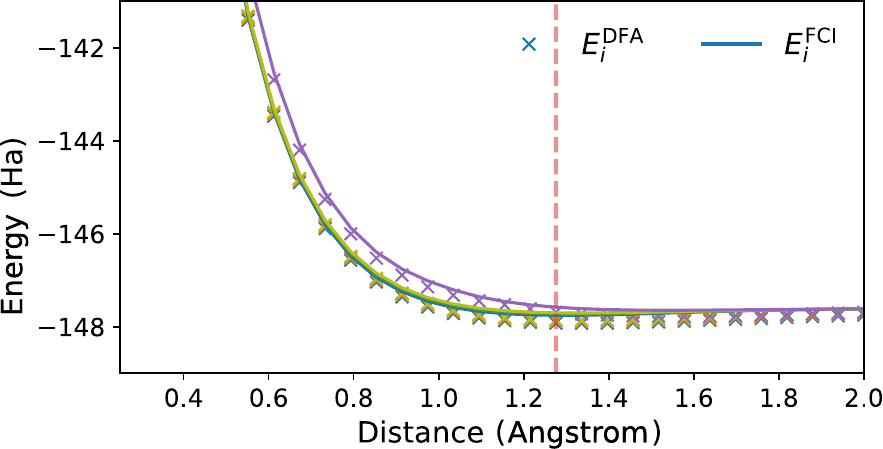}
    \end{subfigure}
    
    \begin{subfigure}
        \centering
        \includegraphics[width=1\linewidth]{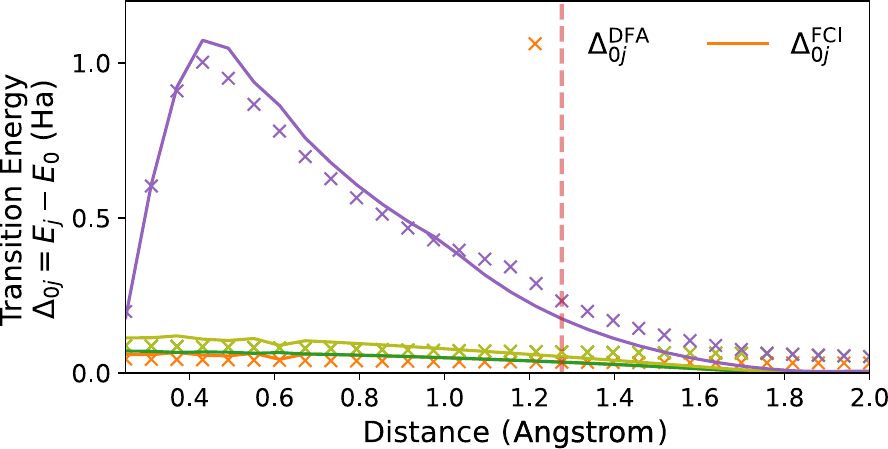}
    \end{subfigure}
    \caption{O$_2$-dissociation curve in Sto3g using the GGA-DFA with the energies in the top and transition energies in the bottom panel.}
    \label{fig:Appendix:OxygenDimerSto3gGGA}
\end{figure}

The analogous strategy, as specified in section \ref{sec:Results} in the main manuscript, was applied to GGA, particularly PBE. The fit values are colleccted in Tab.~\ref{tab:NoislessGGAFitParameters} and the xc-energy density for different gradients can be seen in Fig.~\ref{fig:Appendix:XCEnergyDensity_GGA}, where $\sigma$ is the square root of the sum of the gradients squared. Analogous to the LDA, the test for different molecules in Sto3g and 631g are collected in Tabs.~\ref{tab:GGAVsTDDFTExtensiveTableSto3g} and \ref{tab:GGAVsTDDFTExtensiveTable631G} with the results being made better readable in Fig.~\ref{fig:BiggerMoleculesGGA} in the main text and Tabs.~\ref{tab:GGAVsTDDFTTableSto3g_Median_appendix} and \ref{tab:GGAVsTDDFTTable631G} to compare the different versions of our DFA to TDDFT. Beyond this, numerous dissociation curves are collected from H$_2$ (Fig.~\ref{fig:Appendix:HydrogenDimerSto3gGGA} to Methane (Fig.~\ref{fig:Appendix:Methane631gGGA}) where overall the energies show a slight improvement over the LDA, but the main results repeat overall, including the test of the triplet-correction for O$_2$ giving reasonably good agreement (Fig.~\ref{fig:Appendix:OxygenDimerSto3gGGA}) even up to the kink in the fourth excited energy in water due to the selection of the KS-orbitals from which the excitation in question takes place (Fig.~\ref{fig:Appendix:Water631gGGA}). Again, in principle, the formalism is capable of avoiding this kink, however, in its current version this would require considerable overhead thus we refrained from implementing it in the currently available code.

\begin{table}[ht]
    \centering
    \scalebox{.5}{\begin{tabular}{c|c|c|c|c|c|c|c|c|c|c|c|c}
          & & $C_x$     & $a_0$     & $\alpha_1$        & $\beta_1$     & $\beta_2$     & $\beta_3$       & $\beta_4$     & $\kappa$     & $\mu$     & $\gamma$       & $\beta_c$     \\ \hline
          
          \makecell{literature \\ values} &  & 0.7386 & 0.0311 & 0.2137 & 7.5957 & 3.5876 & 1.6382 & 0.4929 & 0.8040 & 0.2195 & 0.0311 & 0.0667 \\ \hline
          
        \makecell{no \\ correc- \\ tion} & \makecell{$w=$\\$\left(1,0,0,0\right)$}  
        &0.68635    &    0.02598    &    0.02496    &    6.90161    &    2.71283    &    1.31324    &    0.45046    &    1.56190    &    0.36955    &    0.03441    &    0.06133\\
        & \makecell{$w=$\\$\left(\frac{1}{2},\frac{1}{2},0,0\right)$}    
        &0.79601    &    0.02877    &    0.02351    &    8.21045    &    3.73938    &    1.67900    &    0.49816    &    1.10697    &    0.29234    &    0.03116    &    0.07067\\
        & \makecell{$w=$\\$\left(\frac{1}{3},\frac{1}{3},\frac{1}{3},0\right)$} 
        &0.82477    &    0.02877    &    0.02327    &    8.51202    &    3.90409    &    1.73087    &    0.50426    &    1.03375    &    0.28485    &    0.03083    &    0.07461\\
        & \makecell{$w=$\\$\left(\frac{1}{4},\frac{1}{4},\frac{1}{4},\frac{1}{4}\right)$}
        &0.86205    &    0.02905    &    0.02353    &    8.22929    &    3.75383    &    1.67730    &    0.49684    &    1.03138    &    0.27703    &    0.03148    &    0.07174
    \end{tabular}}
    \caption{Fitted values for the BLUs-GGA-Functional are collected here.}
    \label{tab:NoislessGGAFitParameters}
\end{table}

\begin{sidewaystable}
    \centering
    \scalebox{.5}{
    \begin{tabular}{c|c|c|c|c|c|c|c|c|c|c|c|c|c|c|c|c|c|c|c|c|c|c|c|c|c|c}
    Molecule&        $E_{{HF}}$&   $E_0$BLUeS&   $E_1$BLUeS&   $E_2$BLUeS&   $E_3$BLUeS&   $E_4$BLUeS&     $E_0$FCI&     $E_1$FCI&     $E_2$FCI&     $E_3$FCI&     $E_4$FCI&     $E_0$tddft&     $E_1$tddft&     $E_2$tddft&     $E_3$tddft&     $E_4$tddft&BLUeS$E_0$err&BLUeS$E_1$err&BLUeS$E_2$err&BLUeS$E_3$err&BLUeS$E_4$err&tddft$E_0$err&tddft$E_1$err& tddft$E_2$err& tddft$E_3$err& tddft$E_4$err \\ \hline
H2 - Sto3g    &          -1.12&          -1.15&          -0.53&          -0.18&           0.46&           0.00&          -1.14&          -0.53&          -0.17&           0.48&           0.00&          -1.15&          -0.54&          -0.21&           0.00&           0.00&       -10.12&        -2.26&        -8.28&       -13.10&         0.00&        -9.28&        -6.80&       -28.80&      -303.18&         0.00 \\
HeH+ - Sto3g  &          -2.85&          -2.89&          -2.16&          -1.96&          -0.63&           0.00&          -2.86&          -2.17&          -2.00&          -0.67&           0.00&          -2.89&          -2.26&          -2.00&           0.00&           0.00&       -18.41&        10.84&        23.95&        27.05&         0.00&       -16.09&       -51.06&        -3.17&       419.74&         0.00 \\
HF - Sto3g    &         -98.57&         -98.65&         -98.18&         -98.18&         -98.13&         -98.13&         -98.60&         -98.16&         -98.16&         -98.12&         -98.12&         -98.82&         -98.44&         -98.44&         -98.38&         -98.38&       -34.28&       -10.96&       -10.96&       -10.60&       -10.60&      -139.89&      -173.63&      -173.63&      -162.09&      -162.09 \\
HCl - Sto3g   &        -455.13&        -454.84&        -454.43&        -454.43&        -454.41&        -454.41&        -455.15&        -454.76&        -454.76&        -454.73&        -454.73&        -455.55&        -455.21&        -455.21&        -455.17&        -455.17&       193.99&       210.67&       210.67&       206.94&       206.94&      -250.46&      -277.92&      -277.92&      -270.02&      -270.02 \\
LiH - Sto3g   &          -7.86&          -7.92&          -7.77&          -7.77&          -7.75&          -7.75&          -7.88&          -7.77&          -7.75&          -7.72&          -7.72&          -7.92&          -7.82&          -7.79&          -7.77&          -7.77&       -26.62&        -2.35&       -13.18&       -22.10&       -22.10&       -24.02&       -31.43&       -25.23&       -34.35&       -34.35 \\
OH - Sto3g    &         -74.06&         -74.16&         -73.80&         -73.80&         -73.73&         -73.73&         -74.08&         -73.74&         -73.74&         -73.68&         -73.68&         -74.30&         -74.01&         -74.01&         -73.93&         -73.93&       -50.14&       -31.96&       -31.96&       -33.29&       -33.29&      -139.49&      -166.14&      -166.14&      -160.52&      -160.52 \\
F2 - Sto3g    &        -195.97&        -196.18&        -196.02&        -196.02&        -195.96&        -195.96&        -196.05&        -195.89&        -195.89&        -195.85&        -195.85&        -196.49&        -196.38&        -196.38&        -196.31&        -196.31&       -80.35&       -84.99&       -84.99&       -69.03&       -69.03&      -274.24&      -306.84&      -306.84&      -288.02&      -288.02 \\
N2 - Sto3g    &        -107.50&        -107.78&        -107.49&        -107.49&        -107.41&        -107.41&        -107.65&        -107.35&        -107.35&        -107.34&        -107.30&        -107.93&        -107.67&        -107.67&        -107.62&        -107.59&       -79.63&       -81.78&       -81.78&       -44.39&       -66.97&      -171.96&      -195.58&      -195.58&      -177.47&      -180.05 \\
CH2 singlet - Sto3g&         -38.37&         -38.50&         -38.46&         -38.36&         -38.22&         -38.19&         -38.46&         -38.43&         -38.35&         -38.22&         -38.19&         -38.55&         -38.50&         -38.34&         -38.30&         -38.12&       -24.47&       -18.79&        -7.20&        -1.65&        -3.77&       -52.54&       -43.20&         7.56&       -50.02&        42.55 \\
BeH2 - Sto3g  &         -15.56&         -15.65&         -15.40&         -15.40&         -15.39&         -15.39&         -15.59&         -15.33&         -15.33&         -15.33&         -15.33&         -15.65&         -15.42&         -15.42&         -15.41&         -15.41&       -33.74&       -39.99&       -39.99&       -38.49&       -38.49&       -35.58&       -54.98&       -54.98&       -52.75&       -52.75 \\
H2O - Sto3g   &         -74.96&         -75.09&         -74.66&         -74.60&         -74.56&         -74.56&         -75.01&         -74.61&         -74.55&         -74.51&         -74.51&         -75.23&         -74.88&         -74.81&         -74.79&         -74.77&       -49.81&       -29.01&       -29.59&       -33.44&       -34.65&      -133.65&      -167.12&      -159.18&      -178.18&      -164.16 \\
CH3+ - Sto3g  &         -38.77&         -38.90&         -38.67&         -38.67&         -38.64&         -38.64&         -38.83&         -38.62&         -38.62&         -38.58&         -38.58&         -38.94&         -38.76&         -38.76&         -38.70&         -38.70&       -41.09&       -31.66&       -31.66&       -33.82&       -33.83&       -67.17&       -84.13&       -84.13&       -74.51&       -74.51 \\
BH3 - Sto3g   &         -26.07&         -26.19&         -25.93&         -25.93&         -25.91&         -25.91&         -26.12&         -25.87&         -25.87&         -25.85&         -25.85&         -26.22&         -26.00&         -26.00&         -25.97&         -25.97&       -44.55&       -42.03&       -42.04&       -40.85&       -40.85&       -63.17&       -85.58&       -85.59&       -73.58&       -73.58 \\
BF - Sto3g    &        -122.36&        -122.55&        -122.37&        -122.37&        -122.23&        -122.23&        -122.44&        -122.32&        -122.32&        -122.17&        -122.17&        -122.73&        -122.62&        -122.62&        -122.48&        -122.48&       -67.11&       -35.61&       -35.61&       -36.73&       -36.73&      -182.16&      -193.71&      -193.71&      -193.83&      -193.83 \\
CH4 - Sto3g   &         -39.73&         -39.88&         -39.19&         -39.19&         -39.19&         -39.19&         -39.81&         -39.20&         -39.14&         -39.14&         -39.14&         -39.97&         -39.36&         -39.32&         -39.32&         -39.32&       -48.15&         5.99&       -29.77&       -29.77&       -29.77&      -101.08&      -100.92&      -110.78&      -110.78&      -110.78 \\
CN- - Sto3g   &         -90.94&         -91.21&         -90.94&         -90.94&         -90.87&         -90.87&         -91.08&         -90.81&         -90.81&         -90.79&         -90.75&         -91.36&         -91.12&         -91.12&         -91.08&         -91.05&       -83.27&       -81.51&       -81.51&       -51.02&       -73.34&      -176.76&      -196.42&      -196.42&      -183.13&      -185.75 \\
CO - Sto3g    &        -111.22&        -111.49&        -111.22&        -111.22&        -111.12&        -111.12&        -111.36&        -111.13&        -111.13&        -111.03&        -111.03&        -111.65&        -111.43&        -111.43&        -111.33&        -111.33&       -77.90&       -57.19&       -57.19&       -56.33&       -56.33&      -177.77&      -192.02&      -192.02&      -185.96&      -185.96 \\
H2S - Sto3g   &        -394.31&        -394.11&        -393.80&        -393.77&        -393.74&        -393.69&        -394.35&        -394.04&        -394.01&        -393.98&        -393.93&        -394.76&        -394.48&        -394.44&        -394.42&        -394.37&       150.72&       152.89&       150.46&       152.05&       156.58&      -251.86&      -274.19&      -268.83&      -278.47&      -272.70 \\
NaH - Sto3g   &        -160.30&        -160.33&        -160.05&        -159.98&        -159.82&        -159.82&        -160.36&        -160.14&        -160.08&        -159.87&        -159.87&        -160.61&        -160.46&        -160.36&        -160.21&        -160.21&        14.78&        55.88&        66.47&        34.42&        34.42&      -159.36&      -201.14&      -173.96&      -209.00&      -209.00 \\
NH3 - Sto3g   &         -55.45&         -55.60&         -55.10&         -55.07&         -55.07&         -55.05&         -55.52&         -55.04&         -55.00&         -55.00&         -54.99&         -55.71&         -55.31&         -55.26&         -55.25&         -55.25&       -51.20&       -38.42&       -42.50&       -42.03&       -37.32&      -118.48&      -170.98&      -163.09&      -156.89&      -165.09 \\
HOCl - Sto3g  &        -528.93&        -528.77&        -528.61&        -528.56&        -528.49&        -528.44&        -529.00&        -528.85&        -528.80&        -528.77&        -528.72&        -529.60&        -529.49&        -529.43&        -529.41&        -529.36&       144.53&       150.40&       151.26&       172.21&       177.91&      -377.63&      -406.15&      -399.09&      -404.23&      -398.09 \\
LiF - Sto3g   &        -105.36&        -105.55&        -105.36&        -105.36&        -105.36&        -105.36&        -105.43&        -105.32&        -105.32&        -105.32&        -105.32&        -105.71&        -105.61&        -105.61&        -105.61&        -105.60&       -71.29&       -22.91&       -22.91&       -24.30&       -24.30&      -174.04&      -182.56&      -178.53&      -179.92&      -177.96 \\
(HF)2 - Sto3g &        -197.15&        -197.32&        -196.91&        -196.91&        -196.91&        -196.91&        -197.20&        -196.76&        -196.76&        -196.74&        -196.74&        -197.66&        -197.34&        -197.34&        -197.33&        -197.33&       -71.50&       -90.41&       -91.77&      -103.91&      -103.95&      -286.02&      -363.13&      -364.43&      -372.88&      -372.86 \\
PH3 - Sto3g   &        -338.63&        -338.52&        -338.16&        -338.16&        -338.06&        -338.06&        -338.70&        -338.34&        -338.34&        -338.27&        -338.25&        -339.08&        -338.75&        -338.75&        -338.67&        -338.67&       112.84&       111.06&       111.06&       131.64&       119.24&      -240.35&      -261.77&      -261.77&      -248.98&      -261.38 \\
H2O2 - Sto3g  &        -148.76&        -149.03&        -148.80&        -148.75&        -148.74&        -148.68&        -148.87&        -148.64&        -148.60&        -148.59&        -148.55&        -149.29&        -149.11&        -149.06&        -149.05&        -148.99&      -104.85&       -98.15&       -97.62&       -92.78&       -78.98&      -263.08&      -292.75&      -289.68&      -283.39&      -278.41 \\
HNC - Sto3g   &         -91.64&         -91.91&         -91.61&         -91.61&         -91.51&         -91.51&         -91.79&         -91.55&         -91.55&         -91.48&         -91.43&         -92.05&         -91.83&         -91.83&         -91.76&         -91.73&       -77.02&       -41.59&       -41.59&       -18.07&       -47.73&      -164.27&      -179.35&      -179.35&      -175.36&      -185.68 \\
MgH2 - Sto3g  &        -198.20&        -198.21&        -197.94&        -197.85&        -197.85&        -197.85&        -198.26&        -197.98&        -197.90&        -197.86&        -197.86&        -198.55&        -198.29&        -198.23&        -198.20&        -198.20&        27.11&        21.47&        35.26&        11.85&        11.85&      -183.96&      -197.21&      -208.08&      -212.77&      -212.77 \\
HCN - Sto3g   &         -91.68&         -91.96&         -91.63&         -91.63&         -91.63&         -91.63&         -91.84&         -91.57&         -91.51&         -91.51&         -91.50&         -92.10&         -91.84&         -91.80&         -91.80&         -91.80&       -73.66&       -39.32&       -78.74&       -78.74&       -82.45&      -159.15&      -166.41&      -185.14&      -185.14&      -185.74 \\
LiOH - Sto3g  &         -81.76&         -81.96&         -81.80&         -81.80&         -81.80&         -81.80&         -81.85&         -81.74&         -81.74&         -81.74&         -81.74&         -82.10&         -82.01&         -82.01&         -82.00&         -82.00&       -73.81&       -33.79&       -33.79&       -35.45&       -35.45&      -157.45&      -167.58&      -167.58&      -162.86&      -162.86 \\
AlH3 - Sto3g  &        -240.71&        -240.69&        -240.40&        -240.40&        -240.40&        -240.40&        -240.77&        -240.47&        -240.47&        -240.47&        -240.47&        -241.09&        -240.84&        -240.84&        -240.82&        -240.82&        52.97&        44.07&        44.07&        45.76&        45.76&      -201.18&      -229.60&      -229.60&      -219.07&      -219.07 \\
H2CO - Sto3g  &        -112.35&        -112.64&        -112.46&        -112.45&        -112.31&        -112.31&        -112.50&        -112.36&        -112.35&        -112.27&        -112.18&        -112.83&        -112.72&        -112.68&        -112.60&        -112.55&       -89.48&       -61.65&       -61.34&       -25.13&       -85.55&      -207.40&      -226.00&      -210.54&      -208.56&      -234.62 \\
SiO - Sto3g   &        -359.40&        -359.46&        -359.26&        -359.26&        -359.21&        -359.21&        -359.55&        -359.36&        -359.36&        -359.36&        -359.33&        -360.06&        -359.88&        -359.88&        -359.88&        -359.85&        55.08&        62.29&        59.23&        92.47&        77.48&      -318.80&      -324.81&      -327.13&      -327.13&      -326.30 \\
SiH4 - Sto3g  &        -287.91&        -287.85&        -287.37&        -287.37&        -287.37&        -287.33&        -287.98&        -287.52&        -287.51&        -287.51&        -287.51&        -288.34&        -287.88&        -287.88&        -287.88&        -287.88&        83.03&        92.81&        88.05&        88.05&       114.63&      -224.08&      -226.46&      -229.50&      -229.50&      -229.50 \\
C2H2 - Sto3g  &         -75.85&         -76.13&         -75.82&         -75.82&         -75.82&         -75.82&         -76.02&         -75.78&         -75.71&         -75.71&         -75.67&         -76.25&         -76.02&         -75.98&         -75.98&         -75.93&       -64.45&       -27.72&       -73.98&       -73.98&       -98.88&      -142.16&      -152.88&      -174.13&      -174.13&      -163.81 \\
(H2O)2 - Sto3g&        -149.94&        -150.20&        -149.82&        -149.82&        -149.78&        -149.78&        -150.04&        -149.65&        -149.62&        -149.60&        -149.57&        -150.48&        -150.20&        -150.20&        -150.15&        -150.11&      -102.53&      -101.25&      -119.36&      -114.09&      -133.09&      -273.32&      -343.53&      -359.61&      -344.46&      -341.30 \\
BeF2 - Sto3g  &        -210.64&        -210.92&        -210.61&        -210.61&        -210.60&        -210.60&        -210.74&        -210.43&        -210.43&        -210.43&        -210.43&        -211.27&        -210.99&        -210.99&        -210.99&        -210.98&      -110.20&      -108.64&      -108.64&      -110.51&      -110.51&      -331.68&      -347.26&      -347.26&      -351.35&      -344.70 \\
CO2 - Sto3g   &        -185.06&        -185.49&        -185.19&        -185.19&        -185.19&        -185.19&        -185.28&        -185.01&        -184.99&        -184.99&        -184.98&        -185.80&        -185.54&        -185.52&        -185.52&        -185.49&      -136.41&      -114.58&      -126.58&      -126.58&      -133.57&      -327.69&      -337.42&      -337.37&      -337.37&      -325.24 \\
C2H4 - Sto3g  &         -77.07&         -77.36&         -77.12&         -76.96&         -76.95&         -76.89&         -77.23&         -77.05&         -76.82&         -76.81&         -76.80&         -77.51&         -77.33&         -77.17&         -77.15&         -77.13&       -78.66&       -46.53&       -93.03&       -84.00&       -54.12&      -171.35&      -177.92&      -221.83&      -210.09&      -205.56 \\
NaCl - Sto3g  &        -614.52&        -614.19&        -613.84&        -613.84&        -613.84&        -613.84&        -614.57&        -614.22&        -614.22&        -614.22&        -614.22&        -615.19&        -615.00&        -615.00&        -615.00&        -615.00&       239.10&       237.31&       237.31&       235.98&       235.98&      -390.34&      -490.39&      -490.39&      -488.58&      -488.58
    \end{tabular}
    }
    \caption{Collection of tests for the noiseless GGA against TDDFT for STO-3G with FCI as reference results across different molecules.}
    \label{tab:GGAVsTDDFTExtensiveTableSto3g}
\end{sidewaystable}

\begin{sidewaystable}
    \centering
    \scalebox{.5}{
    \begin{tabular}{c|c|c|c|c|c|c|c|c|c|c|c|c|c|c|c|c|c|c|c|c|c|c|c|c|c|c}
    Molecule&        $E_{{HF}}$&   $E_0$BLUeS&   $E_1$BLUeS&   $E_2$BLUeS&   $E_3$BLUeS&   $E_4$BLUeS&     $E_0$FCI&     $E_1$FCI&     $E_2$FCI&     $E_3$FCI&     $E_4$FCI&     $E_0$tddft&     $E_1$tddft&     $E_2$tddft&     $E_3$tddft&     $E_4$tddft&BLUeS$E_0$err&BLUeS$E_1$err&BLUeS$E_2$err&BLUeS$E_3$err&BLUeS$E_4$err&tddft$E_0$err&tddft$E_1$err& tddft$E_2$err& tddft$E_3$err& tddft$E_4$err \\ \hline
H2 - 631g     &          -1.13&          -1.15&          -0.76&          -0.58&          -0.32&          -0.11&          -1.15&          -0.76&          -0.59&          -0.29&          -0.10&          -1.16&          -0.77&          -0.62&          -0.30&          -0.12&        -0.46&         0.71&         5.63&       -15.97&        -3.40&        -6.42&        -9.15&       -20.93&        -3.76&        -9.01 \\
HeH+ - 631g   &          -2.90&          -2.95&          -2.23&          -2.07&          -1.47&          -1.42&          -2.93&          -2.26&          -2.11&          -1.43&          -1.40&          -2.95&          -2.34&          -2.12&          -1.54&          -1.47&       -12.82&        17.51&        26.24&       -25.03&       -12.88&       -13.34&       -47.36&        -6.66&       -68.05&       -43.81 \\
LiH - 631g    &          -7.98&          -8.04&          -7.91&          -7.91&          -7.90&          -7.90&          -8.00&          -7.89&          -7.88&          -7.85&          -7.85&          -8.04&          -7.95&          -7.92&          -7.91&          -7.91&       -28.64&        -9.41&       -18.48&       -28.28&       -28.28&       -25.71&       -33.76&       -26.49&       -33.93&       -33.93 \\
BeH2 - 631g   &         -15.76&         -15.84&         -15.63&         -15.63&         -15.62&         -15.62&         -15.80&         -15.57&         -15.57&         -15.57&         -15.57&         -15.85&         -15.65&         -15.65&         -15.64&         -15.64&       -26.12&       -39.20&       -39.20&       -34.62&       -34.62&       -33.47&       -49.43&       -49.43&       -43.65&       -43.65 \\
H2O - 631g    &         -75.98&         -76.14&         -75.82&         -75.82&         -75.77&         -75.77&         -76.12&         -75.84&         -75.81&         -75.76&         -75.75&         -76.30&         -76.05&         -76.02&         -75.99&         -75.96&       -15.00&         8.49&        -6.53&        -6.98&       -13.70&      -112.17&      -132.10&      -131.83&      -145.43&      -135.67 \\
NH3 - 631g    &         -56.16&         -56.32&         -56.03&         -56.03&         -55.99&         -55.99&         -56.29&         -56.03&         -56.00&         -55.94&         -55.94&         -56.45&         -56.23&         -56.21&         -56.15&         -56.14&       -20.69&        -3.34&       -13.18&       -28.39&       -28.43&      -100.86&      -125.37&      -126.03&      -125.53&      -125.53 \\
OH - 631g     &         -75.31&         -75.46&         -75.26&         -75.26&         -75.26&         -75.26&         -75.44&         -75.26&         -75.26&         -75.24&         -75.24&         -75.62&         -75.47&         -75.47&         -75.44&         -75.44&       -13.16&         0.43&         0.43&       -11.75&       -11.75&      -110.05&      -129.46&      -129.46&      -128.09&      -128.09 \\
HF - 631g     &         -99.98&        -100.11&         -99.71&         -99.71&         -99.71&         -99.71&        -100.11&         -99.74&         -99.74&         -99.72&         -99.72&        -100.30&         -99.98&         -99.98&         -99.95&         -99.95&         2.43&        20.49&        20.49&         5.68&         5.68&      -117.69&      -148.62&      -148.62&      -146.61&      -146.61 \\
CO - 631g     &        -112.67&        -112.95&        -112.70&        -112.70&        -112.61&        -112.61&        -112.88&        -112.65&        -112.65&        -112.56&        -112.56&        -113.13&        -112.93&        -112.93&        -112.83&        -112.83&       -48.05&       -34.26&       -34.26&       -27.68&       -31.28&      -161.82&      -175.09&      -175.09&      -167.49&      -169.65 \\
(H2O)2 - 631g &        -151.98&        -152.30&        -152.03&        -152.03&        -152.03&        -152.02&        -152.25&        -151.96&        -151.95&        -151.94&        -151.93&        -152.61&        -152.42&        -152.42&        -152.37&        -152.36&       -28.75&       -39.11&       -45.61&       -56.25&       -56.53&      -227.35&      -288.35&      -293.73&      -272.82&      -271.52 \\
HCN - 631g    &         -92.83&         -93.12&         -92.84&         -92.84&         -92.84&         -92.84&         -93.04&         -92.80&         -92.74&         -92.74&         -92.74&         -93.28&         -93.05&         -93.01&         -93.01&         -93.01&       -49.90&       -22.52&       -59.35&       -59.65&       -59.65&      -148.15&      -153.22&      -169.71&      -170.01&      -167.32 \\
HNC - 631g    &         -92.81&         -93.10&         -92.84&         -92.84&         -92.73&         -92.73&         -93.01&         -92.79&         -92.79&         -92.74&         -92.70&         -93.25&         -93.05&         -93.05&         -92.99&         -92.96&       -51.31&       -27.90&       -27.90&         5.35&       -20.82&      -149.98&      -162.96&      -162.96&      -155.29&      -164.92 \\
C2H4 - 631g   &         -78.00&         -78.28&         -78.08&         -77.97&         -77.91&         -77.91&         -78.21&         -78.05&         -77.88&         -77.87&         -77.86&         -78.45&         -78.29&         -78.17&         -78.15&         -78.14&       -41.65&       -19.10&       -53.70&       -24.23&       -33.55&      -150.32&      -154.54&      -182.27&      -174.26&      -176.38 \\
H2CO - 631g   &        -113.81&        -114.11&        -113.96&        -113.94&        -113.80&        -113.80&        -114.04&        -113.91&        -113.89&        -113.82&        -113.73&        -114.33&        -114.22&        -114.19&        -114.12&        -114.06&       -47.12&       -30.34&       -31.83&        10.70&       -44.71&      -183.31&      -194.21&      -185.34&      -186.06&      -204.67 \\
N2 - 631g     &        -108.87&        -109.18&        -108.90&        -108.90&        -108.84&        -108.84&        -109.10&        -108.81&        -108.80&        -108.80&        -108.76&        -109.35&        -109.09&        -109.09&        -109.07&        -109.04&       -53.35&       -58.44&       -60.74&       -22.68&       -51.88&      -162.06&      -179.01&      -181.31&      -168.51&      -176.92 \\
CH4 - 631g    &         -40.18&         -40.33&         -39.91&         -39.91&         -39.91&         -39.87&         -40.30&         -39.86&         -39.86&         -39.86&         -39.86&         -40.44&         -40.02&         -40.02&         -40.02&         -40.01&       -19.78&       -30.18&       -30.18&       -30.18&        -9.53&       -87.26&       -99.77&       -99.77&       -99.77&       -92.47 \\
BF - 631g     &        -124.06&        -124.28&        -124.12&        -124.12&        -123.99&        -123.99&        -124.24&        -124.11&        -124.11&        -123.98&        -123.98&        -124.48&        -124.37&        -124.37&        -124.25&        -124.25&       -25.27&        -8.31&        -8.31&        -6.19&        -6.19&      -152.29&      -164.77&      -164.77&      -165.45&      -165.45 \\
F2 - 631g     &        -198.65&        -198.94&        -198.82&        -198.82&        -198.76&        -198.76&        -198.92&        -198.79&        -198.79&        -198.75&        -198.75&        -199.30&        -199.21&        -199.21&        -199.15&        -199.15&       -17.71&       -14.75&       -14.75&       -11.29&       -11.29&      -239.40&      -259.96&      -259.96&      -251.27&      -251.27 \\
HCl - 631g    &        -460.04&        -459.81&        -459.51&        -459.51&        -459.50&        -459.50&        -460.10&        -459.81&        -459.81&        -459.79&        -459.79&        -460.57&        -460.30&        -460.30&        -460.28&        -460.28&       180.54&       185.31&       185.31&       178.42&       178.42&      -294.69&      -309.30&      -309.30&      -306.35&      -306.35 \\
NaH - 631g    &        -162.37&        -162.43&        -162.32&        -162.28&        -162.28&        -162.28&        -162.39&        -162.31&        -162.29&        -162.26&        -162.26&        -162.71&        -162.64&        -162.60&        -162.58&        -162.58&       -25.65&        -3.97&         1.72&       -14.73&       -14.73&      -200.31&      -209.76&      -196.39&      -202.24&      -202.24 \\
LiF - 631g    &        -106.92&        -107.10&        -106.86&        -106.86&        -106.86&        -106.86&        -107.06&        -106.85&        -106.85&        -106.85&        -106.85&        -107.28&        -107.15&        -107.15&        -107.14&        -107.14&       -26.79&        -7.72&        -7.72&        -9.31&        -9.31&      -137.92&      -184.46&      -184.46&      -184.81&      -184.81 \\
LiOH - 631g   &         -82.89&         -83.10&         -82.93&         -82.93&         -82.93&         -82.93&         -83.04&         -82.89&         -82.89&         -82.88&         -82.88&         -83.24&         -83.14&         -83.14&         -83.14&         -83.14&       -41.82&       -25.55&       -25.55&       -27.61&       -27.61&      -131.20&      -162.07&      -162.07&      -162.69&      -162.69 \\
BeF2 - 631g   &        -213.63&        -213.95&        -213.63&        -213.63&        -213.63&        -213.63&        -213.91&        -213.55&        -213.55&        -213.54&        -213.54&        -214.32&        -214.03&        -214.03&        -214.02&        -214.02&       -23.82&       -50.95&       -50.95&       -56.69&       -56.69&      -261.02&      -299.68&      -299.68&      -299.10&      -299.10 \\
CO2 - 631g    &        -187.51&        -187.97&        -187.67&        -187.67&        -187.67&        -187.67&        -187.85&        -187.57&        -187.55&        -187.55&        -187.54&        -188.31&        -188.05&        -188.03&        -188.03&        -188.00&       -76.84&       -60.62&       -75.46&       -75.46&       -83.39&      -290.13&      -297.97&      -302.30&      -302.30&      -294.20 \\
CH3+ - 631g   &         -39.22&         -39.34&         -39.15&         -39.15&         -39.11&         -39.11&         -39.30&         -39.10&         -39.10&         -39.07&         -39.07&         -39.40&         -39.23&         -39.23&         -39.18&         -39.18&       -26.89&       -25.44&       -25.44&       -24.70&       -24.70&       -63.13&       -76.84&       -76.85&       -68.24&       -68.24 \\
HOCl - 631g   &        -534.79&        -534.72&        -534.59&        -534.56&        -534.53&        -534.49&        -534.97&        -534.85&        -534.81&        -534.80&        -534.76&        -535.61&        -535.51&        -535.47&        -535.47&        -535.43&       160.65&       159.23&       155.91&       170.31&       173.66&      -402.41&      -418.73&      -417.19&      -418.97&      -416.01 \\
H2O2 - 631g   &        -150.70&        -151.04&        -150.85&        -150.81&        -150.78&        -150.78&        -150.97&        -150.79&        -150.74&        -150.74&        -150.69&        -151.33&        -151.18&        -151.13&        -151.13&        -151.09&       -43.60&       -36.79&       -41.19&       -19.97&       -51.53&      -225.72&      -242.45&      -242.81&      -240.15&      -250.98 \\
SiO - 631g    &        -363.70&        -363.80&        -363.65&        -363.65&        -363.59&        -363.59&        -363.90&        -363.74&        -363.74&        -363.73&        -363.70&        -364.42&        -364.27&        -364.27&        -364.26&        -364.24&        57.61&        56.36&        56.36&        85.58&        70.07&      -329.83&      -335.86&      -335.86&      -334.74&      -337.82 \\
H3+ - 631g    &          -1.27&          -1.31&          -0.79&          -0.79&          -0.59&          -0.59&          -1.30&          -0.77&          -0.77&          -0.59&          -0.59&          -1.32&          -0.80&          -0.80&          -0.62&          -0.62&        -6.19&       -14.85&       -15.04&         3.00&         3.13&        -9.58&       -19.11&       -19.10&       -16.05&       -16.08 \\
BH3 - 631g    &         -26.38&         -26.49&         -26.29&         -26.29&         -26.27&         -26.27&         -26.45&         -26.25&         -26.25&         -26.23&         -26.23&         -26.54&         -26.35&         -26.35&         -26.32&         -26.32&       -24.04&       -29.01&       -29.03&       -25.78&       -25.79&       -54.55&       -68.63&       -68.63&       -60.59&       -60.59 \\
CH2 singlet - 631g&         -38.85&         -38.97&         -38.97&         -38.89&         -38.77&         -38.75&         -38.94&         -38.88&         -38.75&         -38.74&         -38.72&         -39.04&         -39.00&         -38.87&         -38.83&         -38.79&       -19.54&       -58.78&       -88.12&       -16.73&       -21.10&       -63.69&       -78.45&       -80.29&       -57.13&       -44.04 \\
CN- - 631g    &         -92.24&         -92.52&         -92.28&         -92.28&         -92.22&         -92.22&         -92.44&         -92.20&         -92.20&         -92.19&         -92.15&         -92.68&         -92.46&         -92.46&         -92.44&         -92.41&       -50.07&       -54.31&       -54.31&       -18.30&       -44.73&      -149.01&      -165.24&      -165.24&      -153.93&      -163.74 \\
H2S - 631g    &        -398.63&        -398.48&        -398.24&        -398.23&        -398.23&        -398.20&        -398.70&        -398.46&        -398.45&        -398.44&        -398.41&        -399.16&        -398.94&        -398.92&        -398.91&        -398.88&       141.66&       139.59&       135.94&       136.12&       136.09&      -284.17&      -295.94&      -293.70&      -294.94&      -295.12 \\
MgH2 - 631g   &        -200.71&        -200.73&        -200.56&        -200.56&        -200.56&        -200.55&        -200.75&        -200.56&        -200.56&        -200.56&        -200.56&        -201.08&        -200.91&        -200.91&        -200.90&        -200.90&        14.59&        -0.64&        -1.61&        -1.49&         3.01&      -206.59&      -218.79&      -219.76&      -214.34&      -212.75 \\
AlH3 - 631g   &        -243.59&        -243.57&        -243.41&        -243.41&        -243.40&        -243.40&        -243.65&        -243.46&        -243.46&        -243.46&        -243.46&        -244.01&        -243.84&        -243.84&        -243.83&        -243.83&        49.35&        32.02&        32.02&        36.09&        36.09&      -223.96&      -238.70&      -238.70&      -232.12&      -232.12 \\
PH3 - 631g    &        -342.40&        -342.31&        -342.07&        -342.07&        -342.01&        -342.01&        -342.48&        -342.24&        -342.24&        -342.19&        -342.19&        -342.91&        -342.69&        -342.69&        -342.63&        -342.63&       109.51&       107.83&       107.83&       112.80&       112.80&      -269.08&      -277.90&      -277.90&      -277.75&      -277.75 \\
SiH4 - 631g   &        -291.17&        -291.13&        -290.81&        -290.81&        -290.81&        -290.81&        -291.26&        -290.93&        -290.92&        -290.92&        -290.92&        -291.66&        -291.35&        -291.34&        -291.34&        -291.34&        83.53&        78.28&        68.59&        68.59&        68.59&      -251.09&      -262.67&      -262.87&      -262.87&      -262.87 \\
C6H6 - 631g   &        -230.62&        -231.38&        -231.19&        -231.19&        -231.19&        -231.19&        -231.19&        -231.05&        -231.00&        -231.00&        -230.99&        -231.89&        -231.74&        -231.71&        -231.71&        -231.70&      -120.79&       -93.44&      -122.67&      -122.67&      -125.15&      -439.63&      -435.67&      -448.90&      -448.90&      -442.51 \\
C4H6 - 631g   &        -154.86&        -155.40&        -155.25&        -155.14&        -155.14&        -155.12&        -155.27&        -155.14&        -155.07&        -154.99&        -154.99&        -155.74&        -155.63&        -155.55&        -155.52&        -155.50&       -82.05&       -69.71&       -47.87&       -96.52&       -85.21&      -297.16&      -304.04&      -301.16&      -332.16&      -319.40 \\
C3H5+ - 631g  &        -116.15&        -116.55&        -116.38&        -116.38&        -116.38&        -116.29&        -116.43&        -116.32&        -116.23&        -116.23&        -116.23&        -116.78&        -116.68&        -116.62&        -116.61&        -116.60&       -74.35&       -37.71&       -95.66&       -96.86&       -39.04&      -218.60&      -226.40&      -243.72&      -239.31&      -237.64 \\
NH3BH3 - 631g &         -82.58&         -82.85&         -82.57&         -82.57&         -82.57&         -82.57&         -82.80&         -82.48&         -82.48&         -82.48&         -82.48&         -83.06&         -82.83&         -82.83&         -82.83&         -82.83&       -34.49&       -53.46&       -53.46&       -57.83&       -57.84&      -164.45&      -219.89&      -219.89&      -221.75&      -221.75 \\
(HF)2 - 631g  &        -199.98&        -200.23&        -199.88&        -199.88&        -199.88&        -199.88&        -200.24&        -199.85&        -199.85&        -199.83&        -199.82&        -200.62&        -200.36&        -200.36&        -200.36&        -200.36&         6.05&       -16.08&       -18.17&       -31.04&       -33.31&      -237.81&      -318.55&      -320.48&      -332.07&      -334.13 \\
NaCl - 631g   &        -621.39&        -621.19&        -621.03&        -621.03&        -621.02&        -621.02&        -621.45&        -621.30&        -621.30&        -621.29&        -621.29&        -622.21&        -622.12&        -622.12&        -622.11&        -622.11&       163.16&       169.24&       169.24&       170.95&       170.95&      -481.85&      -516.39&      -516.39&      -515.82&      -515.82 \\
C3H6O - 631g  &        -191.87&        -192.43&        -192.25&        -192.24&        -192.09&        -192.09&        -192.31&        -192.16&        -192.14&        -192.08&        -191.99&        -192.86&        -192.72&        -192.70&        -192.64&        -192.60&       -77.38&       -55.37&       -59.61&        -9.20&       -64.32&      -344.09&      -354.80&      -347.72&      -350.50&      -381.32 
    \end{tabular}
    }
    \caption{Collection of tests for GGA compared to TDDFT for 6-31G with CCSD-eom as reference with CCSD(T) for the ground state across different small to medium sized molecules}
    \label{tab:GGAVsTDDFTExtensiveTable631G}
\end{sidewaystable}

\begin{figure}[!ht]
    \centering
    \begin{subfigure}
        \centering
        \includegraphics[width=1\linewidth]{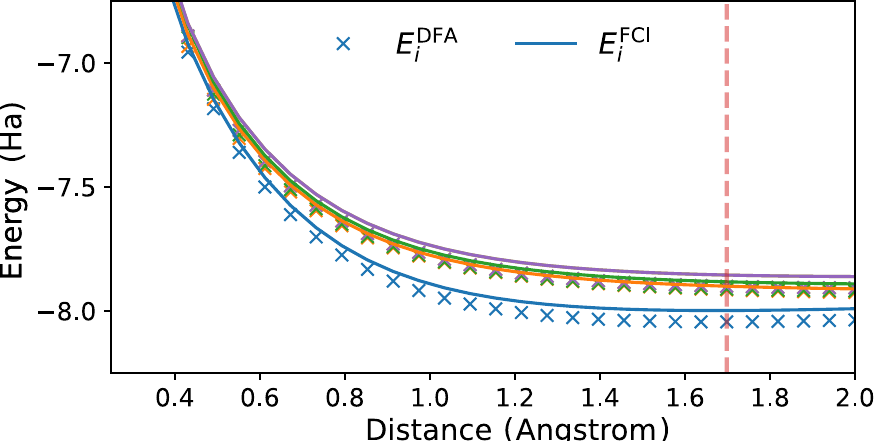}
    \end{subfigure}
    
    \begin{subfigure}
        \centering
        \includegraphics[width=1\linewidth]{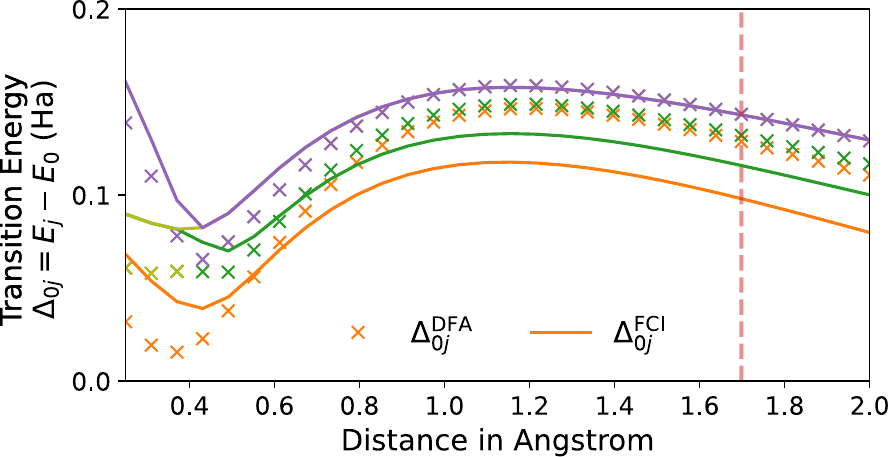}
    \end{subfigure}
    \caption{LiH-dissociation curve in 631g using the GGA-DFA with the energies in the top and transition energies in the bottom panel.}
    \label{fig:Appendix:LithiumHydrate631gGGA}
\end{figure}

\begin{figure}[!ht]
    \centering
    \begin{subfigure}
        \centering
        \includegraphics[width=1\linewidth]{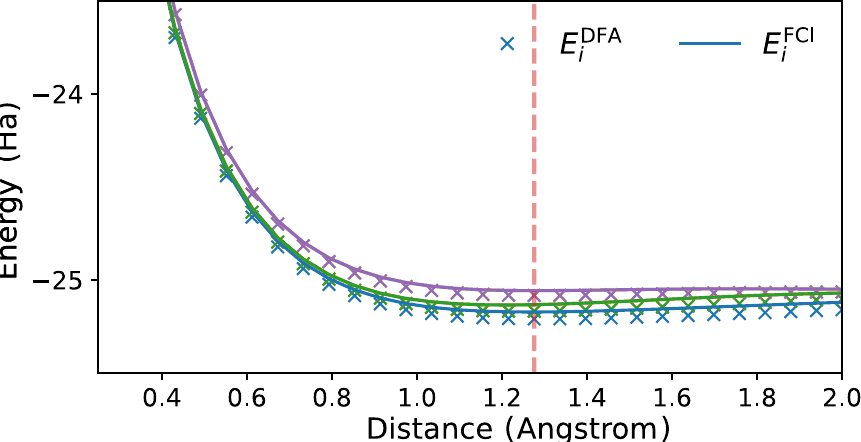}
    \end{subfigure}
    
    \begin{subfigure}
        \centering
        \includegraphics[width=1\linewidth]{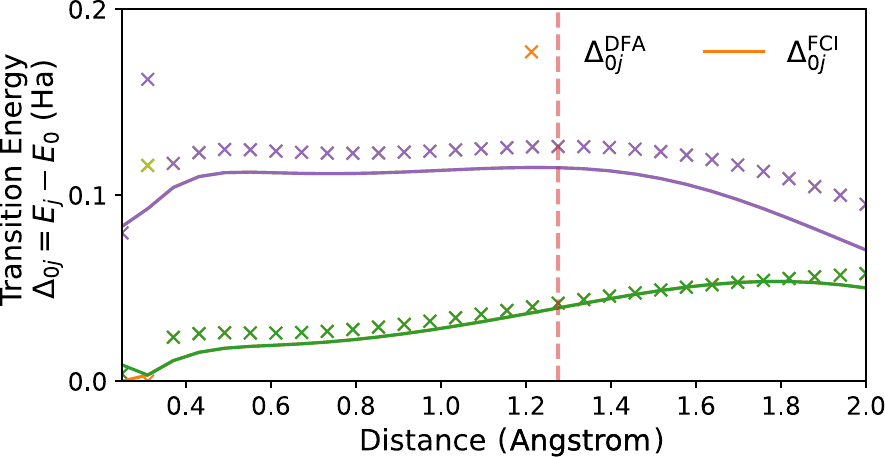}
    \end{subfigure}
    \caption{BH-dissociation curve in 631g using the GGA-DFA with the energies in the top and transition energies in the bottom panel.}
    \label{fig:Appendix:BoriumHydrate631gGGA}
\end{figure}

\begin{figure}[!ht]
    \centering
    \begin{subfigure}
        \centering
        \includegraphics[width=1\linewidth]{Figures/GGA/631g/Methane_GGA_631g_DissociationCurveEnergy.pdf}
    \end{subfigure}
    
    \begin{subfigure}
        \centering
        \includegraphics[width=1\linewidth]{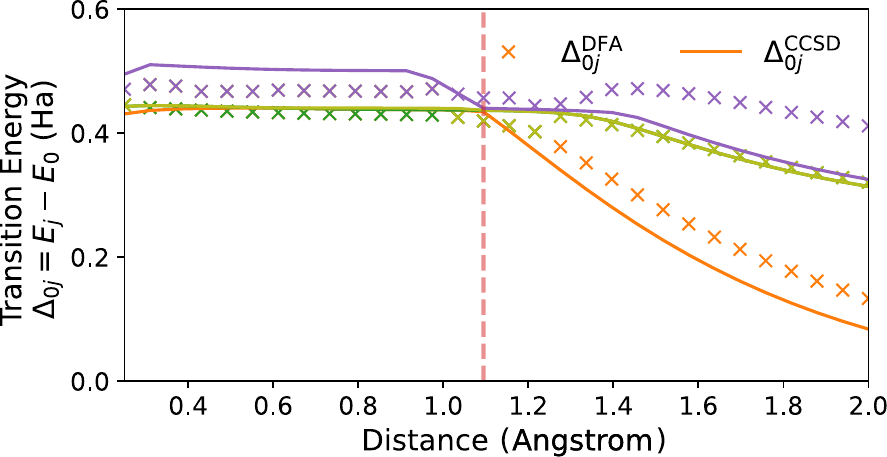}
    \end{subfigure}
    \caption{CH$_4$-dissociation curve in 631g using the GGA-DFA with the energies in the top and transition energies in the bottom panel.}
    \label{fig:Appendix:Methane631gGGA}
\end{figure}

\begin{figure}[!ht]
    \centering
    \begin{subfigure}
        \centering
        \includegraphics[width=1\linewidth]{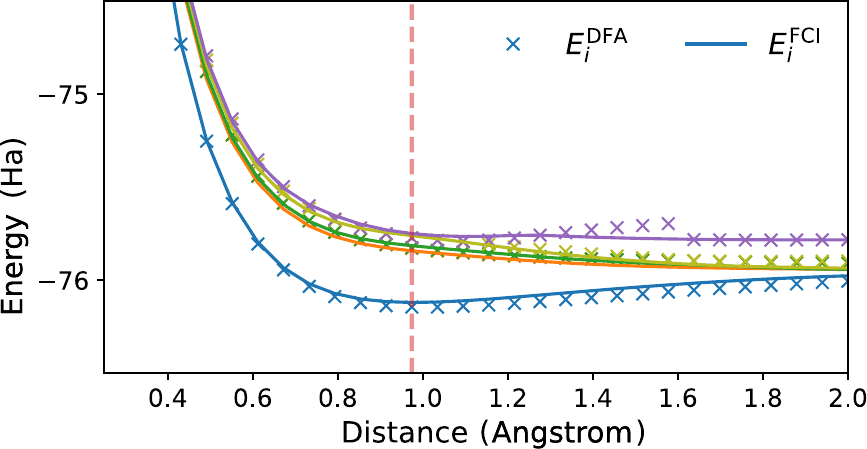}
    \end{subfigure}
    
    \begin{subfigure}
        \centering
        \includegraphics[width=1\linewidth]{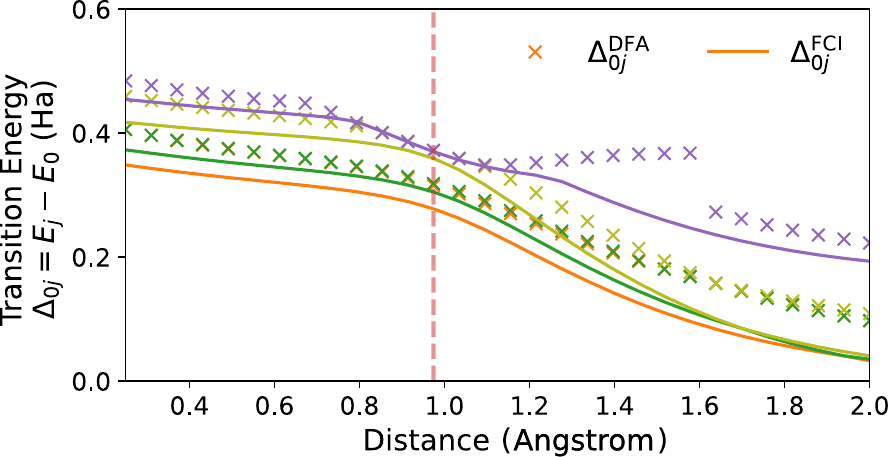}
    \end{subfigure}
    \caption{H$_2$O-dissociation curve in 631g using the GGA-DFA with the energies in the top and transition energies in the bottom panel.}
    \label{fig:Appendix:Water631gGGA}
\end{figure}

\begin{figure}[!ht]
    \centering
    \begin{subfigure}
        \centering
        \includegraphics[width=1\linewidth]{Figures/GGA/Ccpvdz/HydrogenDimer_GGA_Ccpvdz_DissociationCurveEnergy.pdf}
    \end{subfigure}
    
    \begin{subfigure}
        \centering
        \includegraphics[width=1\linewidth]{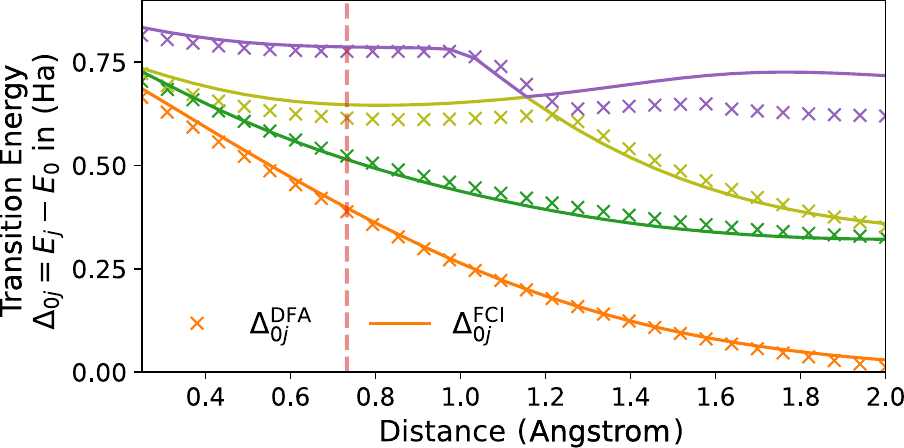}
    \end{subfigure}
    \caption{H$_2$-dissociation curve in cc-pVDZ using the GGA-DFA with the energies in the top and transition energies in the bottom panel.}
    \label{fig:Appendix:HydrogenDimerCcpvdzGGA}
\end{figure}

\newpage

\subsection{SI: LDA with the Reduced Noise Model}\label{subsec:AppendixLDAReducedNoise}

\begin{figure}[!ht]
    \centering
    \begin{subfigure}
        \centering
        \includegraphics[width=.7\linewidth]{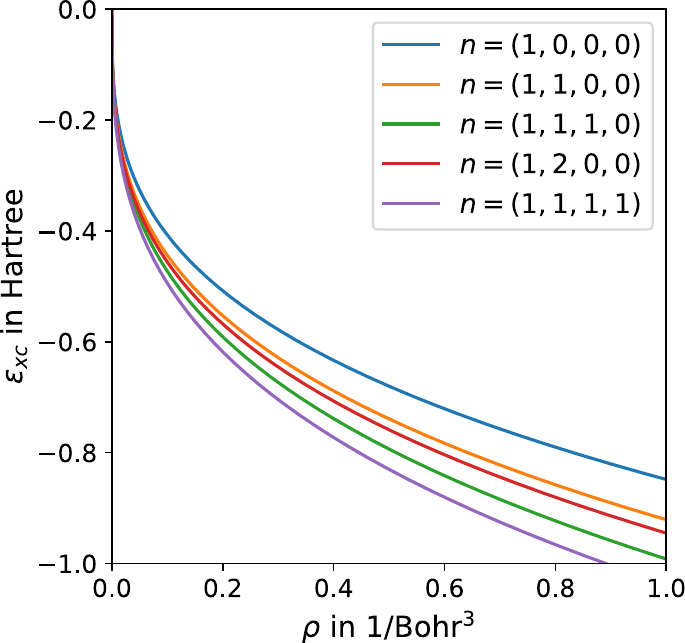}
    \end{subfigure}
    \caption{The fitted XC-energy-density of the LDA from QPU-training data from the reduced noise model with the numbers in brackets specifying the contributions of the ground-state, triplet-excitations and double excitations in this order.}
    \label{fig:Appendix:XCEnergyDensity_LDA_reducedNoise}
\end{figure}

The ensemble-DFA-approach with quantum computing generated data was subsequently tested for noisy quantum hardware. Two noise models were used, one with 10\% reduced values and one with more realistic values based on currently available IQM hardware \cite{Abdurakhimov2024} and the specific noise values are collected in Tab.~\ref{tab:Appendix:NoiseValues}. This noise impacts not only the quality of the energy estimation, but also the quality of the 1RDM that is needed for calculating the electron density and its gradient. In order to avoid any unphysical results there, mean-field 1RDMs were used instead. This is valid for our molecules as they are small and not too correlated, however, ideally, this would be swapped for real, measured 1RDMs in the future. As it stands currently, this does however increase the robustness of our approach w.r.t.~noise. As opposed to the noiseless LDA result, no additional correction was made to the functional approximation after the fit in order to preserve any of the improvements over the training data. The resulting exchange-correlation energy can be seen in Fig.~\ref{fig:Appendix:XCEnergyDensity_LDA_reducedNoise}, a result that looks quite similar to the noiseless LDA case and the values are collected in Tab.~\ref{tab:ReducedNoiseLDAFitParameters}. 

\begin{table}[htbp]
    \centering
    \begin{tabular}{c|c|c}
        Error Type 			& $1.$ Severity 	& $0.1$ Severity \\
        \hline
        Single Qubit Gate Error 	& $0.1 \%$		& $0.01 \%$ \\
        Two Qubit Gate Error 		& $0.56 \%$		& $0.056 \%$ \\
        Single Qubit Gate Time 		& 20ns	 		& 2ns \\
        Two Qubit Gate Time 		& 40ns 			& 4ns \\
        Qubit Relaxation Time 		& 38.57$\mu$s 		& 385.7$\mu$s \\
        Qubit Dephasing Time 		& 8.9$\mu$s 		& 89$\mu$s \\
    \end{tabular}
    \caption{The different noise sources and their respective values used are collected here in this table informed by currently available IQM-hardware-values \cite{Abdurakhimov2024}. The single qubit gate in question is a rotation gate while the two qubit gate is a control-Z-gate.}
    \label{tab:Appendix:NoiseValues}
\end{table}

\begin{table}[ht]
    \centering
    \scalebox{.7}{\begin{tabular}{c|c|c|c|c|c|c|c|c}
          & & $C_x$     & $a_0$     & $\alpha_1$        & $\beta_1$     & $\beta_2$     & $\beta_3$       & $\beta_4$     \\ \hline
          \makecell{literature \\ values} &  & 0.7386 & 0.0311 & 0.2137 & 7.5957 & 3.5876 & 1.6382 & 0.4929  \\ \hline
          
         \makecell{no \\ correc- \\ tion} & \makecell{$w=$\\$\left(1,0,0,0\right)$}  
    &    0.78259    &    0.03139    &    0.02392    &    7.23635    &    3.41657    &    1.58392    &    0.48624 \\
        & \makecell{$w=$\\$\left(\frac{1}{2},\frac{1}{2},0,0\right)$}    
    &    0.84719    &    0.03125    &    0.02525    &    6.16222    &    2.63141    &    1.25274    &    0.43201 \\
        & \makecell{$w=$\\$\left(\frac{1}{3},\frac{1}{3},\frac{1}{3},0\right)$}
    &    0.92930    &    0.03149    &    0.02332    &    7.81697    &    3.77319    &    1.71339    &    0.50457 \\
        & \makecell{$w=$\\$\left(\frac{1}{4},\frac{1}{4},\frac{1}{4},\frac{1}{4}\right)$} 
    &    0.97498    &    0.03167    &    0.02332    &    7.73850    &    3.75476    &    1.71192    &    0.50507 
    \end{tabular}}
    \caption{Fitted values for the BLUs-LDA-Functional using the Data from the reduced noise model are collected here.}
    \label{tab:ReducedNoiseLDAFitParameters}
\end{table}

\begin{figure}[!ht]
    \centering
    \begin{subfigure}
        \centering
        \includegraphics[width=1\linewidth]{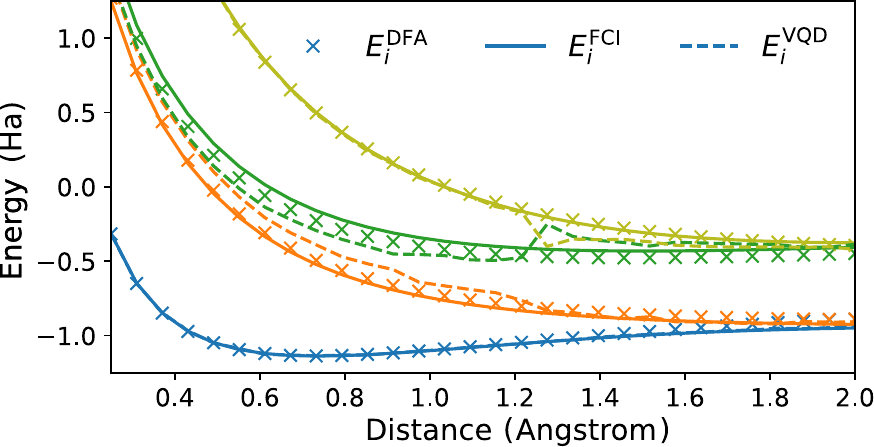}
    \end{subfigure}
    
    \begin{subfigure}
        \centering
        \includegraphics[width=1\linewidth]{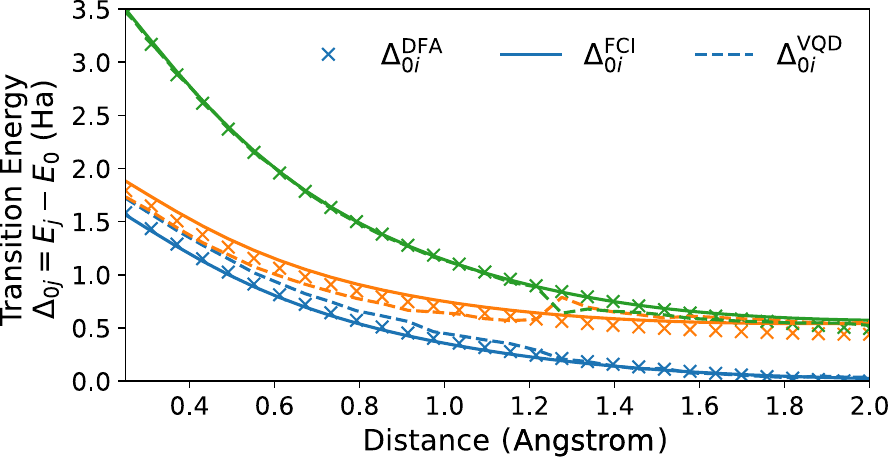}
    \end{subfigure}
    \caption{H$_2$-dissociation curve in Sto3g using the LDA-DFA using data from the reduced noise model with the energies in the top and transition energies in the bottom panel.}
    \label{fig:Appendix:HydrogenDimerSto3gLDA_reducedNoise}
\end{figure}

When using the so found functional approximation on the example of H$_2$ in a minimal basis set (Fig.~\ref{fig:Appendix:HydrogenDimerSto3gLDA_reducedNoise}), we find that, curiously enough, the overall result has advantages over VQD with the same noise model as the training data. Particularly for the first and second excited energies at modest distances up to 1.2 Angstrom, this is clear. In part, this is surely caused by us not using the VQD itself for calculating the 1RDM. Additionally, since the main changes are for the triplet and singlet excitation, the singlet-triplet correction (Sec.~\ref{subsubsec:Correction:Singlet-TripletSplitting}) is a likely cause of this improvement. For the generalization to more molecules, we want to highlight the case of H$_2$ in cc-pVDZ, a undertaking that using VQD directly with Jordan-Wigner would take 10 qubits and thus incur considerably larger errors, can be found fairly well with the here found DFA (Fig.~\ref{fig:Appendix:HydrogenDimerCcpvdzLDA_reducedNoise}). Overall, when comparing to the noiseless calculations from Sec.~\ref{subsec:ResultsLDA}, the results are slightly worse due to the slightly erroneous training data.

\begin{figure}[!ht]
    \centering
    \begin{subfigure}
        \centering
        \includegraphics[width=1\linewidth]{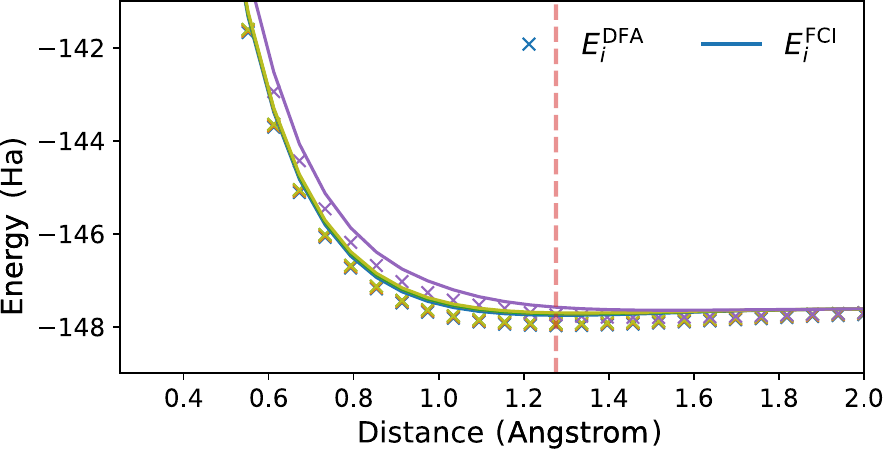}
    \end{subfigure}
    
    \begin{subfigure}
        \centering
        \includegraphics[width=1\linewidth]{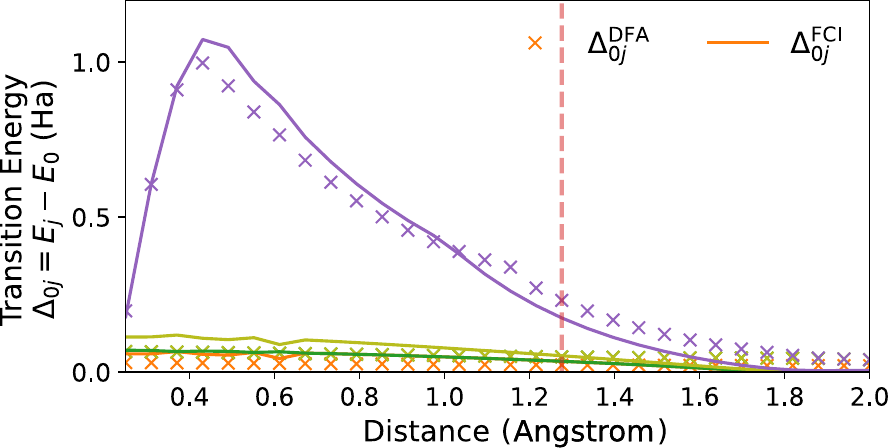}
    \end{subfigure}
    \caption{O$_2$-dissociation curve in Sto3g using the LDA-DFA using data from the reduced noise model with the energies in the top and transition energies in the bottom panel.}
    \label{fig:Appendix:OxygenDimerSto3gLDA_reducedNoise}
\end{figure}

Beyond those dissociation curves, the same gauntlet of tests has been applied to this LDA, i.e., the test across molecules in Sto3g and 631g (Tabs.~\ref{tab:LDAVsTDDFTExtensiveTableSto3g_reducedNoise} and \ref{tab:LDAVsTDDFTExtensiveTable631G_reducedNoise}). The important accuracy results are again distilled into the comparison  Tabs.~\ref{tab:GGAVsTDDFTTableSto3g_Median_appendix} and \ref{tab:GGAVsTDDFTTable631G}. Other dissociation curves for different molecules are collected between Figs.~\ref{fig:Appendix:OxygenDimerSto3gLDA_reducedNoise} and \ref{fig:Appendix:Water631gLDA_reducedNoise}, overall showing fairly good agreement, which is overall slightly worse compared to the noiselessly trained LDA-DFA, as is expected. Those differences are probably most notable for the third and fourth excited state of the BH-dissocation curve (Fig.~\ref{fig:Appendix:BoriumHydrate631gLDA_reducedNoise}).

\begin{sidewaystable}
    \centering
    \scalebox{.5}{
    \begin{tabular}{c|c|c|c|c|c|c|c|c|c|c|c|c|c|c|c|c|c|c|c|c|c|c|c|c|c|c}
    Molecule&        $E_{{HF}}$&   $E_0$BLUeS&   $E_1$BLUeS&   $E_2$BLUeS&   $E_3$BLUeS&   $E_4$BLUeS&     $E_0$FCI&     $E_1$FCI&     $E_2$FCI&     $E_3$FCI&     $E_4$FCI&     $E_0$tddft&     $E_1$tddft&     $E_2$tddft&     $E_3$tddft&     $E_4$tddft&BLUeS$E_0$err&BLUeS$E_1$err&BLUeS$E_2$err&BLUeS$E_3$err&BLUeS$E_4$err&tddft$E_0$err&tddft$E_1$err& tddft$E_2$err& tddft$E_3$err& tddft$E_4$err \\ \hline
H2 - Sto3g    &          -1.12&          -1.14&          -0.50&          -0.23&           0.48&           0.00&          -1.14&          -0.53&          -0.17&           0.48&           0.00&          -1.15&          -0.54&          -0.21&           0.00&           0.00&         0.64&        17.34&       -41.81&        -1.85&         0.00&        -9.28&        -6.80&       -28.80&      -303.18&         0.00 \\
HeH+ - Sto3g  &          -2.85&          -2.87&          -2.08&          -2.04&          -0.62&           0.00&          -2.86&          -2.17&          -2.00&          -0.67&           0.00&          -2.89&          -2.26&          -2.00&           0.00&           0.00&        -3.16&        56.68&       -28.05&        33.57&         0.00&       -16.09&       -51.06&        -3.17&       419.74&         0.00 \\
CH2 singlet - Sto3g&         -38.37&         -38.45&         -38.42&         -38.36&         -38.18&         -38.16&         -38.46&         -38.43&         -38.35&         -38.22&         -38.19&         -38.55&         -38.50&         -38.34&         -38.30&         -38.12&         7.55&         9.95&        -2.69&        20.54&        13.91&       -52.54&       -43.20&         7.56&       -50.02&        42.55 \\
OH - Sto3g    &         -74.06&         -74.25&         -73.86&         -73.86&         -73.84&         -73.84&         -74.08&         -73.74&         -73.74&         -73.68&         -73.68&         -74.30&         -74.01&         -74.01&         -73.93&         -73.93&      -102.80&       -70.76&       -70.76&      -101.90&      -101.90&      -139.49&      -166.14&      -166.14&      -160.52&      -160.52 \\
F2 - Sto3g    &        -195.97&        -196.36&        -196.21&        -196.21&        -196.17&        -196.17&        -196.05&        -195.89&        -195.89&        -195.85&        -195.85&        -196.49&        -196.38&        -196.38&        -196.31&        -196.31&      -193.45&      -202.70&      -202.70&      -203.33&      -203.33&      -274.24&      -306.84&      -306.84&      -288.02&      -288.02 \\
HF - Sto3g    &         -98.57&         -98.76&         -98.25&         -98.25&         -98.25&         -98.25&         -98.60&         -98.16&         -98.16&         -98.12&         -98.12&         -98.82&         -98.44&         -98.44&         -98.38&         -98.38&      -102.07&       -53.80&       -53.80&       -81.70&       -81.70&      -139.89&      -173.63&      -173.63&      -162.09&      -162.09 \\
H2S - Sto3g   &        -394.31&        -394.83&        -394.50&        -394.50&        -394.44&        -394.42&        -394.35&        -394.04&        -394.01&        -393.98&        -393.93&        -394.76&        -394.48&        -394.44&        -394.42&        -394.37&      -297.41&      -286.55&      -304.53&      -285.79&      -303.83&      -251.86&      -274.19&      -268.83&      -278.47&      -272.70 \\
HCl - Sto3g   &        -455.13&        -455.65&        -455.21&        -455.21&        -455.21&        -455.21&        -455.15&        -454.76&        -454.76&        -454.73&        -454.73&        -455.55&        -455.21&        -455.21&        -455.17&        -455.17&      -309.08&      -278.94&      -278.94&      -297.73&      -297.73&      -250.46&      -277.92&      -277.92&      -270.02&      -270.02 \\
LiH - Sto3g   &          -7.86&          -7.87&          -7.71&          -7.71&          -7.69&          -7.69&          -7.88&          -7.77&          -7.75&          -7.72&          -7.72&          -7.92&          -7.82&          -7.79&          -7.77&          -7.77&         8.18&        33.89&        23.06&        13.70&        13.70&       -24.02&       -31.43&       -25.23&       -34.35&       -34.35 \\
BH3 - Sto3g   &         -26.07&         -26.14&         -25.89&         -25.89&         -25.89&         -25.89&         -26.12&         -25.87&         -25.87&         -25.85&         -25.85&         -26.22&         -26.00&         -26.00&         -25.97&         -25.97&        -8.90&       -14.49&       -14.50&       -25.48&       -25.48&       -63.17&       -85.58&       -85.59&       -73.58&       -73.58 \\
H2O - Sto3g   &         -74.96&         -75.15&         -74.69&         -74.68&         -74.61&         -74.61&         -75.01&         -74.61&         -74.55&         -74.51&         -74.51&         -75.23&         -74.88&         -74.81&         -74.79&         -74.77&       -89.21&       -48.78&       -79.34&       -61.10&       -62.31&      -133.65&      -167.12&      -159.18&      -178.18&      -164.16 \\
BeH2 - Sto3g  &         -15.56&         -15.57&         -15.33&         -15.33&         -15.33&         -15.33&         -15.59&         -15.33&         -15.33&         -15.33&         -15.33&         -15.65&         -15.42&         -15.42&         -15.41&         -15.41&        12.82&         0.22&         0.22&        -2.15&        -2.15&       -35.58&       -54.98&       -54.98&       -52.75&       -52.75 \\
CH3+ - Sto3g  &         -38.77&         -38.84&         -38.63&         -38.63&         -38.63&         -38.63&         -38.83&         -38.62&         -38.62&         -38.58&         -38.58&         -38.94&         -38.76&         -38.76&         -38.70&         -38.70&        -6.57&        -3.19&        -3.19&       -25.67&       -25.68&       -67.17&       -84.13&       -84.13&       -74.51&       -74.51 \\
N2 - Sto3g    &        -107.50&        -107.76&        -107.47&        -107.47&        -107.42&        -107.42&        -107.65&        -107.35&        -107.35&        -107.34&        -107.30&        -107.93&        -107.67&        -107.67&        -107.62&        -107.59&       -67.89&       -71.89&       -71.89&       -50.29&       -72.86&      -171.96&      -195.58&      -195.58&      -177.47&      -180.05 \\
CO - Sto3g    &        -111.22&        -111.49&        -111.23&        -111.23&        -111.16&        -111.16&        -111.36&        -111.13&        -111.13&        -111.03&        -111.03&        -111.65&        -111.43&        -111.43&        -111.33&        -111.33&       -81.44&       -64.30&       -64.30&       -76.70&       -76.70&      -177.77&      -192.02&      -192.02&      -185.96&      -185.96 \\
BF - Sto3g    &        -122.36&        -122.60&        -122.43&        -122.43&        -122.31&        -122.31&        -122.44&        -122.32&        -122.32&        -122.17&        -122.17&        -122.73&        -122.62&        -122.62&        -122.48&        -122.48&       -97.53&       -70.95&       -70.95&       -84.27&       -84.27&      -182.16&      -193.71&      -193.71&      -193.83&      -193.83 \\
CN- - Sto3g   &         -90.94&         -91.22&         -90.95&         -90.95&         -90.90&         -90.90&         -91.08&         -90.81&         -90.81&         -90.79&         -90.75&         -91.36&         -91.12&         -91.12&         -91.08&         -91.05&       -88.46&       -88.10&       -88.10&       -71.22&       -93.54&      -176.76&      -196.42&      -196.42&      -183.13&      -185.75 \\
CH4 - Sto3g   &         -39.73&         -39.89&         -39.19&         -39.19&         -39.19&         -39.19&         -39.81&         -39.20&         -39.14&         -39.14&         -39.14&         -39.97&         -39.36&         -39.32&         -39.32&         -39.32&       -52.76&         5.12&       -30.64&       -30.64&       -30.64&      -101.08&      -100.92&      -110.78&      -110.78&      -110.78 \\
NaH - Sto3g   &        -160.30&        -160.56&        -160.25&        -160.25&        -160.06&        -160.06&        -160.36&        -160.14&        -160.08&        -159.87&        -159.87&        -160.61&        -160.46&        -160.36&        -160.21&        -160.21&      -126.54&       -66.85&      -102.92&      -119.37&      -119.37&      -159.36&      -201.14&      -173.96&      -209.00&      -209.00 \\
LiF - Sto3g   &        -105.36&        -105.61&        -105.38&        -105.38&        -105.38&        -105.38&        -105.43&        -105.32&        -105.32&        -105.32&        -105.32&        -105.71&        -105.61&        -105.61&        -105.61&        -105.60&      -107.99&       -38.36&       -38.36&       -39.75&       -39.75&      -174.04&      -182.56&      -178.53&      -179.92&      -177.96 \\
HOCl - Sto3g  &        -528.93&        -529.63&        -529.47&        -529.45&        -529.36&        -529.33&        -529.00&        -528.85&        -528.80&        -528.77&        -528.72&        -529.60&        -529.49&        -529.43&        -529.41&        -529.36&      -395.65&      -392.74&      -406.79&      -370.93&      -381.04&      -377.63&      -406.15&      -399.09&      -404.23&      -398.09 \\
PH3 - Sto3g   &        -338.63&        -339.12&        -338.75&        -338.75&        -338.69&        -338.69&        -338.70&        -338.34&        -338.34&        -338.27&        -338.25&        -339.08&        -338.75&        -338.75&        -338.67&        -338.67&      -263.17&      -259.24&      -259.25&      -259.64&      -272.04&      -240.35&      -261.77&      -261.77&      -248.98&      -261.38 \\
NH3 - Sto3g   &         -55.45&         -55.63&         -55.11&         -55.09&         -55.09&         -55.09&         -55.52&         -55.04&         -55.00&         -55.00&         -54.99&         -55.71&         -55.31&         -55.26&         -55.25&         -55.25&       -70.68&       -44.92&       -56.50&       -53.32&       -61.68&      -118.48&      -170.98&      -163.09&      -156.89&      -165.09 \\
(HF)2 - Sto3g &        -197.15&        -197.54&        -197.10&        -197.10&        -197.10&        -197.10&        -197.20&        -196.76&        -196.76&        -196.74&        -196.74&        -197.66&        -197.34&        -197.34&        -197.33&        -197.33&      -212.66&      -212.25&      -213.61&      -225.75&      -225.79&      -286.02&      -363.13&      -364.43&      -372.88&      -372.86 \\
H2O2 - Sto3g  &        -148.76&        -149.15&        -148.92&        -148.88&        -148.87&        -148.82&        -148.87&        -148.64&        -148.60&        -148.59&        -148.55&        -149.29&        -149.11&        -149.06&        -149.05&        -148.99&      -175.18&      -173.74&      -180.65&      -174.69&      -168.79&      -263.08&      -292.75&      -289.68&      -283.39&      -278.41 \\
MgH2 - Sto3g  &        -198.20&        -198.51&        -198.22&        -198.14&        -198.14&        -198.14&        -198.26&        -197.98&        -197.90&        -197.86&        -197.86&        -198.55&        -198.29&        -198.23&        -198.20&        -198.20&      -158.68&      -153.85&      -149.54&      -172.94&      -172.94&      -183.96&      -197.21&      -208.08&      -212.77&      -212.77 \\
HCN - Sto3g   &         -91.68&         -91.94&         -91.62&         -91.62&         -91.62&         -91.62&         -91.84&         -91.57&         -91.51&         -91.51&         -91.50&         -92.10&         -91.84&         -91.80&         -91.80&         -91.80&       -62.30&       -28.24&       -67.66&       -67.66&       -71.37&      -159.15&      -166.41&      -185.14&      -185.14&      -185.74 \\
HNC - Sto3g   &         -91.64&         -91.90&         -91.61&         -91.61&         -91.52&         -91.52&         -91.79&         -91.55&         -91.55&         -91.48&         -91.43&         -92.05&         -91.83&         -91.83&         -91.76&         -91.73&       -69.18&       -41.11&       -41.11&       -22.94&       -52.60&      -164.27&      -179.35&      -179.35&      -175.36&      -185.68 \\
LiOH - Sto3g  &         -81.76&         -81.99&         -81.79&         -81.79&         -81.79&         -81.79&         -81.85&         -81.74&         -81.74&         -81.74&         -81.74&         -82.10&         -82.01&         -82.01&         -82.00&         -82.00&       -88.19&       -31.25&       -31.25&       -32.91&       -32.91&      -157.45&      -167.58&      -167.58&      -162.86&      -162.86 \\
H2CO - Sto3g  &        -112.35&        -112.69&        -112.51&        -112.51&        -112.39&        -112.32&        -112.50&        -112.36&        -112.35&        -112.27&        -112.18&        -112.83&        -112.72&        -112.68&        -112.60&        -112.55&      -117.09&       -91.65&      -100.90&       -71.42&       -94.06&      -207.40&      -226.00&      -210.54&      -208.56&      -234.62 \\
AlH3 - Sto3g  &        -240.71&        -241.07&        -240.80&        -240.80&        -240.80&        -240.80&        -240.77&        -240.47&        -240.47&        -240.47&        -240.47&        -241.09&        -240.84&        -240.84&        -240.82&        -240.82&      -187.18&      -206.18&      -206.18&      -206.32&      -206.33&      -201.18&      -229.60&      -229.60&      -219.07&      -219.07 \\
SiH4 - Sto3g  &        -287.91&        -288.34&        -287.85&        -287.85&        -287.85&        -287.82&        -287.98&        -287.52&        -287.51&        -287.51&        -287.51&        -288.34&        -287.88&        -287.88&        -287.88&        -287.88&      -226.48&      -207.28&      -212.03&      -212.03&      -192.50&      -224.08&      -226.46&      -229.50&      -229.50&      -229.50 \\
SiO - Sto3g   &        -359.40&        -360.01&        -359.81&        -359.81&        -359.77&        -359.77&        -359.55&        -359.36&        -359.36&        -359.36&        -359.33&        -360.06&        -359.88&        -359.88&        -359.88&        -359.85&      -292.09&      -279.88&      -282.94&      -259.24&      -274.23&      -318.80&      -324.81&      -327.13&      -327.13&      -326.30 \\
C2H2 - Sto3g  &         -75.85&         -76.11&         -75.80&         -75.80&         -75.80&         -75.80&         -76.02&         -75.78&         -75.71&         -75.71&         -75.67&         -76.25&         -76.02&         -75.98&         -75.98&         -75.93&       -51.79&       -15.24&       -61.50&       -61.50&       -86.40&      -142.16&      -152.88&      -174.13&      -174.13&      -163.81 \\
(H2O)2 - Sto3g&        -149.94&        -150.34&        -149.93&        -149.93&        -149.92&        -149.92&        -150.04&        -149.65&        -149.62&        -149.60&        -149.57&        -150.48&        -150.20&        -150.20&        -150.15&        -150.11&      -186.64&      -173.13&      -191.24&      -200.99&      -219.98&      -273.32&      -343.53&      -359.61&      -344.46&      -341.30 \\
BeF2 - Sto3g  &        -210.64&        -211.10&        -210.76&        -210.76&        -210.76&        -210.76&        -210.74&        -210.43&        -210.43&        -210.43&        -210.43&        -211.27&        -210.99&        -210.99&        -210.99&        -210.98&      -224.50&      -207.61&      -207.61&      -212.78&      -212.78&      -331.68&      -347.26&      -347.26&      -351.35&      -344.70 \\
CO2 - Sto3g   &        -185.06&        -185.60&        -185.29&        -185.29&        -185.29&        -185.29&        -185.28&        -185.01&        -184.99&        -184.99&        -184.98&        -185.80&        -185.54&        -185.52&        -185.52&        -185.49&      -201.39&      -177.03&      -189.03&      -189.03&      -196.01&      -327.69&      -337.42&      -337.37&      -337.37&      -325.24 \\
C2H4 - Sto3g  &         -77.07&         -77.37&         -77.13&         -76.98&         -76.95&         -76.89&         -77.23&         -77.05&         -76.82&         -76.81&         -76.80&         -77.51&         -77.33&         -77.17&         -77.15&         -77.13&       -82.79&       -50.43&      -104.08&       -88.50&       -60.14&      -171.35&      -177.92&      -221.83&      -210.09&      -205.56 \\
NaCl - Sto3g  &        -614.52&        -615.26&        -614.88&        -614.88&        -614.88&        -614.88&        -614.57&        -614.22&        -614.22&        -614.22&        -614.22&        -615.19&        -615.00&        -615.00&        -615.00&        -615.00&      -431.93&      -415.85&      -415.85&      -417.18&      -417.18&      -390.34&      -490.39&      -490.39&      -488.58&      -488.58
    \end{tabular}
    }
    \caption{Collection of tests for the LDA with the reduced noise model against TDDFT for STO-3G with FCI as reference results across different molecules.}
    \label{tab:LDAVsTDDFTExtensiveTableSto3g_reducedNoise}
\end{sidewaystable}

\begin{sidewaystable}
    \centering
    \scalebox{.5}{
    \begin{tabular}{c|c|c|c|c|c|c|c|c|c|c|c|c|c|c|c|c|c|c|c|c|c|c|c|c|c|c}
    Molecule&        $E_{{HF}}$&   $E_0$BLUeS&   $E_1$BLUeS&   $E_2$BLUeS&   $E_3$BLUeS&   $E_4$BLUeS&     $E_0$FCI&     $E_1$FCI&     $E_2$FCI&     $E_3$FCI&     $E_4$FCI&     $E_0$tddft&     $E_1$tddft&     $E_2$tddft&     $E_3$tddft&     $E_4$tddft&BLUeS$E_0$err&BLUeS$E_1$err&BLUeS$E_2$err&BLUeS$E_3$err&BLUeS$E_4$err&tddft$E_0$err&tddft$E_1$err& tddft$E_2$err& tddft$E_3$err& tddft$E_4$err \\ \hline
H2 - 631g     &          -1.13&          -1.15&          -0.74&          -0.62&          -0.29&          -0.17&          -1.15&          -0.76&          -0.59&          -0.29&          -0.10&          -1.16&          -0.77&          -0.62&          -0.30&          -0.12&         3.47&         8.99&       -21.16&        -1.23&       -38.43&        -6.42&        -9.15&       -20.93&        -3.76&        -9.01 \\
HeH+ - 631g   &          -2.90&          -2.92&          -2.16&          -2.12&          -1.43&          -1.43&          -2.93&          -2.26&          -2.11&          -1.43&          -1.40&          -2.95&          -2.34&          -2.12&          -1.54&          -1.47&         2.27&        62.11&        -8.60&         0.58&       -18.27&       -13.34&       -47.36&        -6.66&       -68.05&       -43.81 \\
LiH - 631g    &          -7.98&          -7.99&          -7.85&          -7.85&          -7.83&          -7.83&          -8.00&          -7.89&          -7.88&          -7.85&          -7.85&          -8.04&          -7.95&          -7.92&          -7.91&          -7.91&         8.07&        29.68&        18.86&        11.50&        11.50&       -25.71&       -33.76&       -26.49&       -33.93&       -33.93 \\
BeH2 - 631g   &         -15.76&         -15.77&         -15.57&         -15.57&         -15.57&         -15.57&         -15.80&         -15.57&         -15.57&         -15.57&         -15.57&         -15.85&         -15.65&         -15.65&         -15.64&         -15.64&        17.04&         4.39&         4.39&         0.46&         0.46&       -33.47&       -49.43&       -49.43&       -43.65&       -43.65 \\
H2O - 631g    &         -75.98&         -76.23&         -75.89&         -75.89&         -75.83&         -75.83&         -76.12&         -75.84&         -75.81&         -75.76&         -75.75&         -76.30&         -76.05&         -76.02&         -75.99&         -75.96&       -72.33&       -35.41&       -52.39&       -44.73&       -51.45&      -112.17&      -132.10&      -131.83&      -145.43&      -135.67 \\
NH3 - 631g    &         -56.16&         -56.38&         -56.07&         -56.07&         -56.02&         -56.02&         -56.29&         -56.03&         -56.00&         -55.94&         -55.94&         -56.45&         -56.23&         -56.21&         -56.15&         -56.14&       -55.13&       -27.03&       -40.91&       -49.06&       -49.10&      -100.86&      -125.37&      -126.03&      -125.53&      -125.53 \\
OH - 631g     &         -75.31&         -75.55&         -75.34&         -75.34&         -75.34&         -75.34&         -75.44&         -75.26&         -75.26&         -75.24&         -75.24&         -75.62&         -75.47&         -75.47&         -75.44&         -75.44&       -70.72&       -48.51&       -48.51&       -63.47&       -63.47&      -110.05&      -129.46&      -129.46&      -128.09&      -128.09 \\
HF - 631g     &         -99.98&        -100.25&         -99.83&         -99.83&         -99.83&         -99.83&        -100.11&         -99.74&         -99.74&         -99.72&         -99.72&        -100.30&         -99.98&         -99.98&         -99.95&         -99.95&       -86.97&       -53.07&       -53.07&       -68.01&       -68.01&      -117.69&      -148.62&      -148.62&      -146.61&      -146.61 \\
CO - 631g     &        -112.67&        -112.99&        -112.74&        -112.74&        -112.66&        -112.66&        -112.88&        -112.65&        -112.65&        -112.56&        -112.56&        -113.13&        -112.93&        -112.93&        -112.83&        -112.83&       -70.60&       -55.49&       -55.49&       -62.54&       -66.14&      -161.82&      -175.09&      -175.09&      -167.49&      -169.65 \\
(H2O)2 - 631g &        -151.98&        -152.49&        -152.20&        -152.20&        -152.20&        -152.20&        -152.25&        -151.96&        -151.95&        -151.94&        -151.93&        -152.61&        -152.42&        -152.42&        -152.37&        -152.36&      -150.98&      -148.92&      -155.41&      -165.11&      -169.95&      -227.35&      -288.35&      -293.73&      -272.82&      -271.52 \\
HCN - 631g    &         -92.83&         -93.13&         -92.84&         -92.84&         -92.84&         -92.84&         -93.04&         -92.80&         -92.74&         -92.74&         -92.74&         -93.28&         -93.05&         -93.01&         -93.01&         -93.01&       -53.97&       -22.37&       -59.19&       -59.49&       -59.49&      -148.15&      -153.22&      -169.71&      -170.01&      -167.32 \\
HNC - 631g    &         -92.81&         -93.10&         -92.85&         -92.85&         -92.76&         -92.76&         -93.01&         -92.79&         -92.79&         -92.74&         -92.70&         -93.25&         -93.05&         -93.05&         -92.99&         -92.96&       -56.85&       -33.95&       -33.95&       -12.77&       -38.94&      -149.98&      -162.96&      -162.96&      -155.29&      -164.92 \\
C2H4 - 631g   &         -78.00&         -78.31&         -78.10&         -78.00&         -77.93&         -77.93&         -78.21&         -78.05&         -77.88&         -77.87&         -77.86&         -78.45&         -78.29&         -78.17&         -78.15&         -78.14&       -59.83&       -35.59&       -72.32&       -32.49&       -41.81&      -150.32&      -154.54&      -182.27&      -174.26&      -176.38 \\
H2CO - 631g   &        -113.81&        -114.19&        -114.04&        -114.04&        -113.91&        -113.85&        -114.04&        -113.91&        -113.89&        -113.82&        -113.73&        -114.33&        -114.22&        -114.19&        -114.12&        -114.06&       -97.59&       -80.02&       -89.26&       -57.53&       -75.70&      -183.31&      -194.21&      -185.34&      -186.06&      -204.67 \\
N2 - 631g     &        -108.87&        -109.20&        -108.91&        -108.91&        -108.87&        -108.87&        -109.10&        -108.81&        -108.80&        -108.80&        -108.76&        -109.35&        -109.09&        -109.09&        -109.07&        -109.04&       -65.92&       -67.90&       -70.20&       -42.77&       -71.96&      -162.06&      -179.01&      -181.31&      -168.51&      -176.92 \\
CH4 - 631g    &         -40.18&         -40.36&         -39.92&         -39.92&         -39.92&         -39.91&         -40.30&         -39.86&         -39.86&         -39.86&         -39.86&         -40.44&         -40.02&         -40.02&         -40.02&         -40.01&       -38.40&       -34.52&       -34.52&       -34.52&       -30.33&       -87.26&       -99.77&       -99.77&       -99.77&       -92.47 \\
BF - 631g     &        -124.06&        -124.35&        -124.20&        -124.20&        -124.08&        -124.08&        -124.24&        -124.11&        -124.11&        -123.98&        -123.98&        -124.48&        -124.37&        -124.37&        -124.25&        -124.25&       -72.61&       -54.42&       -54.42&       -64.80&       -64.80&      -152.29&      -164.77&      -164.77&      -165.45&      -165.45 \\
F2 - 631g     &        -198.65&        -199.19&        -199.06&        -199.06&        -199.03&        -199.03&        -198.92&        -198.79&        -198.79&        -198.75&        -198.75&        -199.30&        -199.21&        -199.21&        -199.15&        -199.15&      -170.70&      -169.64&      -169.64&      -181.12&      -181.12&      -239.40&      -259.96&      -259.96&      -251.27&      -251.27 \\
HCl - 631g    &        -460.04&        -460.69&        -460.39&        -460.39&        -460.39&        -460.39&        -460.10&        -459.81&        -459.81&        -459.79&        -459.79&        -460.57&        -460.30&        -460.30&        -460.28&        -460.28&      -373.91&      -361.52&      -361.52&      -375.12&      -375.12&      -294.69&      -309.30&      -309.30&      -306.35&      -306.35 \\
NaH - 631g    &        -162.37&        -162.68&        -162.53&        -162.53&        -162.51&        -162.51&        -162.39&        -162.31&        -162.29&        -162.26&        -162.26&        -162.71&        -162.64&        -162.60&        -162.58&        -162.58&      -179.07&      -138.33&      -153.84&      -160.27&      -160.27&      -200.31&      -209.76&      -196.39&      -202.24&      -202.24 \\
LiF - 631g    &        -106.92&        -107.19&        -106.90&        -106.90&        -106.90&        -106.90&        -107.06&        -106.85&        -106.85&        -106.85&        -106.85&        -107.28&        -107.15&        -107.15&        -107.14&        -107.14&       -82.91&       -29.73&       -29.73&       -31.32&       -31.32&      -137.92&      -184.46&      -184.46&      -184.81&      -184.81 \\
LiOH - 631g   &         -82.89&         -83.14&         -82.93&         -82.93&         -82.93&         -82.93&         -83.04&         -82.89&         -82.89&         -82.88&         -82.88&         -83.24&         -83.14&         -83.14&         -83.14&         -83.14&       -68.28&       -29.63&       -29.63&       -31.69&       -31.69&      -131.20&      -162.07&      -162.07&      -162.69&      -162.69 \\
BeF2 - 631g   &        -213.63&        -214.18&        -213.84&        -213.84&        -213.84&        -213.84&        -213.91&        -213.55&        -213.55&        -213.54&        -213.54&        -214.32&        -214.03&        -214.03&        -214.02&        -214.02&      -169.69&      -177.54&      -177.54&      -183.27&      -183.27&      -261.02&      -299.68&      -299.68&      -299.10&      -299.10 \\
CO2 - 631g    &        -187.51&        -188.13&        -187.82&        -187.82&        -187.82&        -187.82&        -187.85&        -187.57&        -187.55&        -187.55&        -187.54&        -188.31&        -188.05&        -188.03&        -188.03&        -188.00&      -174.51&      -153.84&      -168.68&      -168.68&      -176.61&      -290.13&      -297.97&      -302.30&      -302.30&      -294.20 \\
CH3+ - 631g   &         -39.22&         -39.30&         -39.11&         -39.11&         -39.11&         -39.11&         -39.30&         -39.10&         -39.10&         -39.07&         -39.07&         -39.40&         -39.23&         -39.23&         -39.18&         -39.18&        -1.95&        -1.24&        -1.25&       -22.34&       -22.34&       -63.13&       -76.84&       -76.85&       -68.24&       -68.24 \\
HOCl - 631g   &        -534.79&        -535.69&        -535.56&        -535.54&        -535.49&        -535.47&        -534.97&        -534.85&        -534.81&        -534.80&        -534.76&        -535.61&        -535.51&        -535.47&        -535.47&        -535.43&      -446.66&      -445.35&      -460.25&      -431.87&      -442.20&      -402.41&      -418.73&      -417.19&      -418.97&      -416.01 \\
H2O2 - 631g   &        -150.70&        -151.21&        -151.01&        -150.99&        -150.97&        -150.92&        -150.97&        -150.79&        -150.74&        -150.74&        -150.69&        -151.33&        -151.18&        -151.13&        -151.13&        -151.09&      -147.01&      -139.51&      -153.55&      -140.58&      -140.22&      -225.72&      -242.45&      -242.81&      -240.15&      -250.98 \\
SiO - 631g    &        -363.70&        -364.39&        -364.22&        -364.22&        -364.18&        -364.18&        -363.90&        -363.74&        -363.74&        -363.73&        -363.70&        -364.42&        -364.27&        -364.27&        -364.26&        -364.24&      -311.70&      -303.37&      -303.37&      -286.86&      -302.37&      -329.83&      -335.86&      -335.86&      -334.74&      -337.82 \\
H3+ - 631g    &          -1.27&          -1.30&          -0.78&          -0.78&          -0.62&          -0.62&          -1.30&          -0.77&          -0.77&          -0.59&          -0.59&          -1.32&          -0.80&          -0.80&          -0.62&          -0.62&         2.13&        -4.62&        -4.80&       -17.37&       -15.36&        -9.58&       -19.11&       -19.10&       -16.05&       -16.08 \\
BH3 - 631g    &         -26.38&         -26.45&         -26.25&         -26.25&         -26.25&         -26.25&         -26.45&         -26.25&         -26.25&         -26.23&         -26.23&         -26.54&         -26.35&         -26.35&         -26.32&         -26.32&         1.72&        -3.24&        -3.26&       -15.20&       -15.21&       -54.55&       -68.63&       -68.63&       -60.59&       -60.59 \\
CH2 singlet - 631g&         -38.85&         -38.94&         -38.92&         -38.88&         -38.74&         -38.71&         -38.94&         -38.88&         -38.75&         -38.74&         -38.72&         -39.04&         -39.00&         -38.87&         -38.83&         -38.79&        -1.64&       -26.33&       -84.00&         0.45&         4.14&       -63.69&       -78.45&       -80.29&       -57.13&       -44.04 \\
CN- - 631g    &         -92.24&         -92.53&         -92.29&         -92.29&         -92.25&         -92.25&         -92.44&         -92.20&         -92.20&         -92.19&         -92.15&         -92.68&         -92.46&         -92.46&         -92.44&         -92.41&       -56.33&       -56.99&       -56.99&       -34.97&       -61.40&      -149.01&      -165.24&      -165.24&      -153.93&      -163.74 \\
H2S - 631g    &        -398.63&        -399.24&        -399.00&        -399.00&        -398.98&        -398.98&        -398.70&        -398.46&        -398.45&        -398.44&        -398.41&        -399.16&        -398.94&        -398.92&        -398.91&        -398.88&      -339.67&      -335.05&      -345.54&      -335.27&      -355.23&      -284.17&      -295.94&      -293.70&      -294.94&      -295.12 \\
MgH2 - 631g   &        -200.71&        -201.06&        -200.88&        -200.88&        -200.88&        -200.88&        -200.75&        -200.56&        -200.56&        -200.56&        -200.56&        -201.08&        -200.91&        -200.91&        -200.90&        -200.90&      -191.59&      -201.21&      -202.18&      -202.18&      -202.52&      -206.59&      -218.79&      -219.76&      -214.34&      -212.75 \\
AlH3 - 631g   &        -243.59&        -244.00&        -243.84&        -243.84&        -243.84&        -243.84&        -243.65&        -243.46&        -243.46&        -243.46&        -243.46&        -244.01&        -243.84&        -243.84&        -243.83&        -243.83&      -219.54&      -232.96&      -232.96&      -236.64&      -236.64&      -223.96&      -238.70&      -238.70&      -232.12&      -232.12 \\
PH3 - 631g    &        -342.40&        -342.97&        -342.71&        -342.71&        -342.67&        -342.67&        -342.48&        -342.24&        -342.24&        -342.19&        -342.19&        -342.91&        -342.69&        -342.69&        -342.63&        -342.63&      -302.06&      -292.88&      -292.88&      -305.41&      -305.41&      -269.08&      -277.90&      -277.90&      -277.75&      -277.75 \\
SiH4 - 631g   &        -291.17&        -291.68&        -291.35&        -291.35&        -291.35&        -291.35&        -291.26&        -290.93&        -290.92&        -290.92&        -290.92&        -291.66&        -291.35&        -291.34&        -291.34&        -291.34&      -264.63&      -259.83&      -269.52&      -269.04&      -269.04&      -251.09&      -262.67&      -262.87&      -262.87&      -262.87 \\
C6H6 - 631g   &        -230.62&        -231.52&        -231.33&        -231.33&        -231.33&        -231.33&        -231.19&        -231.05&        -231.00&        -231.00&        -230.99&        -231.89&        -231.74&        -231.71&        -231.71&        -231.70&      -204.24&      -176.83&      -206.06&      -206.06&      -208.55&      -439.63&      -435.67&      -448.90&      -448.90&      -442.51 \\
C4H6 - 631g   &        -154.86&        -155.47&        -155.33&        -155.23&        -155.21&        -155.20&        -155.27&        -155.14&        -155.07&        -154.99&        -154.99&        -155.74&        -155.63&        -155.55&        -155.52&        -155.50&      -128.08&      -115.06&      -100.23&      -136.68&      -129.92&      -297.16&      -304.04&      -301.16&      -332.16&      -319.40 \\
C3H5+ - 631g  &        -116.15&        -116.56&        -116.40&        -116.36&        -116.36&        -116.30&        -116.43&        -116.32&        -116.23&        -116.23&        -116.23&        -116.78&        -116.68&        -116.62&        -116.61&        -116.60&       -80.91&       -51.84&       -81.76&       -82.97&       -44.90&      -218.60&      -226.40&      -243.72&      -239.31&      -237.64 \\
NH3BH3 - 631g &         -82.58&         -82.92&         -82.63&         -82.63&         -82.63&         -82.63&         -82.80&         -82.48&         -82.48&         -82.48&         -82.48&         -83.06&         -82.83&         -82.83&         -82.83&         -82.83&       -77.82&       -95.42&       -95.43&       -99.80&       -99.80&      -164.45&      -219.89&      -219.89&      -221.75&      -221.75 \\
(HF)2 - 631g  &        -199.98&        -200.53&        -200.15&        -200.15&        -200.15&        -200.15&        -200.24&        -199.85&        -199.85&        -199.83&        -199.82&        -200.62&        -200.36&        -200.36&        -200.36&        -200.36&      -179.15&      -186.89&      -188.97&      -201.85&      -204.11&      -237.81&      -318.55&      -320.48&      -332.07&      -334.13 \\
NaCl - 631g   &        -621.39&        -622.32&        -622.14&        -622.14&        -622.14&        -622.14&        -621.45&        -621.30&        -621.30&        -621.29&        -621.29&        -622.21&        -622.12&        -622.12&        -622.11&        -622.11&      -550.54&      -528.10&      -528.10&      -529.69&      -529.69&      -481.85&      -516.39&      -516.39&      -515.82&      -515.82 \\
C3H6O - 631g  &        -191.87&        -192.60&        -192.41&        -192.41&        -192.33&        -192.21&        -192.31&        -192.16&        -192.14&        -192.08&        -191.99&        -192.86&        -192.72&        -192.70&        -192.64&        -192.60&      -185.04&      -158.32&      -167.02&      -155.12&      -140.52&      -344.09&      -354.80&      -347.72&      -350.50&      -381.32 
    \end{tabular}
    }
    \caption{Collection of tests for LDA with the reduced noise model compared to TDDFT for 6-31G with CCSD-eom as reference with CCSD(T) for the ground state across different small to medium sized molecules.}
    \label{tab:LDAVsTDDFTExtensiveTable631G_reducedNoise}
\end{sidewaystable}

\begin{figure}[!ht]
    \centering
    \begin{subfigure}
        \centering
        \includegraphics[width=1\linewidth]{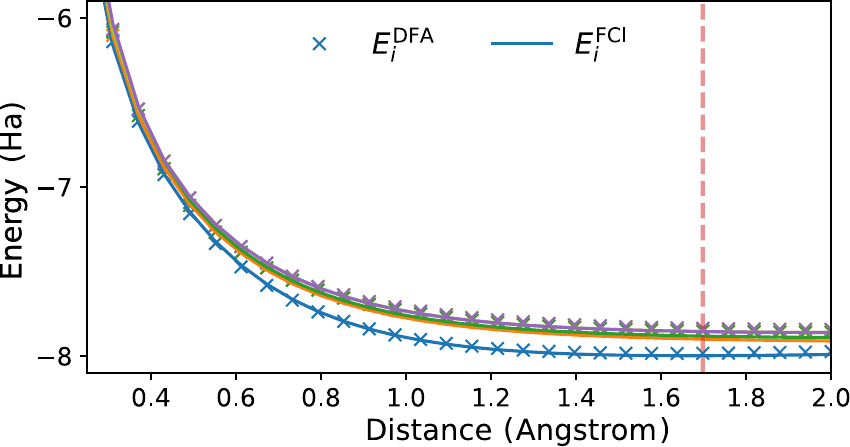}
    \end{subfigure}
    
    \begin{subfigure}
        \centering
        \includegraphics[width=1\linewidth]{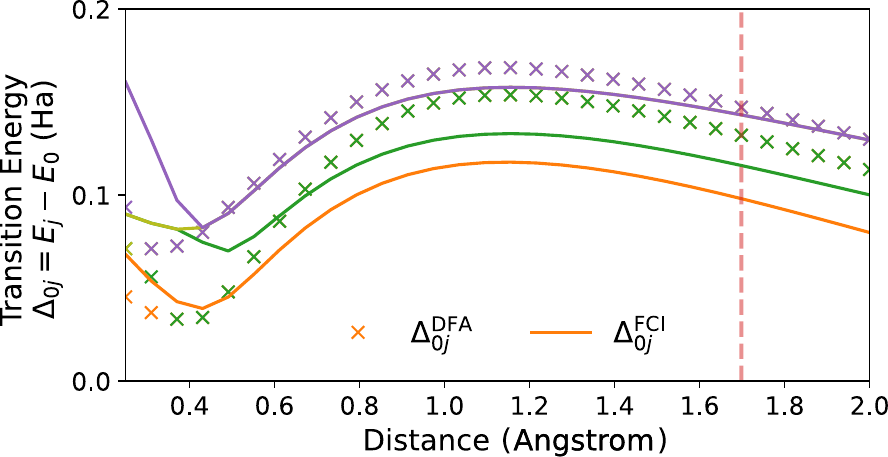}
    \end{subfigure}
    \caption{LiH-dissociation curve in 631g using the LDA-DFA using data from the reduced noise model with the energies in the top and transition energies in the bottom panel.}
    \label{fig:Appendix:LithiumHydrate631gLDA_reducedNoise}
\end{figure}

\begin{figure}[!ht]
    \centering
    \begin{subfigure}
        \centering
        \includegraphics[width=1\linewidth]{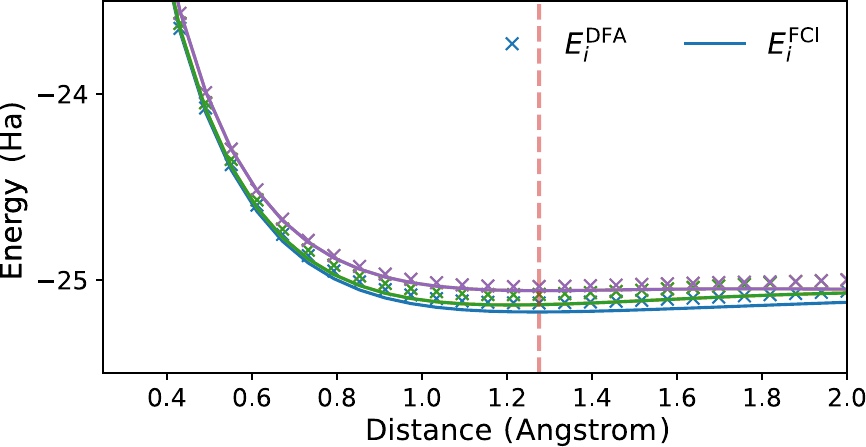}
    \end{subfigure}
    
    \begin{subfigure}
        \centering
        \includegraphics[width=1\linewidth]{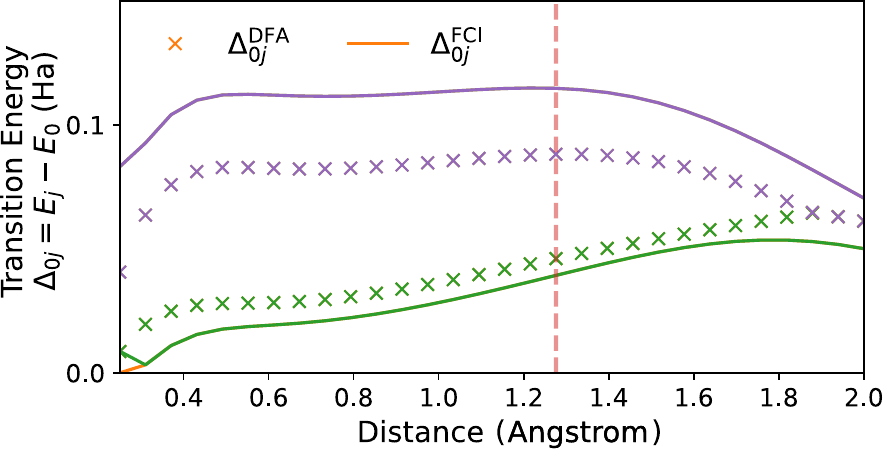}
    \end{subfigure}
    \caption{BH-dissociation curve in 631g using the LDA-DFA using data from the reduced noise model with the energies in the top and transition energies in the bottom panel.}
    \label{fig:Appendix:BoriumHydrate631gLDA_reducedNoise}
\end{figure}

\begin{figure}[!ht]
    \centering
    \begin{subfigure}
        \centering
        \includegraphics[width=1\linewidth]{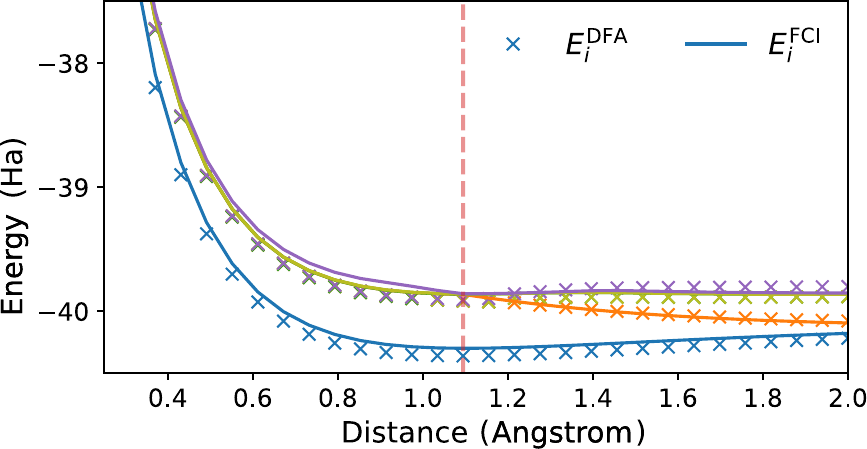}
    \end{subfigure}
    
    \begin{subfigure}
        \centering
        \includegraphics[width=1\linewidth]{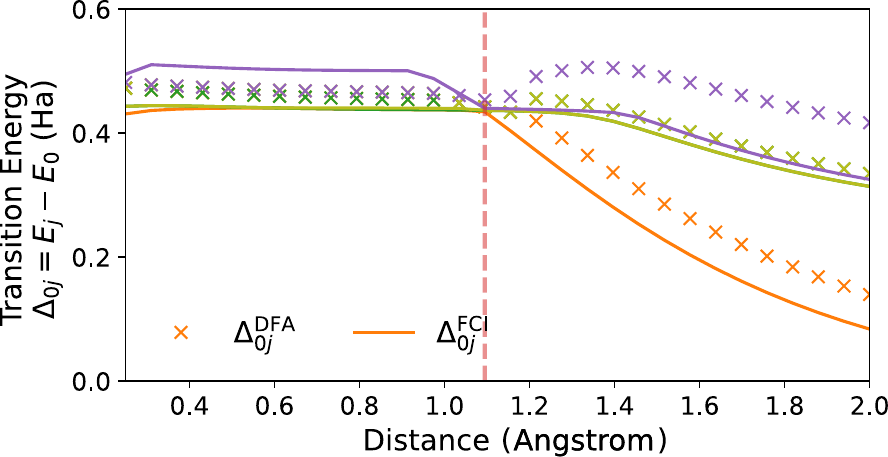}
    \end{subfigure}
    \caption{CH$_4$-dissociation curve in 631g using the LDA-DFA using data from the reduced noise model with the energies in the top and transition energies in the bottom panel.}
    \label{fig:Appendix:Methane631gLDA_reducedNoise}
\end{figure}

\begin{figure}[!ht]
    \centering
    \begin{subfigure}
        \centering
        \includegraphics[width=1\linewidth]{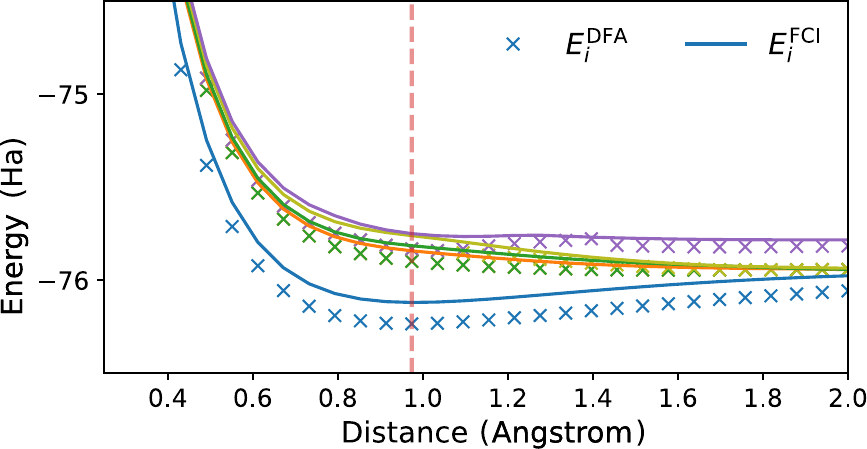}
    \end{subfigure}
    
    \begin{subfigure}
        \centering
        \includegraphics[width=1\linewidth]{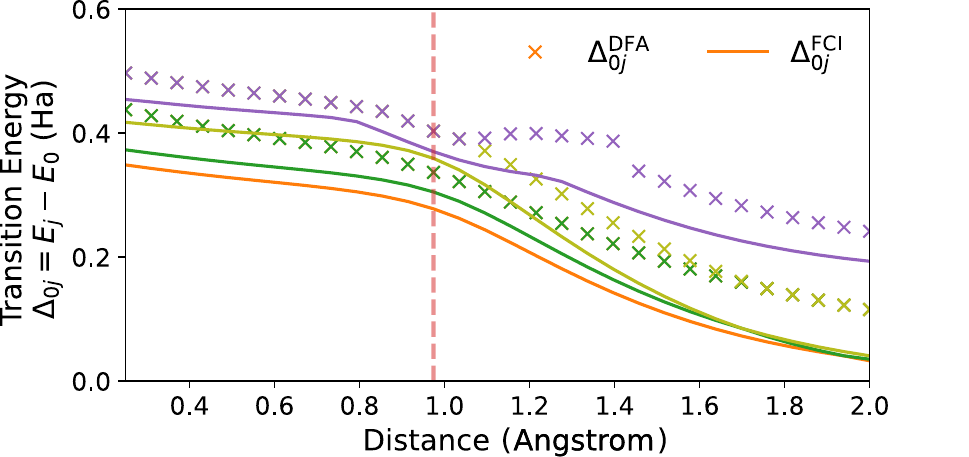}
    \end{subfigure}
    \caption{H$_2$O-dissociation curve in 631g using the LDA-DFA using data from the reduced noise model with the energies in the top and transition energies in the bottom panel.}
    \label{fig:Appendix:Water631gLDA_reducedNoise}
\end{figure}

\begin{figure}[!ht]
    \centering
    \begin{subfigure}
        \centering
        \includegraphics[width=1\linewidth]{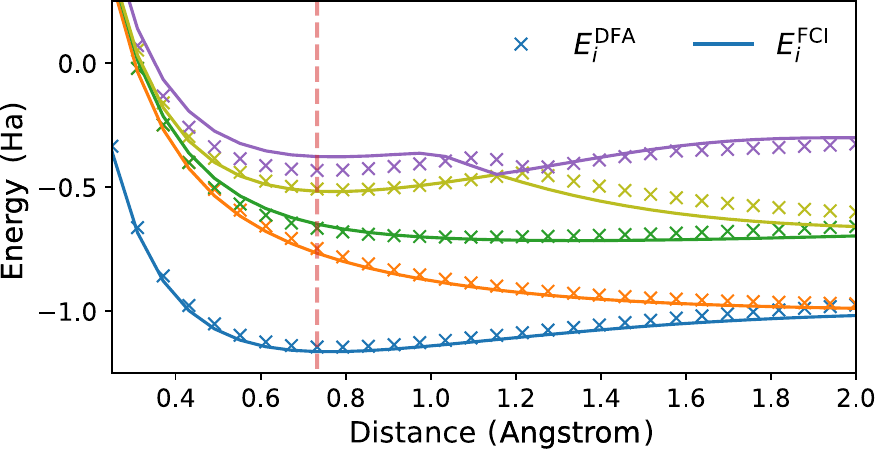}
    \end{subfigure}
    
    \begin{subfigure}
        \centering
        \includegraphics[width=1\linewidth]{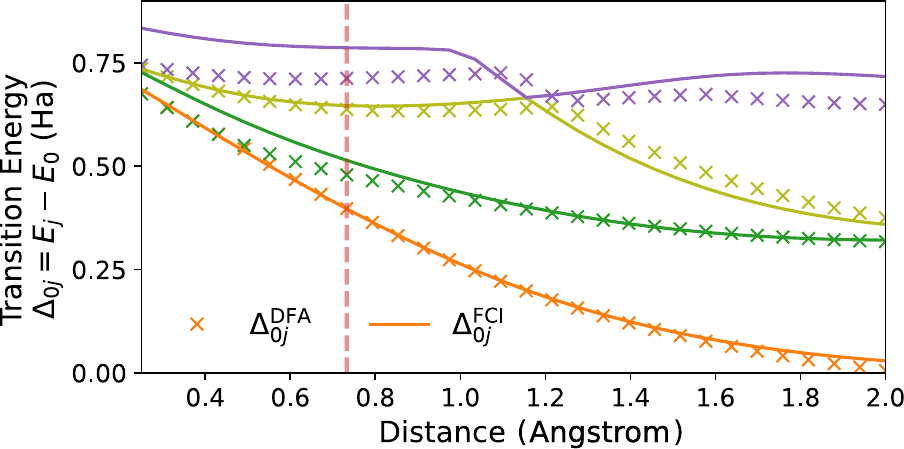}
    \end{subfigure}
    \caption{H$_2$-dissociation curve in cc-pVDZ using the LDA-DFA using data from the reduced noise model with the energies in the top and transition energies in the bottom panel.}
    \label{fig:Appendix:HydrogenDimerCcpvdzLDA_reducedNoise}
\end{figure}

\newpage

\subsection{SI: LDA with Full Noise Result Collection}\label{subsec:AppendixLDAFullNoise}

\begin{figure}[!ht]
    \centering
    \begin{subfigure}
        \centering
        \includegraphics[width=.7\linewidth]{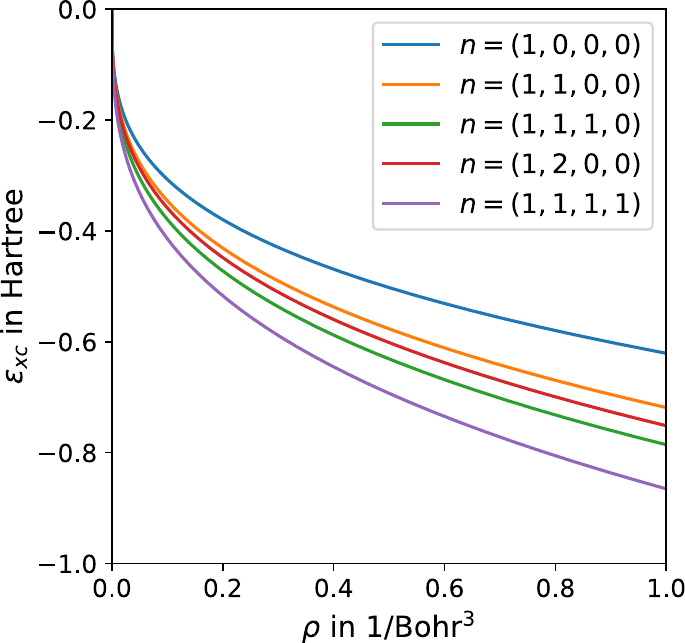}
    \end{subfigure}
    \caption{The fitted XC-energy-density of the LDA from QPU-training data from the more full noise model with the numbers in brackets specifying the contributions of the ground-state, triplet-excitations and double excitations in this order.}
    \label{fig:Appendix:XCEnergyDensity_LDA_fullNoise}
\end{figure}

\begin{figure}[!ht]
    \centering
    \begin{subfigure}
        \centering
        \includegraphics[width=1\linewidth]{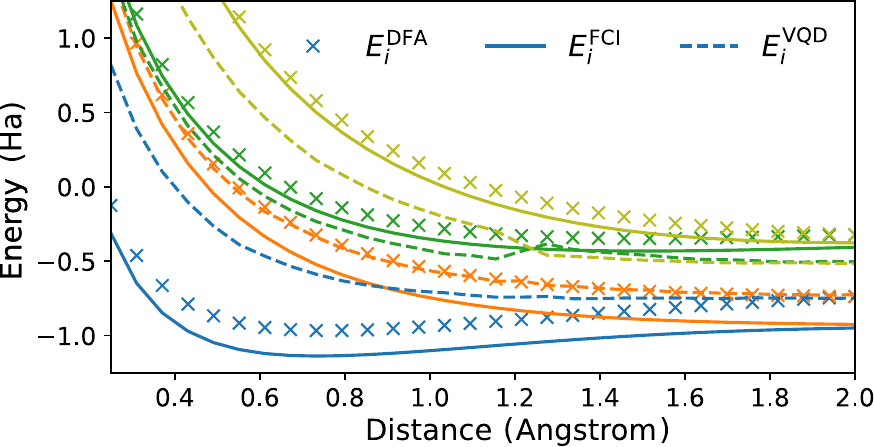}
    \end{subfigure}
    
    \begin{subfigure}
        \centering
        \includegraphics[width=1\linewidth]{Figures/LDA_fullNoise/Sto3g/HydrogenDimer_Sto3g_DissociationCurveAltJ_fullNoise.pdf}
    \end{subfigure}
    \caption{H$_2$-dissociation curve in Sto3g using the LDA-DFA using data from the full noise model with the energies in the top and transition energies in the bottom panel.}
    \label{fig:Appendix:HydrogenDimerSto3gLDA_fullNoise}
\end{figure}

Lastly, as specified in section \ref{sec:Results} in the main manuscript, an LDA was trained on the more realistic noise model with its values specified in Tab.~\ref{tab:Appendix:NoiseValues}. The fit values are colleccted in Tab.~\ref{tab:FullNoiseLDAFitParameters} and the xc-energy density for different gradients can be seen in Fig.~\ref{fig:Appendix:XCEnergyDensity_LDA_fullNoise}. The results across different molecules in Sto3g and 631g are collected in Tabs.~\ref{tab:LDAVsTDDFTExtensiveTableSto3g_fullNoise} and \ref{tab:LDAVsTDDFTExtensiveTable631G_fullNoise} with the results being made better readable in Fig.~\ref{fig:BiggerMoleculesGGA} in the main text and Tabs.~\ref{tab:GGAVsTDDFTTableSto3g_Median_appendix} and \ref{tab:GGAVsTDDFTTable631G} to compare the different versions of our DFA to TDDFT. Addionally, a number of dissociation curves for different molecules are shown here, from H$_2$ (Fig.~\ref{fig:Appendix:HydrogenDimerSto3gLDA_fullNoise} to Methane (Fig.~\ref{fig:Appendix:Methane631gLDA_fullNoise}). Overall, the energies are shifted upwards rather drastically, however, the transition energies are good, especially given the quality of the input data. The worst example seems to again be BH (Fig.~\ref{fig:Appendix:BoriumHydrate631gLDA_fullNoise}) where also the reduced noise model LDA struggled while the agreement for the examples like Methane (Fig.~\ref{fig:Appendix:Methane631gLDA_fullNoise}) and Water (Fig.~\ref{fig:Appendix:Water631gLDA_fullNoise}) give good agreements in terms of the energy differences to the ground states (see lower panels in each of these plots).

\begin{table}[ht]
    \centering
    \scalebox{.7}{\begin{tabular}{c|c|c|c|c|c|c|c|c}
          & & $C_x$     & $a_0$     & $\alpha_1$        & $\beta_1$     & $\beta_2$     & $\beta_3$       & $\beta_4$     \\ \hline
          \makecell{literature \\ values} &  & 0.7386 & 0.0311 & 0.2137 & 7.5957 & 3.5876 & 1.6382 & 0.4929  \\ \hline

         \makecell{no \\ correc- \\ tion} & \makecell{$w=$\\$\left(1,0,0,0\right)$}  
    &    0.22780    &    0.03063    &    0.02534    &    6.12467    &    2.52176    &    1.21105    &    0.42741 \\
        & \makecell{$w=$\\$\left(\frac{1}{2},\frac{1}{2},0,0\right)$}    
    &    0.49957    &    0.03189    &    0.02261    &    8.12334    &    4.03794    &    1.83379    &    0.52564 \\
        & \makecell{$w=$\\$\left(\frac{1}{3},\frac{1}{3},\frac{1}{3},0\right)$}
    &    0.65504    &    0.03141    &    0.02430    &    6.80926    &    3.15310    &    1.48861    &    0.47315 \\
        & \makecell{$w=$\\$\left(\frac{1}{4},\frac{1}{4},\frac{1}{4},\frac{1}{4}\right)$} 
    &    0.88854    &    0.03158    &    0.02328    &    7.79309    &    3.77686    &    1.71957    &    0.50624 \\ \hline
          
         \makecell{with \\ correc- \\ tion} & \makecell{$w=$\\$\left(1,0,0,0\right)$}  
    &    0.52035    &    0.06996    &    0.05789    &    6.12467    &    2.52176    &    1.21105    &    0.42741 \\
        & \makecell{$w=$\\$\left(\frac{1}{2},\frac{1}{2},0,0\right)$}    
    &    0.65195    &    0.04162    &    0.02950    &    8.12334    &    4.03794    &    1.83379    &    0.52564 \\
        & \makecell{$w=$\\$\left(\frac{1}{3},\frac{1}{3},\frac{1}{3},0\right)$}
    &    0.71471    &    0.03427    &    0.02651    &    6.80926    &    3.15310    &    1.48861    &    0.47315 \\
        & \makecell{$w=$\\$\left(\frac{1}{4},\frac{1}{4},\frac{1}{4},\frac{1}{4}\right)$} 
    &    0.80497    &    0.02861    &    0.02109    &    7.79309    &    3.77686    &    1.71957    &    0.50624
    \end{tabular}}
    \caption{Fitted values for the BLUs-LDA-Functional using the data from the full noise model are collected here.}
    \label{tab:FullNoiseLDAFitParameters}
\end{table}

\begin{sidewaystable}
    \centering
    \scalebox{.5}{
    \begin{tabular}{c|c|c|c|c|c|c|c|c|c|c|c|c|c|c|c|c|c|c|c|c|c|c|c|c|c|c}
    Molecule&        $E_{{HF}}$&   $E_0$BLUeS&   $E_1$BLUeS&   $E_2$BLUeS&   $E_3$BLUeS&   $E_4$BLUeS&     $E_0$FCI&     $E_1$FCI&     $E_2$FCI&     $E_3$FCI&     $E_4$FCI&     $E_0$tddft&     $E_1$tddft&     $E_2$tddft&     $E_3$tddft&     $E_4$tddft&BLUeS$E_0$err&BLUeS$E_1$err&BLUeS$E_2$err&BLUeS$E_3$err&BLUeS$E_4$err&tddft$E_0$err&tddft$E_1$err& tddft$E_2$err& tddft$E_3$err& tddft$E_4$err \\ \hline
H2 - Sto3g    &          -1.12&          -0.97&          -0.33&          -0.09&           0.56&           0.00&          -1.14&          -0.53&          -0.17&           0.48&           0.00&          -1.15&          -0.54&          -0.21&           0.00&           0.00&       107.20&       124.49&        50.70&        49.89&         0.00&        -9.28&        -6.80&       -28.80&      -303.18&         0.00 \\
HeH+ - Sto3g  &          -2.85&          -2.63&          -1.91&          -1.85&          -0.56&           0.00&          -2.86&          -2.17&          -2.00&          -0.67&           0.00&          -2.89&          -2.26&          -2.00&           0.00&           0.00&       145.32&       162.59&        91.30&        71.08&         0.00&       -16.09&       -51.06&        -3.17&       419.74&         0.00 \\
F2 - Sto3g    &        -195.97&        -190.50&        -190.36&        -190.36&        -190.31&        -190.31&        -196.05&        -195.89&        -195.89&        -195.85&        -195.85&        -196.49&        -196.38&        -196.38&        -196.31&        -196.31&      3482.15&      3469.81&      3469.81&      3477.23&      3477.23&      -274.24&      -306.84&      -306.84&      -288.02&      -288.02 \\
OH - Sto3g    &         -74.06&         -71.59&         -71.24&         -71.24&         -71.20&         -71.20&         -74.08&         -73.74&         -73.74&         -73.68&         -73.68&         -74.30&         -74.01&         -74.01&         -73.93&         -73.93&      1563.76&      1572.01&      1572.01&      1555.42&      1555.42&      -139.49&      -166.14&      -166.14&      -160.52&      -160.52 \\
HF - Sto3g    &         -98.57&         -95.71&         -95.26&         -95.26&         -95.25&         -95.25&         -98.60&         -98.16&         -98.16&         -98.12&         -98.12&         -98.82&         -98.44&         -98.44&         -98.38&         -98.38&      1811.57&      1818.44&      1818.44&      1800.88&      1800.88&      -139.89&      -173.63&      -173.63&      -162.09&      -162.09 \\
LiH - Sto3g   &          -7.86&          -7.30&          -7.19&          -7.19&          -7.17&          -7.17&          -7.88&          -7.77&          -7.75&          -7.72&          -7.72&          -7.92&          -7.82&          -7.79&          -7.77&          -7.77&       362.91&       363.46&       352.63&       342.58&       342.58&       -24.02&       -31.43&       -25.23&       -34.35&       -34.35 \\
BH3 - Sto3g   &         -26.07&         -24.78&         -24.56&         -24.56&         -24.56&         -24.56&         -26.12&         -25.87&         -25.87&         -25.85&         -25.85&         -26.22&         -26.00&         -26.00&         -25.97&         -25.97&       840.77&       822.33&       822.31&       811.65&       811.65&       -63.17&       -85.58&       -85.59&       -73.58&       -73.58 \\
CH3+ - Sto3g  &         -38.77&         -37.23&         -37.04&         -37.04&         -37.03&         -37.03&         -38.83&         -38.62&         -38.62&         -38.58&         -38.58&         -38.94&         -38.76&         -38.76&         -38.70&         -38.70&      1004.78&       993.31&       993.30&       977.67&       977.66&       -67.17&       -84.13&       -84.13&       -74.51&       -74.51 \\
H2O - Sto3g   &         -74.96&         -72.57&         -72.15&         -72.12&         -72.06&         -72.06&         -75.01&         -74.61&         -74.55&         -74.51&         -74.51&         -75.23&         -74.88&         -74.81&         -74.79&         -74.77&      1532.42&      1543.60&      1528.59&      1538.92&      1537.71&      -133.65&      -167.12&      -159.18&      -178.18&      -164.16 \\
HCl - Sto3g   &        -455.13&        -447.30&        -446.88&        -446.88&        -446.87&        -446.87&        -455.15&        -454.76&        -454.76&        -454.73&        -454.73&        -455.55&        -455.21&        -455.21&        -455.17&        -455.17&      4930.33&      4949.38&      4949.38&      4932.46&      4932.46&      -250.46&      -277.92&      -277.92&      -270.02&      -270.02 \\
CH2 singlet - Sto3g&         -38.37&         -36.82&         -36.82&         -36.74&         -36.60&         -36.55&         -38.46&         -38.43&         -38.35&         -38.22&         -38.19&         -38.55&         -38.50&         -38.34&         -38.30&         -38.12&      1033.76&      1014.98&      1012.91&      1012.73&      1027.32&       -52.54&       -43.20&         7.56&       -50.02&        42.55 \\
BeH2 - Sto3g  &         -15.56&         -14.65&         -14.44&         -14.44&         -14.44&         -14.44&         -15.59&         -15.33&         -15.33&         -15.33&         -15.33&         -15.65&         -15.42&         -15.42&         -15.41&         -15.41&       594.66&       562.58&       562.58&       560.21&       560.21&       -35.58&       -54.98&       -54.98&       -52.75&       -52.75 \\
H2S - Sto3g   &        -394.31&        -387.11&        -386.79&        -386.79&        -386.73&        -386.70&        -394.35&        -394.04&        -394.01&        -393.98&        -393.93&        -394.76&        -394.48&        -394.44&        -394.42&        -394.37&      4545.24&      4548.02&      4534.61&      4548.13&      4542.30&      -251.86&      -274.19&      -268.83&      -278.47&      -272.70 \\
CO - Sto3g    &        -111.22&        -107.67&        -107.42&        -107.42&        -107.34&        -107.34&        -111.36&        -111.13&        -111.13&        -111.03&        -111.03&        -111.65&        -111.43&        -111.43&        -111.33&        -111.33&      2317.74&      2326.22&      2326.22&      2317.53&      2317.53&      -177.77&      -192.02&      -192.02&      -185.96&      -185.96 \\
BF - Sto3g    &        -122.36&        -118.58&        -118.44&        -118.44&        -118.31&        -118.31&        -122.44&        -122.32&        -122.32&        -122.17&        -122.17&        -122.73&        -122.62&        -122.62&        -122.48&        -122.48&      2420.39&      2433.91&      2433.91&      2422.15&      2422.15&      -182.16&      -193.71&      -193.71&      -193.83&      -193.83 \\
N2 - Sto3g    &        -107.50&        -104.02&        -103.74&        -103.74&        -103.68&        -103.68&        -107.65&        -107.35&        -107.35&        -107.34&        -107.30&        -107.93&        -107.67&        -107.67&        -107.62&        -107.59&      2279.32&      2267.87&      2267.87&      2295.62&      2273.05&      -171.96&      -195.58&      -195.58&      -177.47&      -180.05 \\
CN- - Sto3g   &         -90.94&         -87.74&         -87.48&         -87.48&         -87.43&         -87.43&         -91.08&         -90.81&         -90.81&         -90.79&         -90.75&         -91.36&         -91.12&         -91.12&         -91.08&         -91.05&      2096.88&      2089.45&      2089.45&      2111.04&      2088.73&      -176.76&      -196.42&      -196.42&      -183.13&      -185.75 \\
CH4 - Sto3g   &         -39.73&         -38.06&         -37.36&         -37.36&         -37.36&         -37.36&         -39.81&         -39.20&         -39.14&         -39.14&         -39.14&         -39.97&         -39.36&         -39.32&         -39.32&         -39.32&      1094.92&      1151.93&      1116.17&      1116.17&      1116.17&      -101.08&      -100.92&      -110.78&      -110.78&      -110.78 \\
NaH - Sto3g   &        -160.30&        -156.42&        -156.14&        -156.11&        -155.94&        -155.94&        -160.36&        -160.14&        -160.08&        -159.87&        -159.87&        -160.61&        -160.46&        -160.36&        -160.21&        -160.21&      2472.64&      2510.14&      2493.92&      2469.82&      2469.82&      -159.36&      -201.14&      -173.96&      -209.00&      -209.00 \\
NH3 - Sto3g   &         -55.45&         -53.46&         -52.96&         -52.93&         -52.93&         -52.93&         -55.52&         -55.04&         -55.00&         -55.00&         -54.99&         -55.71&         -55.31&         -55.26&         -55.25&         -55.25&      1293.89&      1306.83&      1301.83&      1301.66&      1293.30&      -118.48&      -170.98&      -163.09&      -156.89&      -165.09 \\
(HF)2 - Sto3g &        -197.15&        -191.44&        -191.06&        -191.06&        -191.06&        -191.06&        -197.20&        -196.76&        -196.76&        -196.74&        -196.74&        -197.66&        -197.34&        -197.34&        -197.33&        -197.33&      3614.21&      3577.68&      3576.32&      3564.18&      3564.14&      -286.02&      -363.13&      -364.43&      -372.88&      -372.86 \\
HOCl - Sto3g  &        -528.93&        -518.89&        -518.75&        -518.71&        -518.63&        -518.58&        -529.00&        -528.85&        -528.80&        -528.77&        -528.72&        -529.60&        -529.49&        -529.43&        -529.41&        -529.36&      6339.84&      6338.00&      6332.71&      6363.96&      6362.60&      -377.63&      -406.15&      -399.09&      -404.23&      -398.09 \\
LiF - Sto3g   &        -105.36&        -102.22&        -102.05&        -102.05&        -102.05&        -102.05&        -105.43&        -105.32&        -105.32&        -105.32&        -105.32&        -105.71&        -105.61&        -105.61&        -105.61&        -105.60&      2018.02&      2054.87&      2054.87&      2053.47&      2053.47&      -174.04&      -182.56&      -178.53&      -179.92&      -177.96 \\
H2O2 - Sto3g  &        -148.76&        -144.20&        -143.97&        -143.92&        -143.92&        -143.85&        -148.87&        -148.64&        -148.60&        -148.59&        -148.55&        -149.29&        -149.11&        -149.06&        -149.05&        -148.99&      2931.00&      2931.18&      2931.37&      2933.83&      2945.81&      -263.08&      -292.75&      -289.68&      -283.39&      -278.41 \\
PH3 - Sto3g   &        -338.63&        -332.07&        -331.71&        -331.71&        -331.63&        -331.63&        -338.70&        -338.34&        -338.34&        -338.27&        -338.25&        -339.08&        -338.75&        -338.75&        -338.67&        -338.67&      4158.11&      4156.79&      4156.79&      4166.40&      4154.00&      -240.35&      -261.77&      -261.77&      -248.98&      -261.38 \\
MgH2 - Sto3g  &        -198.20&        -193.64&        -193.37&        -193.29&        -193.29&        -193.29&        -198.26&        -197.98&        -197.90&        -197.86&        -197.86&        -198.55&        -198.29&        -198.23&        -198.20&        -198.20&      2900.19&      2891.98&      2896.58&      2873.17&      2873.17&      -183.96&      -197.21&      -208.08&      -212.77&      -212.77 \\
HNC - Sto3g   &         -91.64&         -88.46&         -88.19&         -88.19&         -88.09&         -88.09&         -91.79&         -91.55&         -91.55&         -91.48&         -91.43&         -92.05&         -91.83&         -91.83&         -91.76&         -91.73&      2086.50&      2106.22&      2106.22&      2128.61&      2098.94&      -164.27&      -179.35&      -179.35&      -175.36&      -185.68 \\
HCN - Sto3g   &         -91.68&         -88.52&         -88.20&         -88.20&         -88.20&         -88.20&         -91.84&         -91.57&         -91.51&         -91.51&         -91.50&         -92.10&         -91.84&         -91.80&         -91.80&         -91.80&      2085.90&      2116.57&      2077.14&      2077.14&      2073.44&      -159.15&      -166.41&      -185.14&      -185.14&      -185.74 \\
LiOH - Sto3g  &         -81.76&         -79.05&         -78.89&         -78.89&         -78.89&         -78.89&         -81.85&         -81.74&         -81.74&         -81.74&         -81.74&         -82.10&         -82.01&         -82.01&         -82.00&         -82.00&      1754.98&      1787.97&      1787.97&      1786.31&      1786.31&      -157.45&      -167.58&      -167.58&      -162.86&      -162.86 \\
H2CO - Sto3g  &        -112.35&        -108.67&        -108.50&        -108.50&        -108.37&        -108.32&        -112.50&        -112.36&        -112.35&        -112.27&        -112.18&        -112.83&        -112.72&        -112.68&        -112.60&        -112.55&      2403.32&      2420.86&      2413.93&      2448.23&      2416.82&      -207.40&      -226.00&      -210.54&      -208.56&      -234.62 \\
AlH3 - Sto3g  &        -240.71&        -235.44&        -235.18&        -235.18&        -235.18&        -235.18&        -240.77&        -240.47&        -240.47&        -240.47&        -240.47&        -241.09&        -240.84&        -240.84&        -240.82&        -240.82&      3347.20&      3318.52&      3318.52&      3318.37&      3318.37&      -201.18&      -229.60&      -229.60&      -219.07&      -219.07 \\
SiO - Sto3g   &        -359.40&        -351.56&        -351.37&        -351.37&        -351.32&        -351.32&        -359.55&        -359.36&        -359.36&        -359.36&        -359.33&        -360.06&        -359.88&        -359.88&        -359.88&        -359.85&      5014.66&      5015.87&      5012.80&      5041.30&      5026.31&      -318.80&      -324.81&      -327.13&      -327.13&      -326.30 \\
SiH4 - Sto3g  &        -287.91&        -281.94&        -281.44&        -281.44&        -281.44&        -281.41&        -287.98&        -287.52&        -287.51&        -287.51&        -287.51&        -288.34&        -287.88&        -287.88&        -287.88&        -287.88&      3794.68&      3813.21&      3808.45&      3808.45&      3826.84&      -224.08&      -226.46&      -229.50&      -229.50&      -229.50 \\
C2H2 - Sto3g  &         -75.85&         -73.01&         -72.70&         -72.70&         -72.70&         -72.70&         -76.02&         -75.78&         -75.71&         -75.71&         -75.67&         -76.25&         -76.02&         -75.98&         -75.98&         -75.93&      1894.41&      1931.81&      1885.55&      1885.55&      1860.65&      -142.16&      -152.88&      -174.13&      -174.13&      -163.81 \\
(H2O)2 - Sto3g&        -149.94&        -145.17&        -144.80&        -144.80&        -144.78&        -144.78&        -150.04&        -149.65&        -149.62&        -149.60&        -149.57&        -150.48&        -150.20&        -150.20&        -150.15&        -150.11&      3054.12&      3044.31&      3026.49&      3024.63&      3005.63&      -273.32&      -343.53&      -359.61&      -344.46&      -341.30 \\
CO2 - Sto3g   &        -185.06&        -179.38&        -179.08&        -179.08&        -179.08&        -179.08&        -185.28&        -185.01&        -184.99&        -184.99&        -184.98&        -185.80&        -185.54&        -185.52&        -185.52&        -185.49&      3700.00&      3718.94&      3706.94&      3706.94&      3699.95&      -327.69&      -337.42&      -337.37&      -337.37&      -325.24 \\
BeF2 - Sto3g  &        -210.64&        -204.50&        -204.21&        -204.21&        -204.21&        -204.21&        -210.74&        -210.43&        -210.43&        -210.43&        -210.43&        -211.27&        -210.99&        -210.99&        -210.99&        -210.98&      3915.68&      3907.04&      3907.04&      3901.87&      3901.87&      -331.68&      -347.26&      -347.26&      -351.35&      -344.70 \\
C2H4 - Sto3g  &         -77.07&         -74.07&         -73.83&         -73.69&         -73.67&         -73.60&         -77.23&         -77.05&         -76.82&         -76.81&         -76.80&         -77.51&         -77.33&         -77.17&         -77.15&         -77.13&      1982.82&      2017.14&      1960.41&      1973.22&      2007.82&      -171.35&      -177.92&      -221.83&      -210.09&      -205.56 \\
NaCl - Sto3g  &        -614.52&        -602.90&        -602.59&        -602.59&        -602.59&        -602.59&        -614.57&        -614.22&        -614.22&        -614.22&        -614.22&        -615.19&        -615.00&        -615.00&        -615.00&        -615.00&      7321.74&      7298.43&      7298.43&      7297.10&      7297.10&      -390.34&      -490.39&      -490.39&      -488.58&      -488.58 
    \end{tabular}
    }
    \caption{Collection of tests for the LDA with the full noise model against TDDFT for STO-3G with FCI as reference results across different molecules.}
    \label{tab:LDAVsTDDFTExtensiveTableSto3g_fullNoise}
\end{sidewaystable}

\begin{sidewaystable}
    \centering
    \scalebox{.5}{
    \begin{tabular}{c|c|c|c|c|c|c|c|c|c|c|c|c|c|c|c|c|c|c|c|c|c|c|c|c|c|c}
    Molecule&        $E_{{HF}}$&   $E_0$BLUeS&   $E_1$BLUeS&   $E_2$BLUeS&   $E_3$BLUeS&   $E_4$BLUeS&     $E_0$FCI&     $E_1$FCI&     $E_2$FCI&     $E_3$FCI&     $E_4$FCI&     $E_0$tddft&     $E_1$tddft&     $E_2$tddft&     $E_3$tddft&     $E_4$tddft&BLUeS$E_0$err&BLUeS$E_1$err&BLUeS$E_2$err&BLUeS$E_3$err&BLUeS$E_4$err&tddft$E_0$err&tddft$E_1$err& tddft$E_2$err& tddft$E_3$err& tddft$E_4$err \\ \hline
H2 - 631g     &          -1.13&          -0.99&          -0.61&          -0.52&          -0.15&          -0.04&          -1.15&          -0.76&          -0.59&          -0.29&          -0.10&          -1.16&          -0.77&          -0.62&          -0.30&          -0.12&       104.07&        91.81&        40.49&        86.88&        38.23&        -6.42&        -9.15&       -20.93&        -3.76&        -9.01 \\
HeH+ - 631g   &          -2.90&          -2.67&          -1.99&          -1.94&          -1.26&          -1.26&          -2.93&          -2.26&          -2.11&          -1.43&          -1.40&          -2.95&          -2.34&          -2.12&          -1.54&          -1.47&       158.81&       166.17&       102.33&       106.30&        87.46&       -13.34&       -47.36&        -6.66&       -68.05&       -43.81 \\
LiH - 631g    &          -7.98&          -7.43&          -7.34&          -7.34&          -7.33&          -7.33&          -8.00&          -7.89&          -7.88&          -7.85&          -7.85&          -8.04&          -7.95&          -7.92&          -7.91&          -7.91&       356.55&       350.47&       339.65&       329.92&       329.92&       -25.71&       -33.76&       -26.49&       -33.93&       -33.93 \\
BeH2 - 631g   &         -15.76&         -14.87&         -14.70&         -14.70&         -14.70&         -14.70&         -15.80&         -15.57&         -15.57&         -15.57&         -15.57&         -15.85&         -15.65&         -15.65&         -15.64&         -15.64&       585.98&       548.03&       548.03&       544.11&       544.11&       -33.47&       -49.43&       -49.43&       -43.65&       -43.65 \\
H2O - 631g    &         -75.98&         -73.69&         -73.41&         -73.41&         -73.34&         -73.34&         -76.12&         -75.84&         -75.81&         -75.76&         -75.75&         -76.30&         -76.05&         -76.02&         -75.99&         -75.96&      1526.61&      1526.30&      1509.32&      1515.00&      1508.28&      -112.17&      -132.10&      -131.83&      -145.43&      -135.67 \\
NH3 - 631g    &         -56.16&         -54.23&         -53.97&         -53.97&         -53.91&         -53.91&         -56.29&         -56.03&         -56.00&         -55.94&         -55.94&         -56.45&         -56.23&         -56.21&         -56.15&         -56.14&      1295.27&      1293.21&      1279.33&      1274.98&      1274.94&      -100.86&      -125.37&      -126.03&      -125.53&      -125.53 \\
OH - 631g     &         -75.31&         -73.03&         -72.86&         -72.86&         -72.86&         -72.86&         -75.44&         -75.26&         -75.26&         -75.24&         -75.24&         -75.62&         -75.47&         -75.47&         -75.44&         -75.44&      1513.11&      1504.86&      1504.86&      1489.89&      1489.89&      -110.05&      -129.46&      -129.46&      -128.09&      -128.09 \\
HF - 631g     &         -99.98&         -97.25&         -96.90&         -96.90&         -96.90&         -96.90&        -100.11&         -99.74&         -99.74&         -99.72&         -99.72&        -100.30&         -99.98&         -99.98&         -99.95&         -99.95&      1798.43&      1784.17&      1784.17&      1769.22&      1769.22&      -117.69&      -148.62&      -148.62&      -146.61&      -146.61 \\
CO - 631g     &        -112.67&        -109.20&        -108.97&        -108.97&        -108.89&        -108.89&        -112.88&        -112.65&        -112.65&        -112.56&        -112.56&        -113.13&        -112.93&        -112.93&        -112.83&        -112.83&      2309.43&      2312.02&      2312.02&      2308.10&      2304.50&      -161.82&      -175.09&      -175.09&      -167.49&      -169.65 \\
(H2O)2 - 631g &        -151.98&        -147.40&        -147.16&        -147.16&        -147.16&        -147.16&        -152.25&        -151.96&        -151.95&        -151.94&        -151.93&        -152.61&        -152.42&        -152.42&        -152.37&        -152.36&      3045.15&      3013.89&      3007.40&      2997.03&      2992.19&      -227.35&      -288.35&      -293.73&      -272.82&      -271.52 \\
HCN - 631g    &         -92.83&         -89.72&         -89.45&         -89.45&         -89.45&         -89.45&         -93.04&         -92.80&         -92.74&         -92.74&         -92.74&         -93.28&         -93.05&         -93.01&         -93.01&         -93.01&      2083.00&      2103.40&      2066.58&      2066.28&      2066.28&      -148.15&      -153.22&      -169.71&      -170.01&      -167.32 \\
HNC - 631g    &         -92.81&         -89.70&         -89.46&         -89.46&         -89.37&         -89.37&         -93.01&         -92.79&         -92.79&         -92.74&         -92.70&         -93.25&         -93.05&         -93.05&         -92.99&         -92.96&      2082.35&      2091.35&      2091.35&      2115.35&      2089.18&      -149.98&      -162.96&      -162.96&      -155.29&      -164.92 \\
C2H4 - 631g   &         -78.00&         -75.04&         -74.84&         -74.75&         -74.68&         -74.68&         -78.21&         -78.05&         -77.88&         -77.87&         -77.86&         -78.45&         -78.29&         -78.17&         -78.15&         -78.14&      1992.41&      2012.62&      1964.72&      2001.75&      1992.43&      -150.32&      -154.54&      -182.27&      -174.26&      -176.38 \\
H2CO - 631g   &        -113.81&        -110.21&        -110.07&        -110.07&        -109.91&        -109.91&        -114.04&        -113.91&        -113.89&        -113.82&        -113.73&        -114.33&        -114.22&        -114.19&        -114.12&        -114.06&      2404.33&      2410.38&      2401.14&      2454.69&      2399.28&      -183.31&      -194.21&      -185.34&      -186.06&      -204.67 \\
N2 - 631g     &        -108.87&        -105.47&        -105.20&        -105.20&        -105.15&        -105.15&        -109.10&        -108.81&        -108.80&        -108.80&        -108.76&        -109.35&        -109.09&        -109.09&        -109.07&        -109.04&      2277.04&      2262.04&      2259.74&      2292.63&      2263.44&      -162.06&      -179.01&      -181.31&      -168.51&      -176.92 \\
CH4 - 631g    &         -40.18&         -38.55&         -38.15&         -38.15&         -38.15&         -38.13&         -40.30&         -39.86&         -39.86&         -39.86&         -39.86&         -40.44&         -40.02&         -40.02&         -40.02&         -40.01&      1098.98&      1075.25&      1075.25&      1075.25&      1083.10&       -87.26&       -99.77&       -99.77&       -99.77&       -92.47 \\
BF - 631g     &        -124.06&        -120.39&        -120.26&        -120.26&        -120.14&        -120.14&        -124.24&        -124.11&        -124.11&        -123.98&        -123.98&        -124.48&        -124.37&        -124.37&        -124.25&        -124.25&      2412.99&      2418.37&      2418.37&      2409.01&      2409.01&      -152.29&      -164.77&      -164.77&      -165.45&      -165.45 \\
F2 - 631g     &        -198.65&        -193.41&        -193.30&        -193.30&        -193.26&        -193.26&        -198.92&        -198.79&        -198.79&        -198.75&        -198.75&        -199.30&        -199.21&        -199.21&        -199.15&        -199.15&      3453.11&      3446.93&      3446.93&      3442.08&      3442.08&      -239.40&      -259.96&      -259.96&      -251.27&      -251.27 \\
HCl - 631g    &        -460.04&        -452.33&        -452.05&        -452.05&        -452.05&        -452.05&        -460.10&        -459.81&        -459.81&        -459.79&        -459.79&        -460.57&        -460.30&        -460.30&        -460.28&        -460.28&      4876.60&      4869.99&      4869.99&      4856.39&      4856.39&      -294.69&      -309.30&      -309.30&      -306.35&      -306.35 \\
NaH - 631g    &        -162.37&        -158.51&        -158.39&        -158.39&        -158.39&        -158.39&        -162.39&        -162.31&        -162.29&        -162.26&        -162.26&        -162.71&        -162.64&        -162.60&        -162.58&        -162.58&      2438.92&      2457.01&      2441.50&      2429.86&      2429.86&      -200.31&      -209.76&      -196.39&      -202.24&      -202.24 \\
LiF - 631g    &        -106.92&        -103.79&        -103.58&        -103.58&        -103.58&        -103.58&        -107.06&        -106.85&        -106.85&        -106.85&        -106.85&        -107.28&        -107.15&        -107.15&        -107.14&        -107.14&      2052.57&      2050.68&      2050.68&      2049.09&      2049.09&      -137.92&      -184.46&      -184.46&      -184.81&      -184.81 \\
LiOH - 631g   &         -82.89&         -80.20&         -80.04&         -80.04&         -80.04&         -80.04&         -83.04&         -82.89&         -82.89&         -82.88&         -82.88&         -83.24&         -83.14&         -83.14&         -83.14&         -83.14&      1781.38&      1782.91&      1782.91&      1780.85&      1780.85&      -131.20&      -162.07&      -162.07&      -162.69&      -162.69 \\
BeF2 - 631g   &        -213.63&        -207.59&        -207.31&        -207.31&        -207.31&        -207.31&        -213.91&        -213.55&        -213.55&        -213.54&        -213.54&        -214.32&        -214.03&        -214.03&        -214.02&        -214.02&      3962.95&      3914.96&      3914.96&      3909.22&      3909.22&      -261.02&      -299.68&      -299.68&      -299.10&      -299.10 \\
CO2 - 631g    &        -187.51&        -181.95&        -181.65&        -181.65&        -181.65&        -181.65&        -187.85&        -187.57&        -187.55&        -187.55&        -187.54&        -188.31&        -188.05&        -188.03&        -188.03&        -188.00&      3706.60&      3719.51&      3704.67&      3704.67&      3696.74&      -290.13&      -297.97&      -302.30&      -302.30&      -294.20 \\
CH3+ - 631g   &         -39.22&         -37.67&         -37.51&         -37.51&         -37.50&         -37.50&         -39.30&         -39.10&         -39.10&         -39.07&         -39.07&         -39.40&         -39.23&         -39.23&         -39.18&         -39.18&      1021.36&      1000.17&      1000.16&       986.04&       986.04&       -63.13&       -76.84&       -76.85&       -68.24&       -68.24 \\
HOCl - 631g   &        -534.79&        -524.95&        -524.84&        -524.82&        -524.78&        -524.75&        -534.97&        -534.85&        -534.81&        -534.80&        -534.76&        -535.61&        -535.51&        -535.47&        -535.47&        -535.43&      6288.95&      6276.91&      6267.26&      6288.95&      6285.22&      -402.41&      -418.73&      -417.19&      -418.97&      -416.01 \\
H2O2 - 631g   &        -150.70&        -146.31&        -146.14&        -146.11&        -146.07&        -146.07&        -150.97&        -150.79&        -150.74&        -150.74&        -150.69&        -151.33&        -151.18&        -151.13&        -151.13&        -151.09&      2924.01&      2920.10&      2909.48&      2934.45&      2902.89&      -225.72&      -242.45&      -242.81&      -240.15&      -250.98 \\
SiO - 631g    &        -363.70&        -355.99&        -355.85&        -355.85&        -355.80&        -355.80&        -363.90&        -363.74&        -363.74&        -363.73&        -363.70&        -364.42&        -364.27&        -364.27&        -364.26&        -364.24&      4961.23&      4952.36&      4952.36&      4972.78&      4957.27&      -329.83&      -335.86&      -335.86&      -334.74&      -337.82 \\
H3+ - 631g    &          -1.27&          -1.13&          -0.64&          -0.64&          -0.52&          -0.52&          -1.30&          -0.77&          -0.77&          -0.59&          -0.59&          -1.32&          -0.80&          -0.80&          -0.62&          -0.62&       106.66&        83.80&        83.72&        46.49&        48.30&        -9.58&       -19.11&       -19.10&       -16.05&       -16.08 \\
BH3 - 631g    &         -26.38&         -25.12&         -24.96&         -24.96&         -24.96&         -24.96&         -26.45&         -26.25&         -26.25&         -26.23&         -26.23&         -26.54&         -26.35&         -26.35&         -26.32&         -26.32&       833.33&       807.52&       807.51&       797.48&       797.47&       -54.55&       -68.63&       -68.63&       -60.59&       -60.59 \\
CH2 singlet - 631g&         -38.85&         -37.35&         -37.35&         -37.30&         -37.21&         -37.15&         -38.94&         -38.88&         -38.75&         -38.74&         -38.72&         -39.04&         -39.00&         -38.87&         -38.83&         -38.79&       998.68&       959.45&       906.06&       963.11&       984.16&       -63.69&       -78.45&       -80.29&       -57.13&       -44.04 \\
CN- - 631g    &         -92.24&         -89.15&         -88.93&         -88.93&         -88.88&         -88.88&         -92.44&         -92.20&         -92.20&         -92.19&         -92.15&         -92.68&         -92.46&         -92.46&         -92.44&         -92.41&      2065.83&      2051.50&      2051.50&      2077.89&      2051.46&      -149.01&      -165.24&      -165.24&      -153.93&      -163.74 \\
H2S - 631g    &        -398.63&        -391.57&        -391.35&        -391.35&        -391.33&        -391.32&        -398.70&        -398.46&        -398.45&        -398.44&        -398.41&        -399.16&        -398.94&        -398.92&        -398.91&        -398.88&      4476.53&      4466.70&      4456.22&      4463.09&      4451.50&      -284.17&      -295.94&      -293.70&      -294.94&      -295.12 \\
MgH2 - 631g   &        -200.71&        -196.18&        -196.05&        -196.05&        -196.05&        -196.05&        -200.75&        -200.56&        -200.56&        -200.56&        -200.56&        -201.08&        -200.91&        -200.91&        -200.90&        -200.90&      2867.89&      2829.86&      2828.89&      2828.89&      2828.55&      -206.59&      -218.79&      -219.76&      -214.34&      -212.75 \\
AlH3 - 631g   &        -243.59&        -238.39&        -238.26&        -238.26&        -238.26&        -238.26&        -243.65&        -243.46&        -243.46&        -243.46&        -243.46&        -244.01&        -243.84&        -243.84&        -243.83&        -243.83&      3301.42&      3264.31&      3264.31&      3260.63&      3260.63&      -223.96&      -238.70&      -238.70&      -232.12&      -232.12 \\
PH3 - 631g    &        -342.40&        -335.95&        -335.73&        -335.73&        -335.68&        -335.68&        -342.48&        -342.24&        -342.24&        -342.19&        -342.19&        -342.91&        -342.69&        -342.69&        -342.63&        -342.63&      4099.17&      4088.00&      4088.00&      4082.45&      4082.44&      -269.08&      -277.90&      -277.90&      -277.75&      -277.75 \\
SiH4 - 631g   &        -291.17&        -285.29&        -285.00&        -285.00&        -285.00&        -285.00&        -291.26&        -290.93&        -290.92&        -290.92&        -290.92&        -291.66&        -291.35&        -291.34&        -291.34&        -291.34&      3745.21&      3723.80&      3714.11&      3714.11&      3714.11&      -251.09&      -262.67&      -262.87&      -262.87&      -262.87 \\
C6H6 - 631g   &        -230.62&        -222.18&        -222.00&        -222.00&        -222.00&        -222.00&        -231.19&        -231.05&        -231.00&        -231.00&        -230.99&        -231.89&        -231.74&        -231.71&        -231.71&        -231.70&      5651.24&      5677.80&      5648.57&      5648.57&      5646.09&      -439.63&      -435.67&      -448.90&      -448.90&      -442.51 \\
C4H6 - 631g   &        -154.86&        -149.09&        -148.95&        -148.85&        -148.85&        -148.83&        -155.27&        -155.14&        -155.07&        -154.99&        -154.99&        -155.74&        -155.63&        -155.55&        -155.52&        -155.50&      3872.46&      3883.30&      3900.09&      3851.43&      3866.80&      -297.16&      -304.04&      -301.16&      -332.16&      -319.40 \\
C3H5+ - 631g  &        -116.15&        -111.81&        -111.66&        -111.64&        -111.64&        -111.57&        -116.43&        -116.32&        -116.23&        -116.23&        -116.23&        -116.78&        -116.68&        -116.62&        -116.61&        -116.60&      2896.77&      2922.62&      2880.56&      2879.35&      2918.74&      -218.60&      -226.40&      -243.72&      -239.31&      -237.64 \\
NH3BH3 - 631g &         -82.58&         -79.42&         -79.17&         -79.17&         -79.17&         -79.17&         -82.80&         -82.48&         -82.48&         -82.48&         -82.48&         -83.06&         -82.83&         -82.83&         -82.83&         -82.83&      2118.01&      2079.14&      2079.14&      2074.77&      2074.77&      -164.45&      -219.89&      -219.89&      -221.75&      -221.75 \\
(HF)2 - 631g  &        -199.98&        -194.52&        -194.21&        -194.21&        -194.21&        -194.21&        -200.24&        -199.85&        -199.85&        -199.83&        -199.82&        -200.62&        -200.36&        -200.36&        -200.36&        -200.36&      3591.54&      3539.88&      3537.79&      3524.92&      3522.65&      -237.81&      -318.55&      -320.48&      -332.07&      -334.13 \\
NaCl - 631g   &        -621.39&        -609.92&        -609.79&        -609.79&        -609.79&        -609.79&        -621.45&        -621.30&        -621.30&        -621.29&        -621.29&        -622.21&        -622.12&        -622.12&        -622.11&        -622.11&      7229.51&      7220.51&      7220.51&      7218.93&      7218.93&      -481.85&      -516.39&      -516.39&      -515.82&      -515.82 \\
C3H6O - 631g  &        -191.87&        -185.31&        -185.13&        -185.13&        -185.01&        -185.01&        -192.31&        -192.16&        -192.14&        -192.08&        -191.99&        -192.86&        -192.72&        -192.70&        -192.64&        -192.60&      4391.00&      4407.83&      4400.26&      4435.28&      4380.16&      -344.09&      -354.80&      -347.72&      -350.50&      -381.32
    \end{tabular}
    }
    \caption{Collection of tests for LDA with the full noise model compared to TDDFT for 6-31G with CCSD-eom as reference with CCSD(T) for the ground state across different small to medium sized molecules.}
    \label{tab:LDAVsTDDFTExtensiveTable631G_fullNoise}
\end{sidewaystable}

\begin{figure}[!ht]
    \centering
    \begin{subfigure}
        \centering
        \includegraphics[width=1\linewidth]{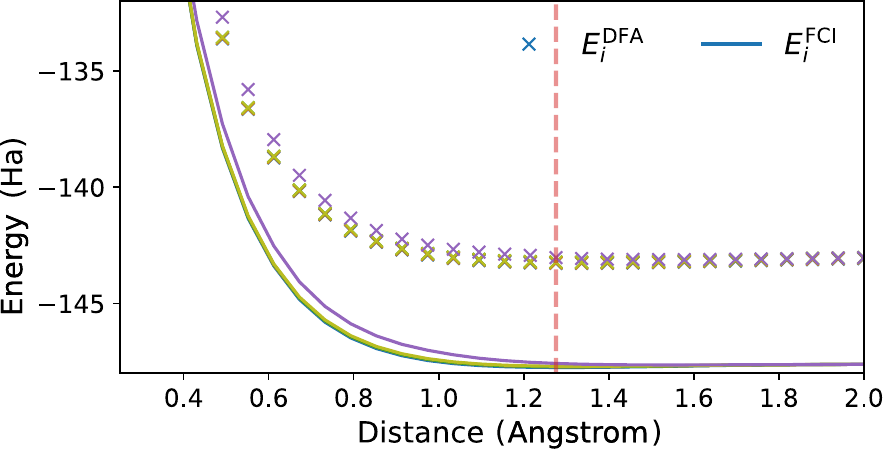}
    \end{subfigure}
    
    \begin{subfigure}
        \centering
        \includegraphics[width=1\linewidth]{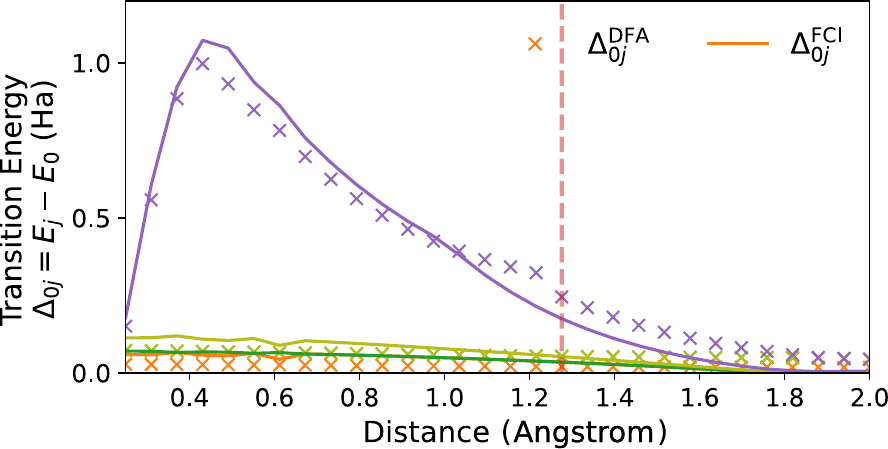}
    \end{subfigure}
    \caption{O$_2$-dissociation curve in Sto3g using the LDA-DFA using data from the full noise model with the energies in the top and transition energies in the bottom panel.}
    \label{fig:Appendix:OxygenDimerSto3gLDA_fullNoise}
\end{figure}

\begin{figure}[!ht]
    \centering
    \begin{subfigure}
        \centering
        \includegraphics[width=1\linewidth]{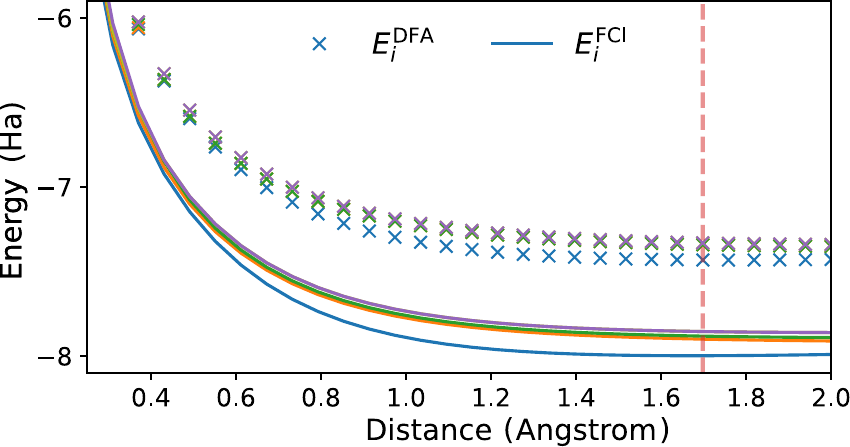}
    \end{subfigure}
    
    \begin{subfigure}
        \centering
        \includegraphics[width=1\linewidth]{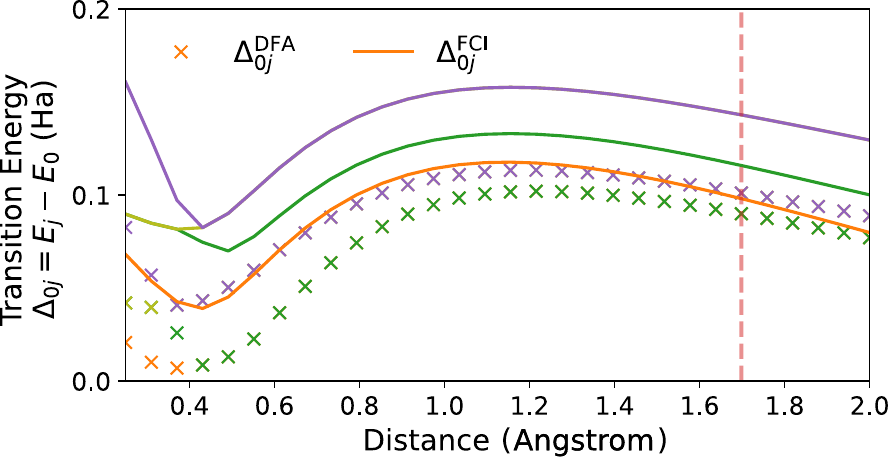}
    \end{subfigure}
    \caption{LiH-dissociation curve in 631g using the LDA-DFA using data from the full noise model with the energies in the top and transition energies in the bottom panel.}
    \label{fig:Appendix:LithiumHydrate631gLDA_fullNoise}
\end{figure}

\begin{figure}[!ht]
    \centering
    \begin{subfigure}
        \centering
        \includegraphics[width=1\linewidth]{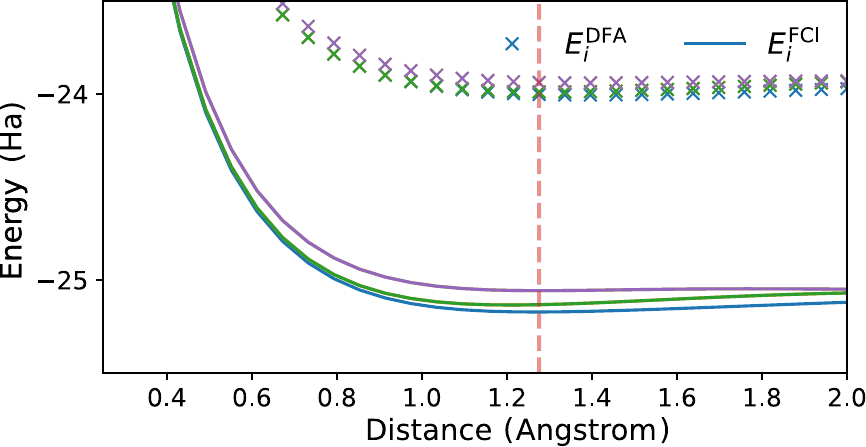}
    \end{subfigure}
    
    \begin{subfigure}
        \centering
        \includegraphics[width=1\linewidth]{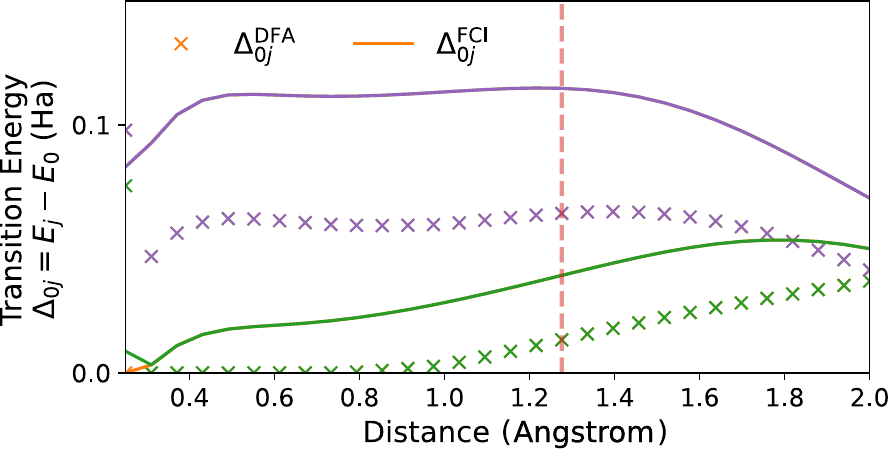}
    \end{subfigure}
    \caption{BH-dissociation curve in 631g using the LDA-DFA using data from the full noise model with the energies in the top and transition energies in the bottom panel.}
    \label{fig:Appendix:BoriumHydrate631gLDA_fullNoise}
\end{figure}

\begin{figure}[!ht]
    \centering
    \begin{subfigure}
        \centering
        \includegraphics[width=1\linewidth]{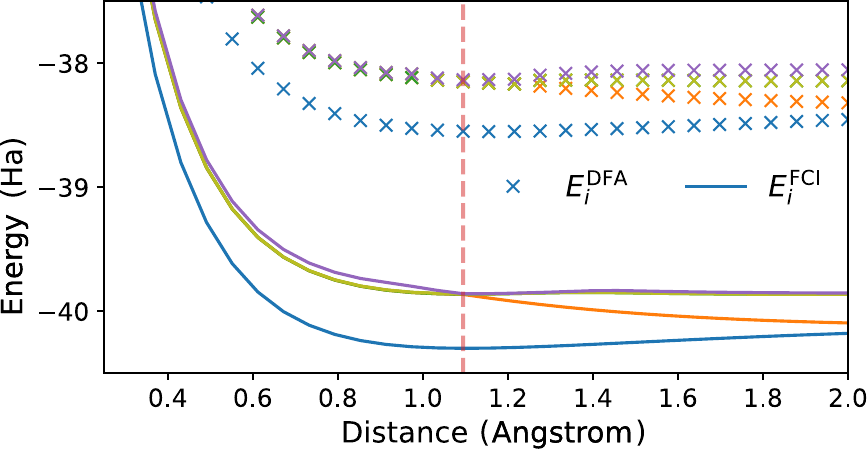}
    \end{subfigure}
    
    \begin{subfigure}
        \centering
        \includegraphics[width=1\linewidth]{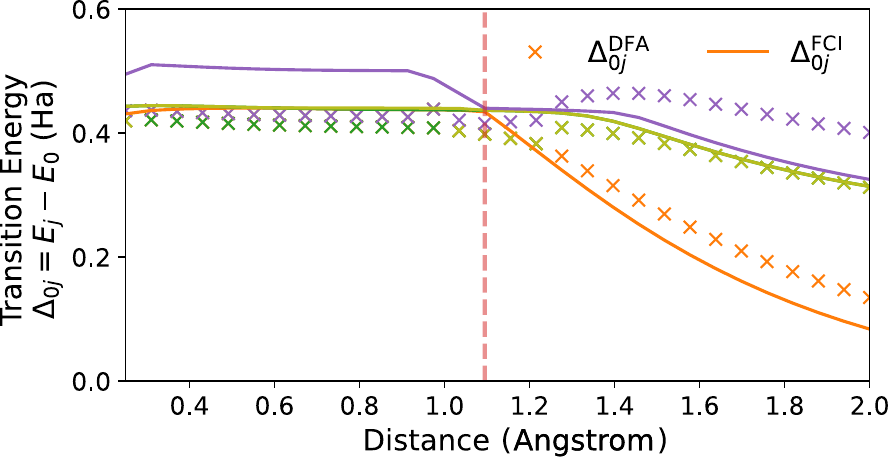}
    \end{subfigure}
    \caption{CH$_4$-dissociation curve in 631g using the LDA-DFA using data from the full noise model with the energies in the top and transition energies in the bottom panel.}
    \label{fig:Appendix:Methane631gLDA_fullNoise}
\end{figure}

\begin{figure}[!ht]
    \centering
    \begin{subfigure}
        \centering
        \includegraphics[width=1\linewidth]{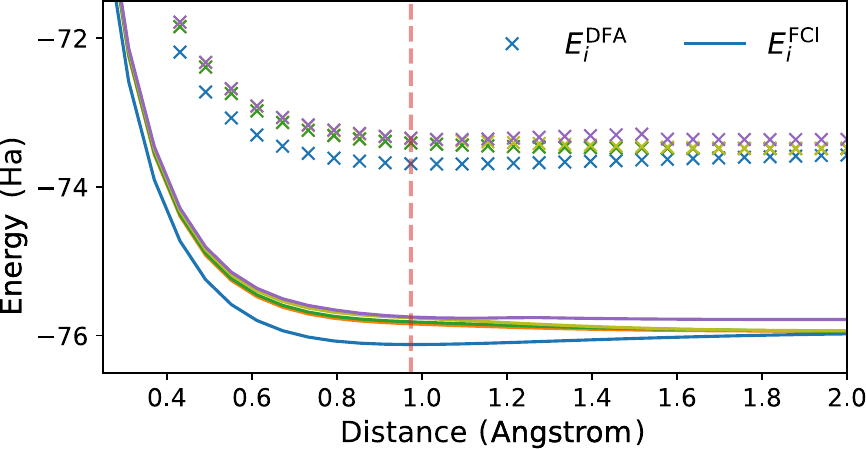}
    \end{subfigure}
    
    \begin{subfigure}
        \centering
        \includegraphics[width=1\linewidth]{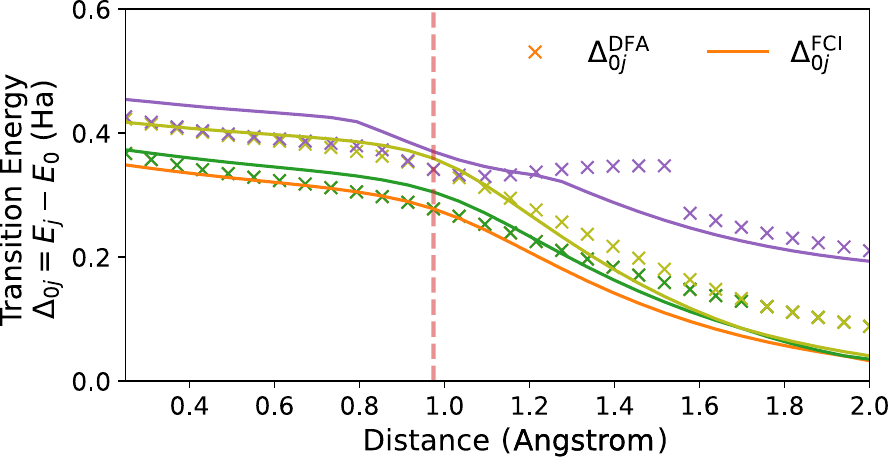}
    \end{subfigure}
    \caption{H$_2$O-dissociation curve in 631g using the LDA-DFA using data from the full noise model with the energies in the top and transition energies in the bottom panel.}
    \label{fig:Appendix:Water631gLDA_fullNoise}
\end{figure}

\begin{figure}[!ht]
    \centering
    \begin{subfigure}
        \centering
        \includegraphics[width=1\linewidth]{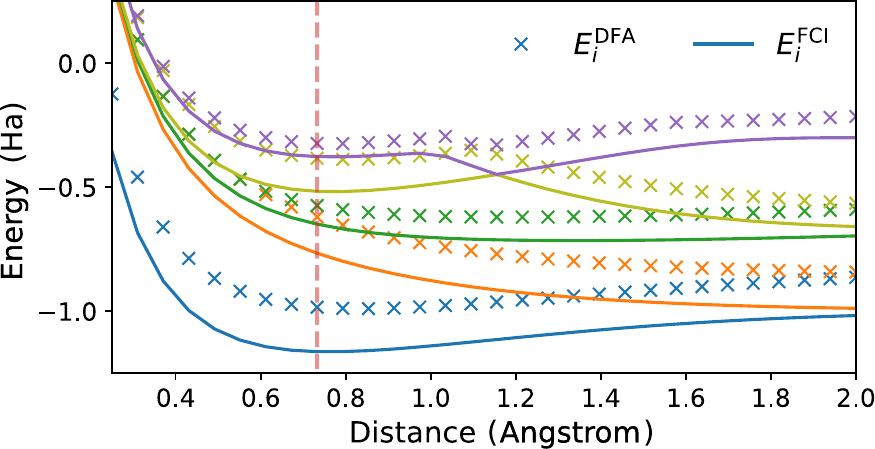}
    \end{subfigure}
    
    \begin{subfigure}
        \centering
        \includegraphics[width=1\linewidth]{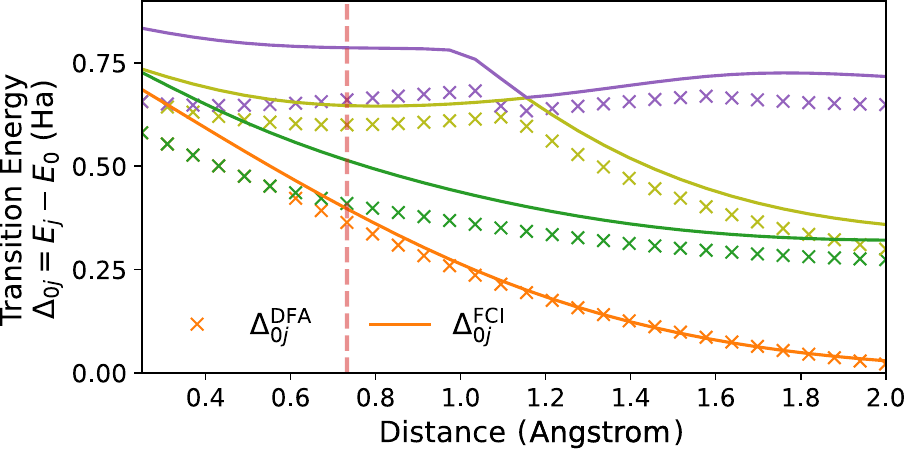}
    \end{subfigure}
    \caption{H$_2$-dissociation curve in cc-pVDZ using the LDA-DFA using data from the full noise model with the energies in the top and transition energies in the bottom panel.}
    \label{fig:Appendix:HydrogenDimerCcpvdzLDA_fullNoise}
\end{figure}

\newpage

\subsection{SI: Comparison}\label{subsec:ResultsComparison}

\begin{table*}[ht]
    \centering
    \begin{tabular}{c|c|c|c|c|c|c|c|c|c}
         & \makecell{Error $E_0$ \\ in Ha} & \makecell{Error $E_1$ \\ in Ha} & \makecell{Error $E_2$ \\ in Ha} & \makecell{Error $E_3$ \\ in Ha} & \makecell{Error $E_4$ \\ in Ha} & \makecell{Error $\Delta_{10}$ \\ in Ha} & \makecell{Error $\Delta_{20}$ \\ in Ha} & \makecell{Error $\Delta_{30}$ \\ in Ha} & \makecell{Error $\Delta_{40}$ \\ in Ha} \\ \hline
        \hline

        \makecell{Median \\ LDA BLUs} &   
        \color{green4tab}\textbf{0.1946}\color{black} &         \color{green4tab}\textbf{0.1642}\color{black} &         \color{green4tab}\textbf{0.1706}\color{black} &         \color{green4tab}\textbf{0.1610}\color{black} &         \color{green4tab}\textbf{0.1760}\color{black} & 
        \color{green4tab}\textbf{0.0272}\color{black} &         \color{green4tab}\textbf{0.0233}\color{black} &         \color{green4tab}\textbf{0.0244}\color{black} &         \color{green4tab}\textbf{0.0261}\color{black} \\ \hline
        \makecell{Median \\ GGA BLUs} &  
        \color{green4tab}\textbf{0.1139}\color{black} &         \color{green4tab}\textbf{0.0702}\color{black} &         \color{green4tab}\textbf{0.0944}\color{black} &         \color{green4tab}\textbf{0.0707}\color{black} &         \color{green4tab}\textbf{0.0898}\color{black} & 
        \color{green4tab}\textbf{0.0204}\color{black} &         \color{green4tab}\textbf{0.0152}\color{black} &         \color{green4tab}\textbf{0.0243}\color{black} &         \color{green4tab}\textbf{0.0243}\color{black} \\ \hline
        \makecell{Median \\ GGA BLUs \\ (no ordering \\ correction)} &   
        \color{green4tab}\textbf{0.1139}\color{black} &         \color{green4tab}\textbf{0.0741}\color{black} &         \color{green4tab}\textbf{0.0978}\color{black} &         \color{green4tab}\textbf{0.0703}\color{black} &         \color{green4tab}\textbf{0.0908}\color{black} & 
        \color{green4tab}\textbf{0.0204}\color{black} &         \color{green4tab}\textbf{0.0180}\color{black} &         \color{green4tab}\textbf{0.0226}\color{black} &         \color{green4tab}\textbf{0.0255}\color{black} \\ \hline
        \makecell{Median \\ LDA BLUs \\ reduced Noise} &   
        \color{green4tab}\textbf{0.1627}\color{black} &         \color{green4tab}\textbf{0.1128}\color{black} &         \color{green4tab}\textbf{0.1264}\color{black} &         \color{green4tab}\textbf{0.1302}\color{black} &         \color{green4tab}\textbf{0.1491}\color{black} & 
        \color{green4tab}\textbf{0.0303}\color{black} &         \color{green4tab}\textbf{0.0226}\color{black} &         \color{green4tab}\textbf{0.0229}\color{black} &         \color{green4tab}\textbf{0.0227}\color{black} \\ \hline
        \makecell{Median \\ LDA BLUs \\ full Noise} &   
        \color{violet}\textbf{3.6323}\color{black} &         \color{violet}\textbf{3.6141}\color{black} &         \color{violet}\textbf{3.6141}\color{black} &         \color{violet}\textbf{3.6583}\color{black} &         \color{violet}\textbf{3.6932}\color{black} & 
        \color{green4tab}\textbf{0.0275}\color{black} &         \color{green4tab}\textbf{0.0183}\color{black} &         \color{green4tab}\textbf{0.0260}\color{black} &         \color{green4tab}\textbf{0.0215}\color{black} \\ \hline
        \makecell{Median \\ TDDFT} &    
        0.2774 &         0.3087 &         0.3087 &         0.3089 &         0.3089 & 
        0.0309 &         0.0341 &         0.0274 &         0.0312 
    \end{tabular}
    \caption{This table collects the median absolute error of the lowest 5 energies and the differences of these excited state energies to the ground state for the different here fitted DFA compared to TDDFT using PBE with FCI as an exact reference. Improvements over TDDFT are highlighted in \color{green4tab}\textbf{green} \color{black} and changes for the worse in \color{violet}\textbf{violet}\color{black}. For detailed results, see Appendix (Tabs.~\ref{tab:LDAVsTDDFTExtensiveTableSto3g}, \ref{tab:GGAVsTDDFTExtensiveTableSto3g}, \ref{tab:LDAVsTDDFTExtensiveTableSto3g_reducedNoise}, \ref{tab:LDAVsTDDFTExtensiveTableSto3g_fullNoise}). All molecules here are calculated within the Sto3g basis set.}
    \label{tab:GGAVsTDDFTTableSto3g_Median_appendix}
\end{table*}

\begin{table*}[ht]
    \centering
    \begin{tabular}{c|c|c|c|c|c|c|c|c|c}
         & \makecell{Error $E_0$ \\ in Ha} & \makecell{Error $E_1$ \\ in Ha} & \makecell{Error $E_2$ \\ in Ha} & \makecell{Error $E_3$ \\ in Ha} & \makecell{Error $E_4$ \\ in Ha} & \makecell{Error $\Delta_{10}$ \\ in Ha} & \makecell{Error $\Delta_{20}$ \\ in Ha} & \makecell{Error $\Delta_{30}$ \\ in Ha} & \makecell{Error $\Delta_{40}$ \\ in Ha} \\ \hline
        \hline

        \makecell{Median \\ LDA BLUs} &     
        \color{green4tab}\textbf{0.1718}\color{black} &         \color{green4tab}\textbf{0.1575}\color{black} &         \color{green4tab}\textbf{0.1756}\color{black} &         \color{green4tab}\textbf{0.1485}\color{black} &         \color{green4tab}\textbf{0.1483}\color{black} & 
        \color{violet}\textbf{0.0245}\color{black}\color{black} &         \color{green4tab}\textbf{0.0193}\color{black} &         \color{violet}\textbf{0.0198}\color{black} &         \color{green4tab}\textbf{0.0203}\color{black} \\ \hline
        \makecell{Median \\ GGA BLUs} &      
        \color{green4tab}\textbf{0.0607}\color{black} &         \color{green4tab}\textbf{0.0497}\color{black} &         \color{green4tab}\textbf{0.0585}\color{black} &         \color{green4tab}\textbf{0.0441}\color{black} &         \color{green4tab}\textbf{0.0543}\color{black} & 
        \color{violet}\textbf{0.0251}\color{black} &         \color{green4tab}\textbf{0.0200}\color{black} &         \color{violet}\textbf{0.0203}\color{black} &         \color{green4tab}\textbf{0.0128}\color{black} \\ \hline
        \makecell{Median \\ GGA BLUs \\ (no ordering \\ correction)} &
        \color{green4tab}\textbf{0.0665}\color{black} &         \color{green4tab}\textbf{0.0500}\color{black} &         \color{green4tab}\textbf{0.0630}\color{black} &         \color{green4tab}\textbf{0.0435}\color{black} &         \color{green4tab}\textbf{0.0576}\color{black} & 
        \color{violet}\textbf{0.0245}\color{black} &         \color{green4tab}\textbf{0.0157}\color{black} &         \color{violet}\textbf{0.0197}\color{black} &         \color{green4tab}\textbf{0.0137}\color{black} \\ \hline
        \makecell{Median \\ LDA BLUs \\ reduced Noise} &
        \color{green4tab}\textbf{0.1305}\color{black} &         \color{green4tab}\textbf{0.1036}\color{black} &         \color{green4tab}\textbf{0.1321}\color{black} &         \color{green4tab}\textbf{0.1058}\color{black} &         \color{green4tab}\textbf{0.1115}\color{black} & 
        \color{violet}\textbf{0.0227}\color{black} &         \color{green4tab}\textbf{0.0173}\color{black} &         \color{violet}\textbf{0.0221}\color{black} &         \color{green4tab}\textbf{0.0232}\color{black} \\ \hline
        \makecell{Median \\ LDA BLUs \\ full Noise} &
        \color{violet}\textbf{3.7559}\color{black} &         \color{violet}\textbf{3.7628}\color{black} &         \color{violet}\textbf{3.7555}\color{black} &         \color{violet}\textbf{3.7586}\color{black} &         \color{violet}\textbf{3.7480}\color{black} & 
        \color{green4tab}\textbf{0.0217}\color{black} &         \color{violet}\textbf{0.0266}\color{black} &         \color{violet}\textbf{0.0323}\color{black} &         \color{violet}\textbf{0.0279}\color{black} \\ \hline
        \makecell{Median \\ TDDFT} &        
        0.2602 &         0.3017 &         0.2947 &         0.2955 &         0.3084 & 
        0.0221 &         0.0234 &         0.0188 &         0.0236 
    \end{tabular}
    \caption{Here, the mean (top) and median (bottom) absolute error of the lowest 5 energies and the differences of these excited state energies to the ground state for the functional approximations is compared to TDDFT using PBE with CCSD as a more exact reference. Improvements over TDDFT marked in \color{green4tab}\textbf{green} \color{black} and changes for the worse in \color{violet}\textbf{violet}\color{black}. For the details in terms of the different energies by themselves see Appendix (Tabs.~\ref{tab:LDAVsTDDFTExtensiveTable631G}, \ref{tab:GGAVsTDDFTExtensiveTable631G}, \ref{tab:LDAVsTDDFTExtensiveTable631G_reducedNoise}, \ref{tab:LDAVsTDDFTExtensiveTable631G_fullNoise}). All molecules here are calculated within the 6-31G basis set.}
    \label{tab:GGAVsTDDFTTable631G}
\end{table*}

The key question is how our implementation of ensemble DFA compares to the common TDDFT. To that end, PySCF's implementation was used as a comparison. Two different tests were conducted. In both cases, the results were compared across a sizeable set of molecules for the different versions of our DFA compared to TDDFT. The comparison with respect to the STO-3G basis set allows verification with FCI-calculations across 39 different molecules. Its results are collected in Tab.~\ref{tab:GGAVsTDDFTTableSto3g_Median_appendix} (see Tabs.~\ref{tab:LDAVsTDDFTExtensiveTableSto3g}, \ref{tab:GGAVsTDDFTExtensiveTableSto3g}, \ref{tab:LDAVsTDDFTExtensiveTableSto3g_reducedNoise} and \ref{tab:LDAVsTDDFTExtensiveTableSto3g_fullNoise} for more details), which is a more complete version of Tab.~\ref{tab:GGAVsTDDFTTableSto3g_Median} from the main text, while the larger basis set 6-31G was tested across 44 molecules with CCSD eom calculations as a reference in Tab.~\ref{tab:GGAVsTDDFTTable631G} (see Tabs.~\ref{tab:LDAVsTDDFTExtensiveTable631G}, \ref{tab:GGAVsTDDFTExtensiveTable631G}, \ref{tab:LDAVsTDDFTExtensiveTable631G_reducedNoise} and \ref{tab:LDAVsTDDFTExtensiveTable631G_fullNoise} for more details). The improvements over TDDFT are in both cases highlighted in green, the changes for the worse in violet. What becomes apparent is that our implementation overall works rather well. Particularly for the STO-3G test, where improvements show across the board with the unsurprising exception of the absolute energies of the full noisy DFA which shows substantial errors. This highlights the potential of our scheme, however, it deserves mention that we trained our functional approximations on STO-3G data and it is as such expected to be a better fit for this particular basis set compared to regular TDDFT. Another interesting trend is that overall, the most drastic improvements happen in the energies themselves while the gaps are, still better than TDDFT, not as significantly improved as the energies. Looking at the 6-31G test, this repeats, where again the energies themselves improve more substantially compared to the gaps, which, in some cases, are worse than TDDFT. Overall, the differences are however rather minor in those cases. Going from LDA to GGA also improves the accuracy nicely highlighting the need for including the gradient of the electron density in the training. The result that was already mentioned in the previous section is shown again for both tests that the full noisy DFA shows drastic errors in the energies themselves while, with the aforementioned correction, it has the potential for rather accurate energy differences which has the potential to improve over TDDFT (across the board for STO-3G, only for the ground-state gap for 6-31G). However, we need to mention that the test is only across those rather small to medium sized molecules and pushing this scheme further will be subject of future research. A row of the GGA without the specified ordering correction (Sec.~\ref{subsubsec:Correction:OrderingChanges}) is shown as well, highlighting its differences to be rather minor compared to the ordering-corrected results.

\clearpage
\end{document}